\pdfoutput=1
\documentclass[11pt]{article}
\usepackage{cite}
\usepackage{amssymb}
\usepackage{braket}
\usepackage{dsfont}
\usepackage{graphicx}
\usepackage{latexsym}
\usepackage{mathrsfs}
\usepackage{amsmath}
\usepackage[overload]{textcase}

\font\grande=cmr9.5 scaled \magstep4
\font\medio=cmr9.5 scaled \magstep2
\outer\def\beginsection#1\par{\medbreak\bigskip
      \message{#1}\leftline{\bf#1}\nobreak\medskip
\vskip-\parskip
      \noindent}
\vfuzz=\maxdimen

\begin{document}
\bibliographystyle{unsrt}
\titlepage
\vspace{1cm}
\begin{center}
{\grande Second-order correlations of relic gravitons }
\vspace{0.5cm}\\
{\grande via parametric interferometry }
\vspace{1.5 cm}\\
Massimo Giovannini\footnote{e-mail address: massimo.giovannini@cern.ch}\\
\vspace{1cm}
{{\sl Department of Physics, CERN, 1211 Geneva 23, Switzerland }}\\
\vspace{0.5cm}
{{\sl INFN, Section of Milan-Bicocca, 20126 Milan, Italy}}
\vspace*{1cm}
\end{center}
\vskip 0.3cm
\centerline{\medio  Abstract}
\vskip 0.3cm
Relic gravitons generated by evolving space-time curvature imprint distinctive signatures onto the Hanbury Brown--Twiss (HBT) intensity correlations. Unlike classical gravitational waves radiated by bulk astrophysical sources, diffuse relic backgrounds are inherently quantum mechanical, originating from vacuum tensor fluctuations amplified by cosmological expansion. We develop a quantum optical framework to probe the zero-delay second-order coherence of relic gravitons via the quantized electromagnetic field of a laser-driven optical resonator. Within this formulation, red- and blue-sideband driving generates linearized interaction Hamiltonians coupling the cavity modes to a symmetric bright combination of graviton modes. Setting aside the extreme smallness of the gravitational-optical coupling, the second-order coherence of the cavity photons directly maps onto the graviton correlation structure and super-Poissonian statistics. While the standard trilinear photon--graviton coupling and conventional passive interferometers (such as Mach--Zehnder configurations) cannot access these intensity correlations, active parametric interferometers incorporating nonlinear wave-mixing elements are sensitive to them in principle, if not in practice. Unlike passive devices obeying $SU(2)$ symmetry, active architectures are governed by an $SU(1,1)$ Lie algebra that mirrors the dynamical symmetry of cosmic graviton squeezing.
\vskip 0.5cm
\noindent
\vspace{5mm}
\vfill
\newpage
\renewcommand{\theequation}{1.\arabic{equation}}
\setcounter{equation}{0}
\section{Introduction}
\label{sec1}
A diffuse background of relic gravitons is caused by the early evolution of the space-time curvature, and it is a generic prediction whenever a standard phase of decelerated expansion is preceded by an early inflationary epoch \cite{AA1,AA2,AA3,AA4,AA5,AA6,AA7}. Following the standard conventions, the observational limits on these primordial tensor inhomogeneities of the space-time geometry are conventionally parameterized by $r_{T}$, defining the ratio of the tensor to the scalar power spectrum evaluated at a fiducial pivot wavenumber $k_{p} = 0.002 \, \mathrm{Mpc}^{-1}$. The data from ground-based observatories and space-borne missions constrain this tensor contribution to either $r_{T} < {\mathcal O}(0.06)$ or, under more restrictive combinations of datasets, $r_{T} < {\mathcal O}(0.03)$ \cite{BBa,BBb,BBc,BBd,BBe}. These bounds on the tensor sector are embedded within the broader adiabatic paradigm of cosmological structure formation (see, for instance, \cite{CCa,CCb}). In its minimal realization (driven by a single scalar inflaton field) the primordial spectrum of relic gravitons is accompanied by large-scale scalar curvature inhomogeneities that are predominantly Gaussian prior to matter-radiation equality \cite{CCa,CCb,CCc,CCd}. This minimal adiabatic framework has been extensively tested over the past three decades notably through precise measurements of the cross-correlations between the temperature and polarization anisotropies of the Cosmic Microwave Background (CMB), initially achieved by the WMAP satellite mission \cite{DDa,DDb}. Beyond their macroscopic amplitude and spectral tilt (both constrained by these large-scale cosmological and astrophysical probes) the relic gravitons generated by the parametric amplification of zero-point quantum fluctuations emerge in highly squeezed states whose  quantum-mechanical nature is encoded in their higher-order coherence properties. 

The CMB wavelengths (of the order of $2\pi/k_{p}$) translate into a comoving frequency in the aHz band\footnote{We adopt here the standard prefixes of the International System of Units (e.g. $1\, \mathrm{aHz} = 10^{-18} \, \mathrm{Hz}$, $1 \, \mathrm{kHz} = 10^{3} \, \mathrm{Hz}$ and so on and so forth).}, [i.e. $\nu_{p} = k_{p}/(2\pi) = 3.09 \, \mathrm{aHz}$] and if we set the present-day scale factor to $1$, comoving and physical frequencies coincide today.  Above $\nu _{p}$, the stochastic background is usually characterized by its spectral energy density in critical units, $\Omega_{gw}(\nu, \tau_{0})$, 
which tracks the mean graviton occupation number per logarithmic frequency interval (see e.g. \cite{RG1} and discussions therein). In terms of the averaged multiplicity of the relic gravitons $\overline{n}_{\nu}$ we can write 
\begin{equation}
h_{0}^2\, \Omega_{gw}(\nu,\tau_{0}) = 3.66\times 10^{-37} \,\, (\nu/\mathrm{kHz})^{4} \, \overline{n}_{\nu}, \qquad \nu> {\mathcal O}(10^{2}) \nu_{p},
\label{AAINT}
\end{equation}
where $h_{0}$ is the current indetermination on the Hubble rate and $\tau_{0}$ the 
present value of the conformal time coordinate. Equation (\ref{AAINT}) shows that the limits on $\Omega_{gw}(\nu,\tau_{0})$ translate into constraints on $\overline{n}_{\nu}(\tau_{0})$ 
and vice versa. Direct bounds on  $h_{0}^2 \Omega_{gw}(\nu,\tau_{0})$ are provided by Pulsar Timing Arrays in the nHz regime \cite{NANO,PPTA,EPTA} and by ground-based laser interferometers across the audio band from a few Hz up to \(10\,\mathrm{kHz}\) \cite{LIGO1,LIGO2,LIGO3}. Although the natural system of units will be consistently employed hereunder, the relic spectral energy density scales as ${\mathcal O}(\hbar^2)$ and therefore vanishes for $\hbar \to 0$ \cite{QM1}. This scaling clarifies the quantum mechanical origin of the relic graviton backgrounds toward its high-frequency tail. Because $h_{0}^2\,\,\Omega_{gw}(\nu,\tau_{0}) \propto \nu^4$ whenever the average occupation number is nearly scale-invariant, individual gravitons or low-multiplicity graviton states become comparatively more prominent at higher frequencies, echoing Dyson's classic observation regarding the high-frequency regime of single-graviton detection \cite{QM2}. Within standard adiabatic cosmology, however, the spectral cutoff of this primordial background cannot exceed the THz range \cite{QM3}.

Ever since the pioneering intensity-interferometry measurements of Hanbury Brown and Twiss \cite{QQ1,QQ1a} (see also \cite{QQ2}), higher-order degrees of coherence have become a key diagnostic in various domains \cite{QQ4,QQ5}. The optical coherence of a radiation field (originally formulated by Glauber and Sudarshan \cite{QQ6,QQ7}) directly reflects how closely its underlying photonic quantum state saturates the Heisenberg uncertainty relations. Given the universal coupling between gravity and electromagnetism, one might naturally ask whether the statistical properties of gravitons leave an imprint on the coherence of electromagnetic fields. In practice, this program faces two immediate objections: the photon--graviton coupling is exceedingly weak, and the operational observability of individual gravitons is often questioned. Yet, while the weak coupling remains a severe experimental hurdle, the second objection loses much of its force in a cosmological context: as already mentioned, under the adiabatic paradigm of structure formation \cite{CCa,CCb,CCc,CCd,DDa,DDb}, large-scale curvature perturbations are inevitably accompanied by a diffuse, stochastic background of relic gravitons. 

Just as Glauber coherence functions diagnose non-classicality in quantum optics \cite{QQ6,QQ7}, the higher-order quantum coherence of gravitons \cite{MG1} (and, analogously, of primordial scalar phonons \cite{MG2}) encodes the direct signatures of the underlying multiparticle state \cite{MG3,MG4,MG5}. Formally, constructing generalized Glauber correlation functions for the tensor field yields well-defined degrees of first- and second-order coherence tied directly to the intensity fluctuations, i.e. the so-called Hanbury Brown--Twiss (HBT) correlations \cite{QQ2,QQ4}. A self-contained review of Glauber's quantum coherence formalism for vector, tensor, and scalar fields (including the transition from space-time field correlators to the single-mode cavity observables $g^{(1)}$ and $g^{(2)}$) is collected in Appendix~\ref{APPA}. Across diverse cosmological expansion histories and for both polarized and unpolarized backgrounds, these tensor HBT correlations generically exhibit super-Poissonian statistics whose exact quantitative profile depends on the initial quantum state and polarization averaging \cite{MG1,MG3}.

The central objective of the present investigation is to develop the theoretical framework by which a quantized electromagnetic field inside an optical resonator can resolve the second-order coherence of relic gravitons. When an external laser pump drives the fundamental modes of the cavity, the resulting red and blue sidebands generate linearized interaction Hamiltonians that couple the optical fluctuations to a symmetric bright combination of graviton modes. Setting aside the extreme smallness of the bare gravitational--optical coupling inherent to any practical realization, we demonstrate that, under appropriate sideband-driving conditions, the second-order coherence of the cavity photons directly maps onto the correlation structure and super-Poissonian statistics of the relic graviton background. Furthermore, we show on symmetry grounds why conventional passive interferometers\footnote{A concise classification of ideal interferometric architectures in terms of their effective Hermitian generators is summarized in Appendix~\ref{APPB}, where we contrast number-conserving $SU(2)$ devices (Mach--Zehnder, Michelson, and Sagnac) with non-compact $SU(1,1)$ parametric interferometers.} (such as Mach--Zehnder configurations governed by $SU(2)$) are blind to these intensity correlations, whereas active parametric interferometers described by an $SU(1,1)$ Lie algebra can capture them in principle, precisely because $SU(1,1)$ coincides with the dynamical symmetry group of the relic graviton Hamiltonian itself; for general 
discussions involving the $SU(2)$ and $SU(1,1)$ Lie algebras see, for instance \cite{GT1,GT2,GT3}. 

To appreciate the difference between the $SU(2)$ and $SU(1,1)$ frameworks it is instructive to contrast passive and active interferometric architectures from a group-theoretic standpoint. In a conventional Mach--Zehnder interferometer, an incoming optical beam is divided at a passive linear beam splitter, accumulates a relative phase shift along one spatial arm, and recombines at a second passive beam splitter. Because linear beam splitters conserve total photon number, the input--output transformations of such passive devices are governed by the compact $SU(2)$ Lie group \cite{SU1}. Originally introduced by Yurke, McCall, and Klauder \cite{SU1}, an $SU(1,1)$ interferometer replaces these passive linear beam splitters with active nonlinear elements (such as optical parametric amplifiers or four-wave mixers) that generate and recombine correlated photon pairs via parametric down-conversion or wave mixing\footnote{In standard quantum optics, $SU(1,1)$ interferometers have attracted widespread theoretical and experimental interest \cite{SU4,SU5,SU6,SU7,SU8,SU9,SU10} because parametric amplification creates internal quantum entanglement that suppresses vacuum noise at destructive interference, allowing phase sensitivities to surpass the standard quantum limit and approach the Heisenberg limit even in the presence of detection losses \cite{SU6,SU7}.} \cite{SU1,SU2,SU3}.  For our purposes, however, the decisive virtue of an $SU(1,1)$ architecture is algebraic rather than merely technical: because the parametric creation and annihilation of correlated quanta obeys the  same $SU(1,1)$ Lie algebra as the cosmological squeezing Hamiltonian of relic gravitons, active nonlinear interferometry provides the unique symmetry-matched channel through which graviton intensity correlations can imprint onto photonic second-order coherence. Unlike photons, which readily couple to charges and suffer rapid environmental decoherence, relic gravitons interact so feebly with the surrounding matter plasma that gravitational decoherence remains far more doubtful. Indeed, precisely because their coupling to matter is suppressed by the Planck scale, the primordial squeezed states of gravitons may largely evade thermalization and preserve their  quantum-mechanical coherence across cosmological timescales \cite{GR1,GR2,GR3,GR4,GR5,GR6}. 

The remainder of this paper is organized as follows. In Sec.~\ref{sec2}, the essential features of the quantum-mechanical description of relic gravitons are reviewed with the aim of formulating the problem in more accurate terms. In Sec.~\ref{sec3} (devoted to relic gravitons and cavity photons) we derive the effective couplings between the primordial tensor modes and the fundamental electromagnetic modes of optical resonators with simple geometries. Section~\ref{sec4} examines strongly driven cavity photons, introducing the decomposition into bright and dark modes, analyzing the external laser driving terms, and applying the Mollow transformation to isolate the resulting red- and blue-sideband interactions. In Sec.~\ref{sec5}, we evaluate the degrees of quantum coherence for both the initial graviton state and the driven cavity field, contrasting the beam-splitter dynamics of the red sideband with the parametric amplification of the blue sideband to show how the second-order coherence of the gravitons can be inferred from that of the photons. Section~\ref{sec6} connects these results to $SU(1,1)$ interferometry and demonstrates why active parametric architectures are uniquely sensitive to graviton intensity correlations. Finally, our concluding remarks are collected in Sec.~\ref{sec7}. To keep the presentation self-contained, Appendix~\ref{APPA} summarizes the formalism of Hanbury Brown--Twiss correlations for vector and tensor fields, while Appendix~\ref{APPB} provides a Hamiltonian comparison of passive and active interferometric configurations.

\renewcommand{\theequation}{2.\arabic{equation}}
\setcounter{equation}{0}
\section{Basic notations and the formulation of the problem}
\label{sec2}
In the first part of this section we outline the basic elements of the quantum mechanical description 
of relic gravitons. In the second part of the section we are going to formulate in more technical terms the problem of the degrees of coherence that will be discussed in the remaining part of this investigation. 
\subsection{The classical Hamiltonian}
The current observational data actually suggest a spatially flat  geometry potentially 
produced by a long stage of conventional inflationary expansion. We then focus on a conformally flat background metric $\overline{g}_{\mu\nu} = a^2(\tau) \eta_{\mu\nu}$ where $\eta_{\mu\nu}$ is the Minkowski metric, $a(\tau)$ indicates the scale factor and $\tau$ denotes the conformal time coordinate.  
The first-order (tensor) fluctuations of $\overline{g}_{\mu\nu}$ are $\delta^{(1)}_{t} g_{i\, j} = - a^2(\tau) \,\,h_{i\,j}$, where $h_{i\, j}$ denotes the (solenoidal and traceless) tensor modes of the geometry (i.e. $\partial_{i}\, h^{i}_{\,\,j} = h_{i}^{\,\,i} =0$ in the spatially flat case). In the case of Einstein-Hilbert gravity the second-order action for $h_{i\,j}$  is\footnote{In terms of the reduced Planck mass $\overline{M}_{P} = M_{P}/\sqrt{8\pi}$ (where $M_{P} = 1.22 \times 10^{19} \, \mathrm{GeV}$) the Planck length appearing in Eq. (\ref{INT1}) is given by $\ell_{P} = 1/\overline{M}_{P}$. Throughout this investigation we employ natural units $\hbar = c = \kappa_{B} = 1$, where $\kappa _{B}$ is the Boltzmann constant; we also set to $1$ the present value of the scale factor so that, at the present epoch, comoving and physical 
frequencies coincide.} \cite{AA3} (see also \cite{ACF2,ACF3})
\begin{eqnarray}
S_{g} = \frac{1}{8 \ell_{P}^2} \int d^{4} x \, \sqrt{- \, \overline{g}} \,\, \overline{g}^{\mu\nu} \, \partial_{\mu} h_{i\,j} 
\partial_{\nu} h^{i\, j} = \frac{1}{8 \ell_{P}^2} \int d^{4} x \, a^2(\tau) \biggl[\partial_{\tau} h_{i\,j} \partial_{\tau} h^{i\, j} - \partial_{k} h_{i\,j} \partial^{k} h^{i\, j}\biggr].
\label{INT1}
\end{eqnarray}
The canonical form of Eq. (\ref{INT1}) is obtained after a redefinition of the tensor modes as $a(\tau)\, h_{i\, j} = \mu_{i\, j}$ and the related Lagrangian density ${\mathcal L}_{g}(\vec{x}, \tau)$ is given by:
\begin{equation}
{\mathcal L}_{g}(\vec{x},\tau) = \frac{1}{8 \ell_{P}^2}\biggl[ \partial_{\tau} \mu_{i j}\,\, \partial_{\tau} \mu^{i j} -  {\mathcal H} \partial_{\tau} \mu_{i j} \, \mu^{i j}  - {\mathcal H} \partial_{\tau} \mu^{i\, j} \, \mu_{i\, j} + {\mathcal H}^2 \mu_{i j} \, \mu^{i j} - \partial_{k} \mu_{i j} \,\partial^{k} \mu^{i j} \biggr],
\label{INT2}
\end{equation}
where ${\mathcal H} = a^{\prime}/a$ and the prime denotes throughout a derivation with respect to $\tau$. The canonical momenta $\pi^{i j}  = [\partial_{\tau} \mu^{i j} - {\mathcal H} \mu^{i j}]/(8\ell_{P}^2)$ follow from Eq. (\ref{INT2}) so that  the canonical Hamiltonian becomes
\begin{eqnarray}
H_{g}(\tau) &=& \int d^3 x \biggl[ \pi_{i j} \,\,\partial_{\tau} \,\, \mu^{i j} + \partial_{\tau} \,\mu_{i j}\,\, \pi^{i\,j} - {\mathcal L}_{g}(\vec{x},\tau)\biggr],
\nonumber\\
&=& \int d^{3} x\, \biggl[ 8 \ell_{P}^2 \, \pi_{i j} \,\pi^{i j} + {\mathcal H}\,\,\biggl( \mu_{i j} \,\pi^{i j}
+  \mu^{i j} \,\,\pi_{i j} \biggr)+ \frac{1}{8\ell_{P}^2} \,\,\partial_{k} \mu_{i j} \,\,\partial^{k} \mu^{i j} \biggr].
\label{INT3}
\end{eqnarray}
In Fourier space the canonical fields and the associated momenta are:
\begin{equation}
\mu_{i j}(\vec{x}, \tau) =\frac{\sqrt{2}\, \ell_{P}}{(2\pi)^{3/2}} \int d^{3} k \, \mu_{i\, j}(\vec{k}, \tau) \, e^{- i \vec{k}\cdot\vec{x}}, \qquad \pi_{i j}(\vec{x}, \tau) = \frac{1}{4 \, \sqrt{2} \, \ell_{P} (2\pi)^{3/2}}  \int d^{3} k \, \pi_{i\, j}(\vec{k}, \tau) \, e^{- i \vec{k}\cdot\vec{x}}.
\label{INT4}
\end{equation}
Since the fields $\mu_{i j}(\vec{x}, \tau)$ and $\pi_{i j}(\vec{x}, \tau)$ are both real 
it follows that the Fourier components must obey $ \mu_{i\, j}(\vec{k}, \tau) =  \mu_{i\, j}^{\ast}(- \vec{k}, \tau)$ and  $ \pi_{i\, j}(\vec{k}, \tau) =  \pi_{i\, j}^{\ast}(- \vec{k}, \tau)$.
The Fourier amplitudes can be expanded 
in the basis of the two tensor polarizations as: 
\begin{eqnarray}
\mu_{i j}(\vec{k}, \tau) = \sum_{\alpha}\,\,e^{(\alpha)}_{i\,j}(\hat{k}) \, \mu_{\vec{k}, \,\alpha}(\tau),\qquad
\pi_{i j}(\vec{k}, \tau) = \sum_{\alpha}\,\, e^{(\alpha)}_{i\,j}(\hat{k}) \, \pi_{\vec{k}, \,\alpha}(\tau).
\label{INT5}
\end{eqnarray}
In Eq. (\ref{INT5}), by definition,  $\hat{k}^{i}\,e^{(\alpha)}_{i\,j} =  \hat{k}^{j}\,e^{(\alpha)}_{i\,j} =0$ and $e^{(\alpha)}_{i\,j}\, \, e^{i\,j}_{(\alpha^{\prime})} = 2 \,\,\delta^{\alpha}_{\,\,\alpha^{\prime}}$. Furthermore 
$\sum_{\alpha} e^{(\alpha)}_{i\,j}(\hat{k}) \,\,e^{(\alpha)}_{m\,n}(\hat{k}) = 4 {\mathcal S}_{i\,j\,\,m\,n}(\hat{k})$ where $\hat{k}$ denotes the direction of the comoving three-momentum and 
\begin{equation}
{\mathcal S}_{i j m n}(\hat{k}) = \bigl[ p_{i m}(\hat{k})\, p_{j n}(\hat{k}) +  p_{i n}(\hat{k})\, p_{j m}(\hat{k}) - p_{i j}(\hat{k})\, p_{m n}(\hat{k}) \bigr]/4,
\label{INT6}
\end{equation}
where $p_{i j}(\hat{k}) = (\delta_{i j} - \hat{k}_{i} \, \hat{k}_{j})$ denote the standard transverse projectors.

\subsection{Quantum Hamiltonian}
The classical fields of Eqs. (\ref{INT4})--(\ref{INT5}) are promoted 
to the status of Hermitian operators [i.e.  $\mu_{i j}(\vec{x}, \tau) \to \widehat{\mu}_{i\, j}(\vec{x},\tau)$ and $\pi_{i j}(\vec{x}, \tau) \to \widehat{\pi}_{i\, j}(\vec{x},\tau)$]; moreover the Fourier 
amplitudes $\widehat{\mu}_{\vec{k},\alpha}$ and $\widehat{\pi}_{\vec{k},\alpha}$ can be expressed in terms of the corresponding creation and annihilation operators as: 
\begin{equation}
\widehat{\mu}_{\vec{k},\, \alpha} = \frac{1}{\sqrt{2 k}} \biggl( \widehat{a}_{\vec{k},\, \alpha} + \widehat{a}_{-\vec{k},\, \alpha}^{\dagger}\biggr), \qquad \widehat{\pi}_{\vec{k},\, \alpha} =  i \,\sqrt{\frac{k}{2}} \biggl( \widehat{a}_{-\vec{k},\, \alpha}^{\dagger} - \widehat{a}_{\vec{k},\, \alpha} \biggr).
\label{INT7}
\end{equation}
Since, by definition, $[ \widehat{a}_{\vec{k}, \, \alpha}, \,  \widehat{a}_{\vec{p}, \, \beta}^{\dagger}] = \delta_{\alpha\beta}\, \delta^{(3)}(\vec{k} - \vec{p})$, from Eq. (\ref{INT7}) it also follows that the commutation relations at equal time are $\bigl[\widehat{\mu}_{\vec{k},\,\alpha}, \, \widehat{\pi}_{\vec{p},\,\beta}\bigr]= i \, \delta_{\alpha\beta} \, \delta^{(3)}(\vec{k} + \vec{p})$,
where $\delta_{\alpha\,\beta}$ denotes the Kronecker delta over the polarizations whereas  $\delta^{(3)}(\vec{k} + \vec{p})$ indicates the Dirac delta distribution over the momenta. 
Furthermore, the operators corresponding to the Fourier components of Eq. (\ref{INT5}) obey
\begin{equation}
\bigl[ \widehat{\mu}_{i j}(\vec{k}, \tau), \, \widehat{\pi}_{m n}(\vec{p}, \tau)\bigr] = i \,\,  {\mathcal S}_{i j m n}(\hat{k})\,\, \delta^{(3)}(\vec{k}+ \vec{p}).
\label{INT8}
\end{equation}
Since the field operators are Hermitian we must also have that $\widehat{\mu}_{\vec{k},\alpha}^{\dagger} = \widehat{\mu}_{-\vec{k}, \alpha}$ and  $\widehat{\pi}_{\vec{k},\alpha}^{\dagger} = \widehat{\pi}_{-\vec{k}, \alpha}$. It is sometimes convenient to employ a Fourier representation that is explicitly Hermitian; in this case 
\begin{equation}
\widehat{\mu}_{i j}(\vec{x}, \tau) =\frac{\sqrt{2}\, \ell_{P}}{2\, (2\pi)^{3/2}}\,\, \sum_{\alpha}\,\, \int d^{3} k \,\, e^{(\alpha)}_{i\,j}(\hat{k}) \biggl[ \widehat{\mu}_{\vec{k}, \, \alpha} e^{- i \vec{k}\cdot\vec{x}} + 
 \widehat{\mu}_{-\vec{k}, \, \alpha} e^{i \vec{k}\cdot\vec{x}} \biggr].
 \label{INT9}
 \end{equation}
 In terms of the quantum fields and of the canonical momenta the Hamiltonian operator 
\begin{eqnarray}
\widehat{H}_{g}(\tau) &=& \frac{1}{2} \int d^{3} p \sum_{\alpha} \biggl\{ \widehat{\pi}_{-\vec{p},\,\alpha}\, \widehat{\pi}_{\vec{p},\,\alpha} + p^2 \widehat{\mu}_{-\vec{p},\,\alpha}\, \widehat{\mu}_{\vec{p},\,\alpha} 
+ {\mathcal H} \biggl[ \widehat{\pi}_{-\vec{p},\,\alpha}\, \widehat{\mu}_{\vec{p},\,\alpha} + 
\widehat{\mu}_{-\vec{p},\,\alpha}\, \widehat{\pi}_{\vec{p},\,\alpha} \biggr] \biggr\},
\label{INT10}
\end{eqnarray}
and if  we now insert Eq. (\ref{INT7}) into Eq. (\ref{INT10}) the quantum Hamiltonian is expressed in terms of the creation and annihilation operators:
\begin{eqnarray}
\widehat{H}_{g}(\tau) &=& \frac{1}{2} \,\sum_{\alpha}\, \int d^{3} p  \biggl\{ p \,\,\biggl[ \widehat{a}^{\dagger}_{\vec{p},\,\alpha} \widehat{a}_{\vec{p},\,\alpha} 
+ \widehat{a}_{- \vec{p},\,\alpha} \widehat{a}^{\dagger}_{-\vec{p},\,\alpha} \biggr] 
+ \lambda \,\,\widehat{a}^{\dagger}_{-\vec{p},\,\alpha} \widehat{a}_{\vec{p},\,\alpha}^{\dagger} 
+ \lambda^{\ast} \,\,\widehat{a}_{\vec{p},\,\alpha} \widehat{a}_{-\vec{p},\,\alpha} \biggr\},
\label{INT11}
\end{eqnarray}
where $\lambda = i \, {\mathcal H}$; the equations obeyed by $\widehat{a}_{\vec{p}}$ and $\widehat{a}_{-\vec{p},\,\alpha}^{\dagger}$ in the Heisenberg description follow from Eq. (\ref{INT11}) and they are: 
\begin{equation}
\partial_{\tau} \widehat{a}_{\vec{p},\,\alpha}=  - i\, p \, \widehat{a}_{\vec{p},\,\alpha} -  i \, \lambda \widehat{a}_{- \vec{p},\,\alpha}^{\dagger},\qquad\qquad
\partial_{\tau}\widehat{a}_{-\vec{p},\,\alpha}^{\dagger} =  i\, p \, \widehat{a}_{-\vec{p},\,\alpha}^{\dagger} +  i \, \lambda^{\ast} \widehat{a}_{\vec{p},\,\alpha}.
\label{INT12}
\end{equation}
The solution of Eq. (\ref{INT12}) can be expressed through two (complex) functions $u_{p,\,\alpha}(\tau,\tau_{i})$ and $v_{p,\,\alpha}(\tau,\tau_{i})$. According to this logic, the operators at a generic conformal time $\tau$ are related by unitarity to the ones that annihilate the initial vacuum state:
\begin{eqnarray}
\widehat{a}_{\vec{p},\,\alpha}(\tau) &=& u_{p,\alpha}(\tau,\, \tau_{i}) \, \widehat{b}_{\vec{p},\,\alpha}(\tau_{i}) - v_{p,\,\alpha}(\tau,\tau_{i}) \, \widehat{b}_{- \vec{p},\, \alpha}^{\,\,\dagger}(\tau_{i}) ,
\label{INT13}\\
\widehat{a}_{- \vec{p},\, \alpha}^{\,\,\dagger}(\tau) &=& u^{\ast}_{p,\alpha}(\tau,\, \tau_{i}) \, \widehat{b}_{-\vec{p},\, \alpha}^{\,\,\dagger}(\tau_{i})  - v_{p,\,\alpha}^{\ast}(\tau,\tau_{i})  \, \widehat{b}_{\vec{p},\,\alpha}(\tau_{i}).
\label{INT14}
\end{eqnarray}
The functions $u_{p,\,\alpha}(\tau,\tau_{i})$ and $v_{p,\,\alpha}(\tau,\tau_{i})$ appearing 
in Eqs. (\ref{INT13})--(\ref{INT14}) are subjected to the condition $|u_{p,\,\alpha}(\tau,\tau_{i})|^2 - |v_{p\,\alpha}(\tau,\tau_{i})|^2 =1$ that is a consequence of the unitary evolution.
Inserting Eqs. (\ref{INT13})--(\ref{INT14}) into Eq. (\ref{INT12}) the evolution equations for $u_{p,\,\alpha}(\tau, \tau_{i})$ and $v_{p,\,\alpha}(\tau, \tau_{i})$ become:
\begin{equation}
\partial_{\tau} \,u_{p,\,\alpha} = - i p\, u_{p,\,\alpha}  + i \lambda\,\,  v_{p,\,\alpha}^{\ast}, 
\qquad \partial_{\tau}\, v_{p,\,\alpha}= - i p\, v_{p,\,\alpha} + i \lambda \,\,u_{p,\,\alpha}^{\ast}.
\label{INT15}
\end{equation}
So far we used the continuous mode representation but this is not strictly necessary. In the 
discrete mode description the Hamiltonian of Eq. (\ref{INT11}) becomes\footnote{The three-vector $\vec{k}$  is discrete $(k_{x}, \, k_{y},\, k_{z}) = 2\pi (n_{1}, \, n_{2},\, n_{3})/L$ 
with $n_{i} = 0, \, \pm 1, \pm 2,\,.\,.\,.$ and $i = 1, \, 2,\, 3$.  The set of the modes is infinite 
but because we are considering a finite volume (and a discrete set of modes) it is 
countably infinite. }
\begin{equation}
\widehat{H}_{g} = \sum_{\vec{k}} \sum_{\alpha}\, \widehat{H}_{\vec{k},\,\alpha}, \qquad \widehat{H}_{\vec{k},\,\alpha}(\tau) = \omega_{k} \biggl( \widehat{a}_{\vec{k},\,\alpha}^{\,\,\dagger} \,\widehat{a}_{\vec{k},\,\alpha} + 
\widehat{b}_{\vec{k},\,\alpha}\, \widehat{b}_{\vec{k},\,\alpha}^{\,\,\dagger} \biggr) + \lambda\,\widehat{a}_{\vec{k},\,\alpha}^{\,\,\dagger}\,\widehat{b}_{\vec{k},\,\alpha}^{\,\,\dagger} + \lambda^{\ast} \,\widehat{a}_{\vec{k},\,\alpha}\,\widehat{b}_{\vec{k},\,\alpha},
\label{INT16}
\end{equation}
where, in this description, the modes $\widehat{a}_{\vec{k},\,\alpha}$ and $\widehat{b}_{\vec{k},\,\alpha}$ span two different Hilbert spaces and obey $[ \widehat{a}_{\vec{k},\alpha}, \, \widehat{a}^{\dagger}_{\vec{p}, \,\beta}] = \delta_{\vec{k}\, \vec{p}} \, \delta_{\alpha\beta}$, $[ \widehat{b}_{\vec{k},\alpha}, \, \widehat{b}^{\dagger}_{\vec{p}, \,\beta}] = \delta_{\vec{k}\, \vec{p}} \, \delta_{\alpha\beta}$ and $[ \widehat{a}_{\vec{k},\alpha}, \, \widehat{b}_{\vec{p}, \,\beta}] = 0$; we recall that $\delta_{\vec{k},\,\vec{p}}$ indicates the Kronecker symbol replacing the Dirac delta distribution typical of the continuous mode representation. We also remind that in the continuous mode description the creation and annihilation operators are dimensionful while this is not the case for discrete modes. If we let the normalization volume go to infinity the discrete sums become integrals and the Kronecker deltas become Dirac distributions according to the 
well known correspondence\footnote{We recall, in this respect, that for $V \to \infty$ we have $\sum_{\vec{k}} \to V/(2\pi)^{3} \int d^{3}k$, $\widehat{a}_{\vec{k},\,\alpha} \to \sqrt{V}/(2\pi)^{3/2} \,\,\widehat{a}_{\vec{k},\,\alpha}$ and $\delta^{(3)}(\vec{k} - \vec{p}) \delta_{\alpha\beta} \to V/(2\pi)^{3} \, \delta_{\vec{k},\,\vec{p}} \, \delta_{\alpha\beta}$.}. Since the modes are all independent if we consider a single $\vec{k}$-mode and a single tensor polarization the corresponding Hamiltonian 
can be written as 
\begin{equation}
\widehat{H}_{g} = \omega (\widehat{a}^{\,\,\dagger} \,\widehat{a} + 
\widehat{b}\, \widehat{b}^{\,\,\dagger}) + \lambda\,\widehat{a}^{\,\,\dagger}\,\widehat{b}^{\,\,\dagger} + \lambda^{\ast} \,\widehat{a}\,\,\widehat{b}.
\label{INT17}
\end{equation}
The operators appearing in Eq. (\ref{INT17}) close the $SU(1,1)$ Lie algebra. More specifically the 
generators can be written as \cite{GT1,GT2,GT3}
\begin{equation}
\widehat{K}_{+} = \widehat{a}^{\dagger} \, \widehat{b}^{\dagger}, \qquad \widehat{K}_{-} = \widehat{a}\, \widehat{b}, \qquad \widehat{K}_{0} = (\widehat{a}^{\dagger} \, \widehat{a} + \widehat{b}\, \widehat{b}^{\dagger})/2,
\label{INT18}
\end{equation}
and close the $SU(1,1)$ Lie algebra:
\begin{equation}
[ \widehat{K}_{-}, \, \widehat{K}_{+}] = 2\, \widehat{K}_{0}, \qquad [\widehat{K}_{0}, \widehat{K}_{\pm} ] = \pm \widehat{K}_{\pm}.
\label{INT19}
\end{equation}
In terms of the generators introduced in Eq.~(\ref{INT18}), the single-mode graviton Hamiltonian of Eq.~(\ref{INT17}) takes the manifestly algebraic form $\widehat{H}_{g} = 2\omega\,\widehat{K}_{0} + \lambda\,\widehat{K}_{+} + \lambda^{\ast}\,\widehat{K}_{-}$. This structure provides the direct group-theoretic link between cosmological graviton production and quantum-optical interferometry developed in the remainder of this work. Whereas conventional passive interferometers (such as Mach--Zehnder, Michelson, and Sagnac configurations) preserve total excitation number and generate compact $SU(2)$ rotations, active parametric interferometers built from nonlinear wave-mixing elements are governed by the exact same non-compact $SU(1,1)$ Lie algebra of Eqs.~(\ref{INT18})--(\ref{INT19}) (see Appendix~\ref{APPB} and Sec.~\ref{sec6}). Because the time-evolution operator of the primordial tensor background and the  transformations of a parametric interferometer belong to the same dynamical symmetry group, active nonlinear architectures provide a natural symmetry-matched platform for transducing graviton intensity correlations into measurable photonic coherence\footnote{It is useful to mention that the Hamiltonian (\ref{INT17}) 
effectively describes the production of gravitons with opposite (comoving) three-momenta 
and this process can be described in any quantum frame \cite{GR1}. In a quantum optical framework 
the same class of Hamiltonians is associated to the two-mode squeezed states \cite{TECH1,TECH2}.
The two-mode squeezing operators can be factorized into the 
tensor product of two degenerate squeezing operators. Historically the degenerate 
squeezing operators have been introduced in Refs.~\cite{TECH3,TECH4,TECH5} (see also Ref.~\cite{TECH5a} for a review) and it has been correctly argued that the two descriptions, for most of the applications, are equivalent. We finally remind that the squeezing operators can be factorized \cite{TECH6} and this remark turns out to be technically useful 
for the analysis of the correlation functions in the Schr\"odinger description. }.  

\subsection{Degrees of coherence and quantum mechanical considerations}
Is it possible to infer the correlation properties\footnote{We remind that correlation properties of a given state are completely specified by the corresponding 
degrees of quantum coherence that are swiftly introduced in Appendix \ref{APPA}.} of the gravitons from the ones of the photons in an appropriate optical resonator? 
While many quantum systems involve coupled oscillators, knowing the correlations of one mode does not always reveal the statistical properties of the other. To illustrate this, consider the Hamiltonian describing the interaction between a single gravitational field mode and the fundamental mode of a Fabry--P\'erot cavity, written in direct analogy with the standard radiation-pressure Hamiltonian of cavity optomechanics~\cite{OPTO1,OPTO2} as
\begin{equation}
\widehat{H}_{0} = \omega\, \,\widehat{c}^{\dagger} \, \widehat{c} + \omega_{0} \,\, \widehat{b}^{\dagger} \, \widehat{b} - g_{0}\,\, ( \widehat{b} + \widehat{b}^{\dagger}) \,\,\widehat{c}^{\dagger} \, \widehat{c},
\label{TWO1}
\end{equation}
where $\widehat{b}$ denotes the single mode of a gravitational field. While the result of Eq. (\ref{TWO1}) will be more thoroughly derived in Sec. \ref{sec3},
it follows from Eq. (\ref{TWO1}) that the degrees of coherence of $\widehat{c}(\tau)$ only depend upon $\widehat{c}_{\ast} = \widehat{c}(\tau_{\ast})$ and upon the initial state of the system. The reason is that, according to (\ref{TWO1})
\begin{equation}
\widehat{c}(\tau) = \, \widehat{U}(\tau,\tau_{\ast}) \, \widehat{c}_{\ast}, \qquad  \widehat{U}^{\dagger} =  \widehat{U}^{-1}.
\label{TWO2}
\end{equation}
Even the specific form of the unitary operator appearing in Eq. (\ref{TWO2}) is not 
essential for the argument of this section, for the Hamiltonian of Eq. (\ref{TWO1}) 
$\widehat{U}(\tau, \,\tau_{\ast})$ is explicitly given by
\begin{equation}
\widehat{U}(\tau,\,\tau_{\ast}) = e^{- i \, \omega \Delta\tau} \, \widehat{{\mathcal R}}[\beta(x)] \,\widehat{{\mathcal D}}[\alpha(x)],
\label{TWO2a}
\end{equation}
where $\Delta\tau = (\tau- \tau_{\ast})$ and $x = \omega_{0} \Delta\tau$;
the two operators $\widehat{{\mathcal R}}[\beta(x)]$ and 
$\widehat{{\mathcal D}}[\alpha(x)]$ are: 
\begin{equation}
\widehat{{\mathcal R}}[\beta(x)] = e^{ 2 i \, \beta(x)\, \widehat{c}_{\ast}^{\,\,\dagger} \widehat{c}_{\ast}}, \qquad 
\widehat{{\mathcal D}}[\alpha(x)] = e^{\alpha(x) \widehat{b}_{\ast}^{\dagger} - 
\alpha^{\ast}(x) \widehat{b}_{\ast}}.
\label{TWO2b}
\end{equation}
In Eq. (\ref{TWO2b}) $\alpha(x) = \overline{g}_{0} (e^{i x} -1)$ and $\beta(x) = \overline{g}_{0}^2(x - \sin{x})$. 
Equations (\ref{TWO2a})--(\ref{TWO2b}) actually follow from the evolution in the Heisenberg description where:
\begin{eqnarray}
\partial_{\tau}\widehat{c} =  - i \,\omega\, \widehat{c} + i \,g_{0} \,\widehat{c}\, (\widehat{b} +  \widehat{b}^{\dagger}), \qquad
\partial_{\tau} \widehat{b} =  - i \,\omega_{0} \,\widehat{b} + i\,g_{0} \,\widehat{n}_{c},
\label{TWO2c}
\end{eqnarray}
and  $\widehat{n}_{c} = \widehat{c}^{\dagger}\, \widehat{c}$. Because $[\widehat{H}_{0}, \widehat{c}^{\dagger}\, \widehat{c}] =0$, the equation for $\widehat{b}$ can be immediately integrated 
\begin{equation}
\widehat{b}(\tau) + \widehat{b}^{\dagger}(\tau) = \widehat{b}_{\ast} \,\, e^{- i x} + \widehat{b}_{\ast}^{\dagger} \, e^{i x} + 2 \, \overline{g}_{0} \,\, \widehat{n}_{c}\,\, (1 - \cos{x}),
\label{TWO2d}
\end{equation}
where $\overline{g}_{0}= g_{0}/\omega_{0}$.
After Eq. (\ref{TWO2d}) is inserted into the first equation appearing in Eq. (\ref{TWO2c}), Eqs. (\ref{TWO2}) and (\ref{TWO2a})--(\ref{TWO2b}) follow after some algebra. In summary, when $\widehat{b}$ is associated with a quantum gravitational mode, the corresponding 
HBT correlations are controlled by the degrees of second-order coherence 
\begin{equation}
g_{b}^{(2)}(\tau, \tau+ \Delta\tau)= \frac{\langle \widehat{b}^{\,\,\dagger}(\tau) \,\, \widehat{b}^{\,\,\dagger}(\tau + \Delta\tau) \,\,\widehat{b}(\tau + \Delta\tau) \,\,\widehat{b}(\tau)\rangle }{\langle \widehat{b}^{\,\,\dagger}(\tau + \Delta \tau) \,\,\widehat{b}(\tau+ \Delta\tau)\rangle\,\, \langle \widehat{b}^{\,\,\dagger}(\tau ) \widehat{b}(\tau)\rangle },
\label{TWO3}
\end{equation}
but Eq. (\ref{TWO3}) is not encoded in the HBT correlations of the cavity photons
\begin{equation}
g_{c}^{(2)}(\tau, \tau+ \Delta\tau)= \frac{\langle \widehat{c}^{\,\,\dagger}(\tau) \,\, \widehat{c}^{\,\,\dagger}(\tau + \Delta\tau) \,\,\widehat{c}(\tau + \Delta\tau) \,\,\widehat{c}(\tau)\rangle }{\langle \widehat{c}^{\dagger}(\tau + \Delta \tau) \,\widehat{c}(\tau+ \Delta\tau)\rangle\,\, \langle \widehat{c}^{\dagger}(\tau ) \,\widehat{c}(\tau)\rangle } = \frac{\langle \widehat{c}^{\,\,\dagger}_{\ast} \,\, \widehat{c}^{\,\,\dagger}_{\ast} \,\,\widehat{c}_{\ast} \,\,\widehat{c}_{\ast}\rangle }{\langle \widehat{c}^{\dagger}_{\ast}\,\widehat{c}_{\ast}\rangle\,\, \langle \widehat{c}^{\dagger}_{\ast}\,\widehat{c}_{\ast}\rangle}
\label{TWO4}
\end{equation}
since the unitary evolution of Eq. (\ref{TWO2a}) always implies the second equality of Eq. (\ref{TWO4}). 

This example clarifies that, in the absence of an external driving field, the bare trilinear interaction (\ref{TWO1}) (familiar from foundational studies of radiation-pressure coupling in cavity optomechanics \cite{OPTO1,OPTO2}) leaves the total cavity photon number strictly conserved. While such a dispersive coupling may imprint  phase shifts onto the optical field and generate non-classical states of the coupled bosonic mode \cite{OPTO1}, it cannot alter the photon-number statistics of the cavity itself. Thus the degrees of second-order coherence of the cavity photons and of the graviton mode remain completely independent under the undriven dynamics, regardless of the gravitational mode. Overcoming this conservation law requires pumping the cavity with a strong coherent laser field \cite{OPTO2}: by displacing the optical mode, the external drive breaks photon-number conservation for the quantum fluctuations and opens the red- and blue-sideband channels through which the second-order coherence of the gravitons is finally transferred onto measurable photonic correlations. We are now going to consider the different physical situations and then discuss the interferometric set-up where, potentially, the graviton correlations are encoded in the photon correlations.  

\renewcommand{\theequation}{3.\arabic{equation}}
\setcounter{equation}{0}
\section{Relic gravitons and cavity photons}
\label{sec3}
We now turn to the interaction between relic gravitons and cavity photons, deriving the effective couplings between primordial tensor perturbations and the electromagnetic modes of resonators with simple geometries. In what follows, we focus specifically on the fundamental cavity mode: not only are couplings to higher-order spatial harmonics strongly suppressed, but an external coherent pump (see Sec.~\ref{sec4}) can resonantly populate only a single targeted frequency, making the fundamental mode the dominant interaction channel. 

\subsection{General considerations}
The classical Hamiltonian $H_{g}(\tau)$ of Eq. (\ref{INT3}) must be complemented by the canonical Hamiltonian of the cavity (i.e. $H_{c}(\tau)$) and of the mutual interaction $H_{c\,g}(\tau)$; the results for $H_{c}(\tau)$ and $H_{c\, g}(\tau)$ are:
\begin{eqnarray}
H_{c}(\tau) &=&  \frac{1}{2} \int d^{3} x \biggl[ E^2  + B^2 \biggr],
\label{ONEDBaa}\\
H_{c \,g}(\tau) &=& \frac{1}{4\, a} \int d^{3} x \biggl[ E_{i}\, E_{j} + B_{i}\, B_{j} \biggr] \mu^{i\,j} 
+ \frac{1}{4\, a} \int d^{3} x \biggl[E^{i}\, E^{j} + B^{i}\, B^{j} \biggr] \,\mu_{i\,j},
\label{ONEDB}
\end{eqnarray}
where we introduced the physical electric and magnetic 
fields $\vec{E}(\vec{x},\tau) = a^2(\tau) \, \vec{e}(\vec{x},\tau)$ and $\vec{B}(\vec{x},\tau) = a^2(\tau)  \, \vec{b}(\vec{x},\tau)$. The total Hamiltonian of the problem will then be given by the sum of the three different contributions, i.e. $H(\tau) = H_{g}(\tau) + H_{c}(\tau) + H_{c\, g}(\tau)$. We are going to consider two simple geometries that will play a relevant 
role in the forthcoming considerations. 

\subsection{One-dimensional cavity}
As a first illustrative example, we consider an idealized one-dimensional optical resonator of proper length $L$, bounded by perfectly reflecting (conducting) walls located at comoving coordinates $x = 0$ and $x = L$, with a transverse cross-sectional area $L_{\perp }^{2}$ and an effective modal volume $V = L \, L_{\perp}^2$. Exploiting the conformal invariance of classical Maxwell electrodynamics in four dimensions, the electromagnetic field inside the cavity in a conformally flat cosmological background (parameterized by conformal time $\tau$) takes the exact same functional form as in Minkowski space-time when expressed in the radiation (Coulomb) gauge \cite{COUL1} that is invariant under Weyl rescaling of the four-dimensional metric \cite{COUL2}. If the standard perfectly conducting boundary conditions are imposed the tangential electric field vanishes at the mirrors in $x = 0$ and $x = L$ and the allowed longitudinal wavevectors are restricted to discrete standing-wave harmonics with eigenfrequencies 
$\omega_n = n\pi / L$ ( with $n=1,\,2,\,3,...$). Focusing on a single linear polarization where the classical electric and magnetic fields are directed along the orthogonal transverse axes (i.e. $\hat{y}$ and $\hat{z}$, respectively) the fields can be expanded in terms of normal-mode canonical variables $q_n(\tau)$ and $p_n(\tau)$ as
\begin{equation} 
E(x, \tau) = - \sqrt{\frac{2}{V}}\sum_{n=1}^{\infty} p_n(\tau) \sin(\omega_n \, x), \qquad B(x, \tau) = \sqrt{\frac{2}{V}}\sum_{n=1}^{\infty} \omega_n q_n(\tau) \cos(\omega_n x), 
\label{ONED1} 
\end{equation}
where the prefactor $\sqrt{2/V}$ ensures proper orthonormalization of the spatial sine and cosine mode functions over the cavity volume. The electromagnetic field inside the resonator is then canonically quantized by promoting the generalized coordinates and conjugate momenta to Hermitian operators satisfying the equal-time canonical commutation relations $[\widehat{q}_n, \widehat{p}_m] = i\,\delta_{nm}$ (always in natural units $\hbar= c=1$ already introduced prior to Eq. (\ref{INT1})). Finally, we introduce the corresponding bosonic annihilation $\widehat{c}_{n}$ and creation $\widehat{c}_{n}^{\dagger}$ operators, obeying $[\widehat{c}_n, \widehat{c}_m^{\dagger}] = \delta_{nm}$, through the standard linear combinations
\begin{equation} 
\widehat{q}_n = \frac{\widehat{c}_n + \widehat{c}_n^{\,\,\dagger}}{\sqrt{2\omega_n}}, \qquad \widehat{p}_n = -i\,\sqrt{\frac{\omega_n}{2}} \left(\widehat{c}_n - \widehat{c}_n^{\,\,\dagger}\right), \label{ONED2} 
\end{equation}
which diagonalizes the free unperturbed cavity Hamiltonian into a sum of decoupled harmonic oscillators before the tensor metric fluctuations are switched on.

In evaluating the total quantum Hamiltonian of the coupled cavity--graviton system, we restrict our attention to the fundamental mode $n = 1$ of the optical resonator, denoting its eigenfrequency and canonical operators simply by $\omega_{c} \equiv \omega_{1} = \pi/L$,
$\widehat{q} \equiv \widehat{q}_{1}$, and $\widehat{p} \equiv \widehat{p}_{1}$. This is physically well motivated\footnote{There is actually a second complementary reason to prefer the fundamental mode of the cavity. Indeed, the fundamental mode suffers the lowest diffraction losses and exhibits the highest quality factor, allowing an external monochromatic laser pump to resonantly populate this single target frequency while far-detuned higher harmonics remain dynamically decoupled under the rotating-wave approximation \cite{OPTO1,OPTO2}.
} since, in the long-wavelength regime relevant to relic gravitons, $k L \ll 1$ and the gravitational tensor perturbation acts as an effectively uniform quadrupolar tidal field across the cavity volume; the nodeless spatial profile of the fundamental mode maximizes the overlap integral with this strain, whereas higher-order modes $n > 1$ experience strong geometric cancellation across their oscillating phase lobes, suppressing their couplings by powers of $k\,L$.  Within this single-mode subspace, the free unperturbed cavity Hamiltonian of Eq.~(\ref{ONEDBaa}) reduces to the standard harmonic oscillator form $\widehat{H}_{c}(\tau) = \widehat{p}^2/2 + \omega_{c}^2 \widehat{q}^2/2$. Meanwhile, the leading-order interaction Hamiltonian coupling the quantized electromagnetic field to the primordial tensor perturbations can be expressed, in general terms, as:
\begin{equation} 
\widehat{H}_{c\,g}(\tau) = \frac{\sqrt{2} \ell_{P}}{4 a \, (2\pi)^{3/2}}\, \, \int d^{3}x\, \int d^{3} k \, \sum_{\alpha= \oplus,\, \otimes} {\mathcal C}_{\alpha}(\hat{m}, \hat{n}, \hat{k}) \,\widehat{\mu}_{\vec{k}, \alpha}(\vec{x}, \tau), 
\label{ONED3} 
\end{equation}
where we used Eq. (\ref{INT9}) and introduced, for the sake of convenience, 
the Hermitian operator $\widehat{\mu}_{\vec{k}, \alpha}(\vec{x}, \tau)$ 
\begin{equation}
\widehat{\mu}_{\vec{k}, \alpha}(\vec{x}, \tau) = \widehat{\mu}_{\vec{k}, \alpha}(\tau) e^{- i \vec{k}\cdot\vec{x}} + \widehat{\mu}_{\vec{k}, \alpha}^{\dagger}(\tau) e^{ i \vec{k}\cdot\vec{x}}.
\label{ONED6}
\end{equation}
As in Sec. \ref{sec2}, in Eq. (\ref{ONED3}) $\ell _{P}$ denotes the Planck length already introduced in Eq. (\ref{INT1}), and   $a(\tau)$ is the cosmological scale factor. The  projection factors ${\mathcal C}_{\alpha}(\hat{m}, \hat{n}, \hat{k})$ are defined by contracting the graviton polarization tensors with the quadratic cavity field operators:
\begin{equation}
 {\mathcal C}_{\alpha}(\hat{m}, \hat{n}, \hat{k}) = e^{(\alpha)}_{i\,j}(\hat{k}) \bigl( \widehat{E}^{i}\, \widehat{E}^{j} + \widehat{B}^{i}\, \widehat{B}^{j} \bigr), 
 \label{ONED4} 
 \end{equation}
where $\hat{m}$, $\hat{n}$, and $\hat{k}$ form a right-handed triad of mutually orthogonal unit vectors obeying $\hat{m} \times \hat{n} = \hat{k}$. For a tensor disturbance propagating along the unit wavevector $\hat{k}$, the two standard linear polarization tensors take the explicit form
\begin{equation} 
e_{i\,j}^{\oplus}(\hat{k}) = \hat{m}_{i} \hat{m}_{j} - \hat{n}_{i} \hat{n}_{j}, \qquad e_{i\,j}^{\otimes}(\hat{k}) = \hat{m}_{i} \hat{n}_{j} + \hat{n}_{i} \hat{m}_{j}. 
\label{ONED5} 
\end{equation}
Substituting Eq.~(\ref{ONED5}) into Eq.~(\ref{ONED4}), the explicit expressions for ${\mathcal C}_{\alpha}(\hat{m}, \hat{n}, \hat{k})$ follow immediately in terms of the projections of the electric and magnetic field operators along the transverse basis vectors 
$\hat{m}$ and $\hat{n}$.

For the sake of generality, let us consider a tensor perturbation whose propagation direction $\hat{k}$ lies in the $(y,z)$ plane at an arbitrary angle $\gamma$ relative to the $\hat{y}$-axis, so that the orthonormal triad $(\hat{m}, \hat{n}, \hat{k})$ is parameterized as
\begin{equation}
\hat{k} = \cos{\gamma} \,\hat{y} + \sin{\gamma} \, \hat{z}, \qquad
\hat{m} = \hat{x}, \qquad
\hat{n} = \sin{\gamma} \, \hat{y} - \cos{\gamma} \, \hat{z}.
\label{ONED7}
\end{equation}
and this choice satisfies the right-handedness condition $\hat{m} \times \hat{n} = \hat{k}$. Because the fundamental cavity electric and magnetic field operators are directed strictly along $\hat{y}$ and $\hat{z}$, respectively, their projections along $\hat{m} = \hat{x}$ vanish identically ($\widehat{E}\cdot\hat{m} = \widehat{B}\cdot\hat{m} = 0$). Substituting Eq. (\ref{ONED7}) into Eqs.~(\ref{ONED4}) and (\ref{ONED5}), it follows immediately that the cross-polarization coupling vanishes, ${\mathcal C}_{\otimes}(\hat{m}, \hat{n}, \hat{k}) = 0$, whereas the plus-polarization projection ${\mathcal C}_{\oplus}(\hat{m}, \hat{n}, \hat{k})$ reduces to
\begin{equation}
{\mathcal C}_{\oplus}(\hat{m}, \hat{n}, \hat{k}) = - \bigl(\widehat{E}\cdot\hat{n}\bigr)^2 - \bigl(\widehat{B}\cdot\hat{n}\bigr)^2 = - \widehat{E}^2 \sin^2{\gamma} - \widehat{B}^2 \cos^2{\gamma},
\label{ONED8}
\end{equation}
where $\widehat{E}^2$ and $\widehat{B}^2$ now denote the squared magnitudes of the electric and magnetic field operators inside the resonator.

Inserting Eq.~(\ref{ONED8}) together with the fundamental mode profiles of Eq.~(\ref{ONED1}) into the interaction Hamiltonian of Eq.~(\ref{ONED3}), the spatial integration over the cavity volume $V = L \, L_{\perp}^2$ can be carried out. Because $\hat{k}$ has no longitudinal component along $\hat{x}$ ($\vec{k}\cdot\hat{x} = 0$), the longitudinal integral over $x \in [0, L]$ simply averages the standing-wave profiles, $\int_{0}^{L} dx\,\sin^2(\omega_{c} x) = \int_{0}^{L} dx\,\cos^2(\omega_{c} x) = L/2$, thereby canceling the normalization prefactor $2/V$ against the transverse area $L_{\perp}^2$. Meanwhile, integrating the plane-wave phase $e^{i\vec{k}\cdot\vec{x}}$ over the transverse cross-section $y, z \in [0, L_{\perp}]$ yields a geometric form factor, allowing the interaction Hamiltonian to be cast in the compact form
\begin{equation}
\widehat{H}_{c\, g}(\tau) = - \frac{\sqrt{2} \, \ell_{P}}{4\, a\, (2\pi)^{3/2}} \bigl(\widehat{p}^2 \sin^2{\gamma} + \omega_{c}^2 \, \widehat{q}^2 \cos^2{\gamma}\bigr) \int d^{3} k \biggl[ \widehat{\mu}_{\vec{k}, \oplus}(\tau)\, {\mathcal W}(k L_{\perp}, \gamma) + \widehat{\mu}_{\vec{k}, \oplus}^{\dagger}(\tau)\, {\mathcal W}^{\ast}(k L_{\perp}, \gamma) \biggr],
\label{ONED9}
\end{equation}
where $L_{\perp}$ is the transverse dimension of the cavity and the window function ${\mathcal W}(k L_{\perp}, \gamma)$ is given by the product
\begin{equation}
{\mathcal W}(k L_{\perp}, \gamma) = W(k \, L_{\perp} \, \cos{\gamma})\, W(k \, L_{\perp} \, \sin{\gamma}), \qquad W(s) = \frac{1}{i \, s} \biggl[ 1 - e^{- i\, s}\biggr].
\label{ONED10}
\end{equation}
Note that in the limit $s \to 0$ the corresponding window function smoothly approaches unity, $W(s) \to 1$. This is why, in the long-wavelength regime where the characteristic graviton wavelength exceeds the transverse dimensions of the resonator ($|k\, L_{\perp}| \ll 1$), the gravitational wave phase varies negligibly across the cavity cross-section, so that ${\mathcal W}(k L_{\perp}, \gamma) \to 1$. Expanding the canonically normalized tensor operator $\widehat{\mu}_{\vec{k}, \oplus}$ in terms of graviton annihilation and creation operators $\widehat{a}_{\vec{k}, \oplus}$ and $\widehat{a}_{\vec{k}, \oplus}^{\dagger}$, Eq.~(\ref{ONED9}) then simplifies directly to
\begin{equation}
\widehat{H}_{c\, g}(\tau) = - \frac{\sqrt{2} \, \ell_{P}}{4\, a\, (2\pi)^{3/2}} \bigl(\widehat{p}^2 \sin^2{\gamma} + \omega_{c}^2 \, \widehat{q}^2 \cos^2{\gamma}\bigr) \int \frac{d^{3} k}{\sqrt{2 k}} \biggl[ \widehat{a}_{\vec{k}, \oplus} + \widehat{a}_{- \vec{k},\oplus}^{\dagger} + \widehat{a}_{-\vec{k}, \oplus} + \widehat{a}_{ \vec{k},\oplus}^{\dagger} \biggr].
\label{ONED11}
\end{equation}
The result of Eq. (\ref{ONED11}) can be easily translated in the discrete mode representation 
by replacing
\begin{equation}
\int d^{3} k \to \frac{(2\pi)^3}{V} \sum_{\vec{k}}, \qquad \widehat{a}_{\vec{k},\,\alpha}\to \frac{\sqrt{V}}{(2\pi)^{3/2}}\,\, \widehat{a}_{\vec{k},\,\alpha},\qquad \delta^{(3)}(\vec{k} - \vec{p}) = \frac{V}{(2\pi)^3} \delta_{\vec{k}, \, \vec{p}}, 
\label{ONED12}
\end{equation}
where $\delta_{\vec{k}, \, \vec{p}}$ is the Kronecker delta since, in the discrete mode description, 
the creation and annihilation operators are dimensionless. If we eventually focus only on a single 
mode of the field (consisting of two opposite three-momenta) the interacting Hamiltonian 
derived from Eq. (\ref{ONED11}) is 
\begin{equation}
\widehat{H}_{c\, g}(\tau) = - g_{0} (\widehat{p}^{\,\,2} \sin^2{\gamma} + \omega_{c}^2 \, \widehat{q}^{\,\,2} \cos^2{\gamma}) ( \widehat{a} + \widehat{b}^{\dagger} + \widehat{a}^{\dagger} + \widehat{b}), \qquad g_{0} = \ell_{P}/[ 4 a \, \sqrt{\omega_{g}\, V}],
\label{ONED13}
\end{equation}
where we defined, for immediate convenience, $\omega_{g} = k$.
Different values of $\gamma$ correspond to the direction of $\hat{k}$; 
so, for instance, when $\gamma=\pi/2$  we have that $\hat{k} = \hat{z}$ while $\hat{m} = \hat{x}$ and $\hat{n} = \hat{y}$. It is clear that to choose a specific value of $\gamma$ does not modify the essence of the physical problem. If we finally insert Eq. (\ref{ONED2}) into Eq. (\ref{ONED13}) for the fundamental mode of the cavity we obtain 
\begin{equation}
\widehat{H}_{c\, g}(\tau) = g\, [ (\widehat{c} - \widehat{c}^{\,\,\dagger})^2 \, \sin^2{\gamma} - 
(\widehat{c} + \widehat{c}^{\,\,\dagger})^2 \, \cos^2{\gamma}] ( \widehat{a} + \widehat{b}^{\dagger} + \widehat{a}^{\dagger} + \widehat{b}), \qquad g= \ell_{P}\, \omega_{c}/[8 a \, \sqrt{\omega_{g}\, V}].
\label{ONED14}
\end{equation}
The interaction Hamiltonian of Eq.~(\ref{ONED14}) contains bilinear combinations of the cavity quadrature operators that evolve at markedly different characteristic frequencies. The optical resonator is operated in a regime where the carrier frequency $\omega_{c}$ sets the fastest dynamical timescale, well above both the effective graviton--photon coupling rate and the relevant gravitational-wave frequencies ($k \ll \omega_{c}$). It is then natural to transform into the interaction picture rotating at $\omega_{c}$ \cite{loudon}. In this corotating frame, the operator products separate cleanly into slowly varying number-conserving terms and rapidly oscillating counter-rotating terms that vary at twice the cavity frequency, $2\omega_{c}$. Provided the interaction strength and detunings remain small compared to $\omega_{c}$, these high-frequency oscillations average out over any coarse-grained observational timescale and can be systematically discarded under the rotating-wave approximation (RWA).
This separation of timescales is often exploited in cavity optomechanics \cite{OPTO1,OPTO2}, in the Jaynes--Cummings model\footnote{ In the Jaynes--Cummings Hamiltonian, for instance, denoting by $\omega_{A}$ and $\omega$ the atomic transition and photon frequencies, the dipole interaction decomposes into co-rotating terms oscillating at the difference frequency $(\omega_{A} - \omega)$ and counter-rotating terms oscillating at the sum frequency $(\omega_{A} + \omega)$; near resonance ($\omega_{A} \simeq \omega$), the latter evolve at $\omega + \omega_{A} \simeq 2\omega_{A}$ and are negligibly small in time average compared to the slowly evolving resonant exchange.} of light--matter interaction \cite{JC1,JC2,JC3} and in nuclear magnetic resonance \cite{NMR}. Exactly the same physical reasoning applies to the present cavity--graviton system. If the canonical operators are expressed in terms of the cavity annihilation and creation operators [i.e. $\widehat{q}_{c} = (\widehat{c} + \widehat{c}^{\dagger})/\sqrt{2\omega_{c}}$ and 
$\widehat{p}_{c} = -i\sqrt{\omega_{c}/2} ( \widehat{c} - \widehat{c}^{\dagger} )$], 
under the free-field evolution $\widehat{c}(\tau) = \widehat{c}(0) e^{-i\omega_{c}\tau}$ (while $\widehat{c}^{\dagger}(\tau) = \widehat{c}^{\dagger}(0) e^{+i\omega_{c}\tau}$), the quadratic combinations $\widehat{c}^{2}$ and $\widehat{c}^{\dagger\,2}$ acquire rapidly oscillating phase factors $e^{\mp 2i\omega_{c}\tau}$, whereas the photon-number operator $\widehat{c}^{\dagger}\widehat{c}$ remains stationary. Consequently, within the RWA, all double-creation and double-annihilation contributions ($\widehat{c}^{2}$ and $\widehat{c}^{\dagger\,2}$) drop out in comparison with $\widehat{c}^{\dagger}\widehat{c}$. 

\subsection{Waveguide bent in a ring}
In the one-dimensional linear cavity analyzed above, the Dirichlet boundary conditions imposed by the reflecting end mirrors fix the spatial phase of the standing waves, leaving only a single non-degenerate fundamental mode. It is instructive to examine a complementary geometry that naturally supports {\em two} degenerate fundamental modes. The simplest configuration of this kind is probably a closed waveguide bent into a ring of radius $R$ and uniform transverse cross-sectional area $S$ (so that the effective modal volume is $V = 2\pi R\, S$), where the vanishing boundary conditions at the endpoints are replaced by periodic boundary conditions along the azimuthal angle $\theta \in [0, 2\pi]$. Working in cylindrical coordinates $(\hat{r}, \hat{\theta}, \hat{z})$ and adopting the radiation (Coulomb) gauge, the vector potential can be expanded as\footnote{In our coordinate system, the connection between the cylindrical and Cartesian unit vectors is provided, as usual, by $\hat{r} = \cos{\theta}\, \hat{x} + \sin{\theta}\, \hat{y}$ and $\hat{\theta} = - \sin{\theta}\, \hat{x} + \cos{\theta}\, \hat{y}$, obeying $\hat{r} \times \hat{\theta} = \hat{z}$. Consequently, for a radially polarized vector potential $\vec{A} \parallel \hat{r}$ depending solely on the azimuthal coordinate $\theta$, the electric field $\vec{E} = -\partial_{\tau}\vec{A}$ is directed along $\hat{r}$, whereas the magnetic field $\vec{B} = \vec{\nabla} \times \vec{A}$ points along $\hat{z}$.}
\begin{equation}
\vec{A}(\vec{x}, \tau) = \hat{r} \sum_{m= 1}^{\infty} \biggl[ {\mathcal A}_{m}^{(c)}(\tau) \, u_{m}^{(c)}(\vec{x}) + 
{\mathcal A}_{m}^{(s)}(\tau) \, u_{m}^{(s)}(\vec{x})\biggr],
\label{TWOD1}
\end{equation}
where the orthonormal spatial mode functions $u_{m}^{(c)}(\vec{x})$ and $u_{m}^{(s)}(\vec{x})$ are both periodic in $\theta$:
\begin{equation} 
u_{m}^{(c)}(\vec{x}) = \sqrt{2/V} \cos{(m\, \theta)}, \qquad u_{m}^{(s)}(\vec{x}) = \sqrt{2/V} \sin{(m\, \theta)}.
\label{TWOD2}
\end{equation}
Note that within this thin-ring waveguide approximation, radial and vertical variations of the fields across the cross-section $S$ are neglected, leaving the azimuthal dependence on $\theta$ as the sole spatial variation; accordingly, the spatial gradient reduces to $\vec{\nabla} = (\hat{\theta}/R)\partial_{\theta}$ (with $\vec{\nabla}\cdot\vec{A} = 0$ satisfied identically). Using $\vec{\nabla} \times \bigl(f(\theta)\hat{r}\bigr) = -(1/R)(\partial_{\theta} f)\hat{z}$, it follows directly from Eqs.~(\ref{TWOD1})--(\ref{TWOD2}) that the classical electric and magnetic fields inside the ring are given by
\begin{eqnarray}
\vec{E}(\vec{x},\tau) &=& - \sqrt{2/V} \, \hat{r} \, \sum_{m=1}^{\infty} \biggl[ p_{m}^{(c)}\, \cos{(m \theta)} + p_{m}^{(s)} \sin{(m\theta)} \biggr],
\label{TWOD3}\\
\vec{B}(\vec{x},\tau) &=&  \sqrt{2/V} \, \hat{z} \, \sum_{m=1}^{\infty} \biggl[\omega_{m} \,q_{m}^{(c)}\, \sin{(m \theta)} - \omega_{m} \, q_{m}^{(s)} \cos{(m\theta)} \biggr],
\label{TWOD4}
\end{eqnarray}
where $\omega_{m} = m/R$ denotes the discrete eigenfrequency of the $m$-th azimuthal harmonic. Here, the canonical coordinates and conjugate momenta are defined by $q_{m}^{(c)}(\tau) = {\mathcal A}_{m}^{(c)}(\tau)$, $q_{m}^{(s)}(\tau) = {\mathcal A}_{m}^{(s)}(\tau)$, $p_{m}^{(c)}(\tau) = {\mathcal A}_{m}^{(c)\prime}(\tau)$, and $p_{m}^{(s)}(\tau) = {\mathcal A}_{m}^{(s)\prime}(\tau)$, where, as usual, the prime denotes a differentiation with respect to conformal time $\tau$. Integrating the electromagnetic energy density $\frac{1}{2}(\vec{E}^{2} + \vec{B}^{2})$ over the ring volume $V$ and using the orthogonality of the sine and cosine harmonics on $[0, 2\pi]$, we immediately obtain the free cavity Hamiltonian of Eq.~(\ref{ONEDBaa}):
\begin{equation}
H_{c}(\tau) = \frac{1}{2} \sum_{m =1}^{\infty} \sum_{\sigma = s, \, c}\biggl[ p_{m}^{(\sigma)\, 2} + \omega_{m}^2 \, 
q_{m}^{(\sigma)\, 2} \biggr].
\label{TWOD5}
\end{equation}
The classical normal-mode variables are then promoted to Hermitian operators, $p_{m}^{(\sigma)} \to \widehat{p}_{m}^{(\sigma)}$ and $q_{m}^{(\sigma)} \to \widehat{q}_{m}^{(\sigma)}$, satisfying the canonical equal-time commutation relations $[\widehat{q}_{m}^{(\sigma)}, \, \widehat{p}^{(\sigma^{\prime})}_{n}] = i \delta_{m\,n} \delta_{\sigma\, \sigma^{\prime}}$. Unlike the linear resonator, the rotational symmetry of Eq.~(\ref{TWOD5}) implies that each harmonic order $m$ is twofold degenerate; in particular, the lowest-lying manifold ($m = 1$) admits two orthogonal fundamental modes sharing the exact same eigenfrequency $\omega_{c} = 1/R$.

To evaluate the graviton--photon interaction Hamiltonian for this ring geometry, we take the tensor perturbation to propagate along a unit wavevector $\hat{k}$ lying in the local $(\hat{r}, \hat{z})$ plane at an angle $\delta$ relative to $\hat{r}$. In full analogy with the one-dimensional cavity, we parameterize the right-handed orthonormal triad $(\hat{m}, \hat{n}, \hat{k})$ as
\begin{equation}
\hat{m} = \hat{\theta}, \qquad \hat{n} = - \sin{\delta}\, \hat{r} + \cos{\delta}\, \hat{z}, \qquad \hat{k} = \cos{\delta}\, \hat{r} + \sin{\delta}\, \hat{z},
\label{TWOD6}
\end{equation}
which obeys the required orientation $\hat{m} \times \hat{n} = \hat{k}$ (note that the local cylindrical triad satisfies $\hat{\theta} \times \hat{r} = -\hat{z}$ and $\hat{\theta} \times \hat{z} = \hat{r}$). Because both $\vec{E} \parallel \hat{r}$ and $\vec{B} \parallel \hat{z}$ are strictly orthogonal to $\hat{m} = \hat{\theta}$, substituting Eq.~(\ref{TWOD6}) into the tensor polarization definitions of Eq.~(\ref{ONED5}) yields
\begin{equation}
{\mathcal C}_{\oplus}(\hat{m},\hat{n}, \hat{k}) = - \widehat{E}^2 \sin^{2}{\delta} - \widehat{B}^2 \cos^{2}{\delta}, \qquad 
{\mathcal C}_{\otimes}(\hat{m},\hat{n}, \hat{k}) = 0.
\label{TWOD7}
\end{equation}
All the steps developed in the previous example---including the long-wavelength limit ($k R \ll 1$) in which the gravitational phase varies negligibly around the ring---can now be adapted directly to the geometry defined by Eqs.~(\ref{TWOD6})--(\ref{TWOD7}). Choosing, for the sake of simplicity, $\delta = \pi/2$ (so that the gravitational wave propagates along $\hat{z}$, normal to the plane of the ring, and couples purely to the radial electric field via ${\mathcal C}_{\oplus} = -\widehat{E}^{2}$), the spatial integration of $\cos^{2}\theta$ and $\sin^{2}\theta$ around the circumference leaves the two fundamental modes decoupled in their quadratic energy density. Restricting attention to this two-mode fundamental subspace ($\omega_{c} = 1/R$) and integrating over the graviton wavevectors, the interaction Hamiltonian takes the form\footnote{Notice that upon relabeling the two degenerate fundamental ring modes $(\widehat{c}_{c}, \widehat{c}_{s}) \to (\widehat{c}_{i}, \widehat{c}_{s})$ as idler and signal channels, Eq.~(\ref{TWOD8}) reproduces the exact two-mode ring-cavity interaction Hamiltonian of Eq.~(\ref{SUA1}) that underlies the hybrid $SU(1,1)$ interferometric architecture analyzed in Sec.~\ref{sec6}.}
\begin{equation}
\widehat{H}_{c\, g} = g\, \bigl[ (\widehat{c}_{c} - \widehat{c}_{c}^{\,\,\dagger})^2  + (\widehat{c}_{s} - \widehat{c}_{s}^{\,\,\dagger})^2 \bigr] \bigl( \widehat{a} + \widehat{b}^{\dagger} + \widehat{a}^{\dagger} + \widehat{b}\bigr), 
\label{TWOD8}
\end{equation}
where $[\widehat{c}_{c}, \widehat{c}_{c}^{\dagger}] = [\widehat{c}_{s}, \widehat{c}_{s}^{\dagger}] = 1$ are the bosonic annihilation and creation operators associated with the two degenerate cosine and sine fundamental modes via
\begin{equation}
\widehat{q}^{(\sigma)}= (\widehat{c}_{\sigma} + \widehat{c}_{\sigma}^{\dagger})/\sqrt{2 \omega_{c}} , \qquad 
\widehat{p}^{(\sigma)} = - i \sqrt{\omega_{c}/2} \bigl(  \widehat{c}_{\sigma} - \widehat{c}_{\sigma}^{\dagger}\bigr),
\label{TWOD9}
\end{equation}
with $\sigma = c,\, s$ (and where $\widehat{a}, \widehat{b}$ denote the collective graviton operators). Applying the rotating-wave approximation to Eq.~(\ref{TWOD8}) discards the rapidly oscillating double-creation and double-annihilation terms $\widehat{c}_{\sigma}^{\,2}$ and $\widehat{c}_{\sigma}^{\dagger\, 2}$, reducing the effective interaction to the number-conserving form $(\widehat{c}_{c}^{\,\dagger} \,\widehat{c}_{c} + \widehat{c}_{s}^{\,\dagger} \widehat{c}_{s})\, ( \widehat{a} + \widehat{b}^{\dagger} + \widehat{a}^{\dagger} + \widehat{b})$.

In summary, as demonstrated by the two geometries analyzed above, restricting our analysis to the fundamental mode of the resonator is physically well motivated rather than a mere simplifying assumption. In the long-wavelength regime (relevant to cosmological relic gravitons), the characteristic graviton wavelength far exceeds the linear dimensions $L$ (or $R$) of the cavity ($k L \ll 1$, so that the transverse window functions introduced in Eq.~(\ref{ONED10}) approach unity). Thus, the primordial tensor inhomogeneities act as an effectively uniform field across the entire resonator volume. Because the graviton--photon interaction Hamiltonian of Eq.~(\ref{ONED3}) is governed by the overlap integral between this spatially uniform gravitational strain and the quadratic electromagnetic stress-energy tensor, the lowest-order spatial profiles (such as the nodeless standing-wave harmonic of the linear cavity or the $m = 1$ azimuthal harmonics of the ring waveguide) maximize the volume coupling. By contrast, higher-order spatial harmonics ($n, m > 1$) undergo rapid sign reversals across their alternating phase lobes; integrating a nearly constant tidal field against these higher-multipole distributions induces severe geometric cancellation, suppressing their effective couplings by powers of $k L \ll 1$ (and by higher-order derivatives of the window functions). Furthermore, from a quantum-optical standpoint, the fundamental mode typically exhibits the smallest beam divergence, the lowest diffraction and scattering losses, and consequently the highest quality factor $Q$ \cite{loudon}. As we shall exploit in Sec.~\ref{sec4}, this spectral isolation allows an external monochromatic coherent pump to resonantly populate a single targeted fundamental frequency $\omega_{c}$, while higher-order cavity modes (separated in frequency by multiples of the free spectral range) oscillate far off resonance and remain dynamically decoupled under the rotating-wave approximation.

\renewcommand{\theequation}{4.\arabic{equation}}
\setcounter{equation}{0}
\section{Strongly driven cavity photon}
\label{sec4}
From the geometries examined in the previous section, it follows that a direct, unassisted coupling between cavity photons and relic gravitons leaves the photon-number statistics completely dictated by the initial state of the optical modes, rendering the photonic correlations entirely insensitive to the quantum correlations of the gravitational background\footnote{The fundamental reason for this decoupling is that, within the rotating-wave approximation, the bare optomechanical-type interaction Hamiltonian commutes identically with the cavity photon-number operator $\widehat{n}_{c} = \widehat{c}^{\,\dagger}\,\widehat{c}$ (and with the individual mode numbers $\widehat{c}_{c}^{\,\dagger}\widehat{c}_{c}$ and $\widehat{c}_{s}^{\,\dagger}\widehat{c}_{s}$ in the ring geometry), thereby conserving all normal-ordered photon-number moments during the evolution, as already anticipated in Sec.~\ref{sec2}.}. This situation changes radically, however, once the cavity photons are strongly driven by an external coherent laser source: displacing the optical field breaks photon-number conservation for the quantum fluctuations and opens the red- and blue-sideband channels through which graviton correlations can be imprinted onto light, an analysis to which we now turn.

\subsection{Bright and dark modes}
Before introducing the external laser drive, the full Hamiltonian governing the quantized cavity mode $\widehat{c}$ and the two opposite-momentum relic graviton modes $\widehat{a}$ and $\widehat{b}$ takes the compact form
\begin{equation}
\widehat{H} = \omega_{c} \, \widehat{c}^{\, \dagger} \widehat{c} + \omega_{g} ( \widehat{a}^{\dagger} \widehat{a} + 
\widehat{b}^{\dagger} \widehat{b}) + i\, {\mathcal H} (\widehat{a}^{\dagger} \widehat{b}^{\dagger} -  \widehat{a} \,\widehat{b}) + g \bigl[(\widehat{c} - \widehat{c}^{\dagger})^2 \sin^2{\gamma} - (\widehat{c} + \widehat{c}^{\dagger})^2 \cos^2{\gamma}\bigr] (\widehat{a} + \widehat{b}^{\dagger} + \widehat{a}^{\dagger} + \widehat{b}).
\label{DRIVA1}
\end{equation}
Without loss of generality, the explicit form of Eq.~(\ref{DRIVA1}) can be simplified through two physically transparent steps. First, we set the graviton propagation angle to $\gamma \to \pi/2$, corresponding to a tensor disturbance propagating along the $\hat{z}$-axis ($\hat{k} = \hat{z}$) so that the interaction couples exclusively to the squared electric-field quadrature $(\widehat{c} - \widehat{c}^{\dagger})^2$. Second, we neglect the term proportional to the conformal Hubble rate ${\mathcal H} = a^{\prime}/a = a\, H$ since the parametric amplification of relic gravitons from the vacuum occurred during the early inflationary and decelerated stages of expansion, whereas the cavity interaction takes place in the present-day universe over laboratory timescales. These scales are vastly shorter than the Hubble time (${\mathcal H} \ll \omega_{g}, \omega_{c}$) so that cosmological particle production is completely frozen during the measurement, with the primordial squeezing encoded entirely in the initial quantum state of the gravitons. Under these conditions, Eq.~(\ref{DRIVA1}) reduces to:
\begin{equation}
\widehat{H} = \omega_{c} \, \widehat{c}^{\, \dagger} \widehat{c} + \omega_{g} ( \widehat{a}^{\dagger} \widehat{a} + 
\widehat{b}^{\dagger} \widehat{b}) + g (\widehat{c} - \widehat{c}^{\dagger})^2 (\widehat{a} + \widehat{b}^{\dagger} + \widehat{a}^{\dagger} + \widehat{b}).
\label{DRIVA2}
\end{equation}
The three-mode Hamiltonian of Eq.~(\ref{DRIVA2}) can be further simplified by performing a canonical  rotation from the individual graviton modes $(\widehat{a}, \widehat{b})$ into collective symmetric (bright) and antisymmetric (dark) combinations\footnote{The operators $\widehat{a}_{\pm}$ in Eq.~(\ref{DRIVA3}) obey standard bosonic canonical commutation relations, $[\widehat{a}_{\pm}, \widehat{a}_{\pm}^{\dagger}] = 1$ and $[\widehat{a}_{+}, \widehat{a}_{-}] = [\widehat{a}_{+}, \widehat{a}_{-}^{\dagger}] = 0$.}:
\begin{equation}
\widehat{a}_{+} = (\widehat{a} + \widehat{b})/\sqrt{2}, \qquad \widehat{a}_{-}  = (\widehat{a} - \widehat{b})/\sqrt{2}.
\label{DRIVA3}
\end{equation}
The decomposition of Eq.~(\ref{DRIVA3}) is analogous to the bright- and dark-mode decomposition employed in multi-mode cavity optomechanics, where, however, the orthogonal combinations involve optical or mechanical resonators rather than gravitons (see, e.g., \cite{CCCAV1,CCCAV2,CCCAV3}). In this collective basis, the free graviton Hamiltonian remains diagonal while the interaction quadrature depends solely on the symmetric mode:
\begin{equation}
\widehat{a}^{\dagger} \, \widehat{a} + \widehat{b}^{\dagger} \, \widehat{b} = \widehat{a}_{+}^{\dagger} \widehat{a}_{+} + \widehat{a}_{-}^{\dagger} \widehat{a}_{-}, \qquad \widehat{a} + \widehat{a}^{\dagger} + \widehat{b} + \widehat{b}^\dagger = \sqrt{2}(\widehat{a}_{+}  + \widehat{a}_{+}^{\dagger}).
\label{DRIVA4}
\end{equation}
Although the canonical transformation of Eqs.~(\ref{DRIVA3})--(\ref{DRIVA4}) is not mandatory, it provides a  structural simplification: because the cavity mode couples exclusively to the symmetric quadrature $(\widehat{a}_{+} + \widehat{a}_{+}^{\dagger})$, the antisymmetric dark mode $\widehat{a}_{-}$ decouples identically from all interactions from the very beginning. Substituting $\widehat{a}_{\pm}$ into Eq.~(\ref{DRIVA2}), the total Hamiltonian splits into two non-interacting sectors, $\widehat{H} = \widehat{H}_{+} + \widehat{H}_{-}$, where $\widehat{H}_{+}$ and $\widehat{H}_{-}$ govern, respectively, the bright and dark sectors:
\begin{equation}
\widehat{H}_{+} =  \omega_{c} \, \widehat{c}^\dagger\, \widehat{c} + 
\omega_{g} \widehat{a}_{+}^{\dagger} \, \widehat{a}_{+}   + \overline{g}(\widehat{c} - \widehat{c}^\dagger)^2 (\widehat{a}_{+}  + \widehat{a}_{+}^{\dagger}), \qquad  \widehat{H}_{-} =  \omega_{g} \,\widehat{a}_{-}^{\dagger} \, \widehat{a}_{-},
\label{DRIVA5}
\end{equation}
with $\overline{g} = \sqrt{2}\, g$. From this point onward, the dark mode $\widehat{a}_{-}$ undergoes purely free harmonic evolution, and all non-trivial dynamics between the bright graviton mode and the fundamental mode of the cavity are encoded in $\widehat{H}_{+}$. In this way, the original three-mode problem is reduced without approximation to an exact two-mode system, which we shall next analyze under strong coherent driving. As a result of the discrete mode description the coupling 
between the cavity mode and the gravitons inherits a volume dependence; therefore now $\overline{g}$ is given by
\begin{equation}
\overline{g} = \frac{\omega_{c} \, \ell_{P}}{4 \sqrt{2}  \sqrt{V\,\omega_{g}}}.
\label{coupl1}
\end{equation}
where we recalled that the scale factor at the present time is normalized to $1$.
The dimensionless analog of Eq. (\ref{coupl1}) is obtained from the ratio between $\overline{g}$ and $\omega_{g}$
\begin{equation}
\frac{\overline{g}}{\omega_{g}} = \frac{\ell_{P} \, \omega_{c}}{ 4 \sqrt{2} \,\sqrt{V \, \omega_{g}^3}} = {\mathcal O}\biggl(10^{-14}\biggr) \biggl(\frac{\omega_{c}}{10^{2}\, \mathrm{THz}}\biggr) \biggl(\frac{\omega_{g}}{\mathrm{Hz}}\biggr)^{-3/2} \, \biggl(\frac{V}{\mathrm{cm}^3}\biggr)^{-1/2}.
\label{coupl2}
\end{equation}
As stressed above in the introductory section the frequencies of the gravitons range between ${\mathcal O}(\mathrm{aHz})$ and the THz. To put the benchmark scaling of Eq.~(\ref{coupl2}) into perspective, it is instructive to examine realistic parameter regimes for the resonator frequency $\omega_{c}$ and effective modal volume $V$ across standard cavity architectures. In the optical and near-infrared domains ($\omega_{c} \sim 10^{2}\text{--}10^{3}\,\mathrm{THz}$, corresponding to wavelengths $\lambda_{c} \sim 0.3\text{--}3\,\mu\mathrm{m}$), conventional Fabry--P\'erot resonators with millimeter-to-centimeter lengths and focused Gaussian beam span effective modal volumes $V \sim 10^{-4}\text{--}1\,\mathrm{cm}^{3}$, whereas high-finesse dielectric microcavities (or photonic-crystal resonators) can compress the electromagnetic mode down to $V \sim 10^{-11}\text{--}10^{-6}\,\mathrm{cm}^{3}$, boosting $\overline{g}/\omega_{g}$ by three to five orders of magnitude relative to the $\mathrm{cm}^{3}$ reference scale. Conversely, superconducting microwave cavities employed in circuit QED and resonant haloscope searches operate at substantially lower frequencies ($\omega_{c} \sim 1\text{--}100\,\mathrm{GHz}$) with larger physical volumes ($V \sim 1\text{--}10^{4}\,\mathrm{cm}^{3}$), which suppresses the bare coupling by an additional factor of $10^{-4}\text{--}10^{-6}$ at fixed graviton frequency, though this penalty can be partially offset by larger intracavity coherent photon numbers $|\alpha_{0}|^{2}$. Regardless of the specific architecture, maintaining the validity of the long-wavelength dipole approximation (${\mathcal W}(k L_{\perp}, \gamma) \to 1$) imposes the geometric upper bound $V^{1/3} \ll \omega_{g}^{-1}$, which is automatically satisfied across the entire sub-$\mathrm{MHz}$ band for tabletop resonators while restricting $\mathrm{GHz}\text{--}\mathrm{THz}$ graviton searches to sub-millimeter or microscopic cavities.

\subsection{Driving term and Mollow transformation}
To unlock the interaction between the cavity field and the bright graviton mode $\widehat{a}_{+}$ in Eq.~(\ref{DRIVA5}), we assume that the resonator is strongly pumped by an external monochromatic laser and perform a Mollow transformation\footnote{By this we mean a unitary displacement that separates the macroscopic classical coherent amplitude $\alpha_{0}(\tau)$ from the quantized field fluctuations $\delta\widehat{c}$ via $\widehat{c} \to \alpha(\tau) + \widehat{c}$}. Rooted in Glauber's coherent-state displacement formalism \cite{QQ6} and in the quantum theory of parametric amplification of Refs.~\cite{PARM1,PARM2,PARM3}, this unitary transformation was formalized by Mollow \cite{PARM4,PARM5} to analyze strongly driven quantum systems by absorbing the classical driving field into a displaced frame. Expanding the quadratic cavity operator $(\widehat{c} - \widehat{c}^{\dagger})^2$ in $\widehat{H}_{+}$ around the large coherent background ($|\alpha_{0}| \gg 1$) linearizes the interaction in the quantum fluctuations $\delta\widehat{c}$ and enhances the effective coupling by $|\alpha_{0}|$, thereby generating the red- and blue-sideband Hamiltonians that transfer the gravitons' second-order coherence onto the cavity photons.

The nonlinear three-wave mixing Hamiltonian of Eq.~(\ref{DRIVA5}) yields a tunable, effectively linear interaction between $\widehat{c}$ and $\widehat{a}_{+}$ when a strong classical coherent drive is applied. In this physical regime, the interaction can be linearized around a macroscopic coherent amplitude. We then couple the cavity mode $\widehat{c}$ to an external monochromatic drive (e.g., a laser or microwave pump) of frequency $\omega_{d}$ and complex amplitude $\varepsilon_{d}$, described by the driving Hamiltonian:
\begin{equation}
\widehat{H}_{d} = i \bigl(\varepsilon_{d} e^{-i\omega_{d} \tau} \widehat{c}^{\dagger} - \varepsilon_{d}^{\ast} e^{i\omega_{d} \tau} \widehat{c} \bigr).
\label{DRIVA6}
\end{equation}
Equation~(\ref{DRIVA6}) models, for instance, a coherent laser beam entering the resonator and pumping photons into the cavity mode $\widehat{c}$. When the drive is strong (i.e., when $|\varepsilon_{d}|$ is large), the mode $\widehat{c}$ acquires a large classical steady-state oscillation $\alpha(\tau) = \alpha_{0} e^{-i\omega_{d} \tau}$, where $\alpha_{0} = |\alpha_{0}|e^{i\phi}$ is determined by the classical equations of motion\footnote{These equations may also incorporate a phenomenological cavity decay rate $\kappa_{c}$; in that case, the steady-state amplitude reads $\alpha_{0} = i\varepsilon_{d}/[\kappa_{c}/2 + i(\omega_{c} - \omega_{d})]$.}.
We now analyze the total Hamiltonian $\widehat{H}_{t} = \widehat{H}_{+} + \widehat{H}_{d}$ given by the sum of  Eqs.~(\ref{DRIVA5}) and (\ref{DRIVA6}). Rather than simply substituting $\widehat{c} \simeq \alpha(\tau) + \widehat{c}$ heuristically (as is often done without much discussion), it is preferable to avoid shortcuts and perform an exact unitary change of frame by defining the transformed state $|\Psi\rangle = \widehat{{\mathcal D}}_{c}^{\dagger}(\alpha) \, |\psi\rangle$, where $\widehat{{\mathcal D}}_{c}(\alpha) \equiv \widehat{{\mathcal D}}_{c}[\alpha(\tau)]$ denotes the time-dependent Glauber displacement operator:
\begin{equation}
\widehat{{\mathcal D}}_{c}[\alpha(\tau)] = e^{\alpha(\tau) \widehat{c}^{\,\dagger} - \alpha^{\ast}(\tau) \widehat{c}} = e^{-|\alpha(\tau)|^2/2} \, e^{\alpha(\tau) \widehat{c}^{\dagger}} \, e^{-\alpha^{\ast}(\tau) \widehat{c}}.
\label{DRIVA7}
\end{equation}
The two equivalent representations of the Glauber operator in Eq.~(\ref{DRIVA7}) are related by the Baker--Campbell--Hausdorff (BCH) formula. Under a time-dependent unitary transformation, the effective Hamiltonian governing the evolution of $|\Psi\rangle$ becomes
\begin{equation}
\widehat{H}_{\alpha} = \widehat{{\mathcal D}}_{c}^{\dagger}(\alpha) \, \widehat{H}_{t} \, \widehat{{\mathcal D}}_{c}(\alpha) - i \, \widehat{{\mathcal D}}_{c}^{\dagger}(\alpha) \frac{\partial}{\partial \tau} \, \widehat{{\mathcal D}}_{c}(\alpha),
\label{DRIVA8}
\end{equation}
where, as already established, a prime denotes differentiation with respect to $\tau$. Differentiating the normal-ordered BCH form in Eq.~(\ref{DRIVA7}) with respect to $\tau$ yields
\begin{equation}
\frac{\partial}{\partial \tau}\widehat{{\mathcal D}}_{c}(\alpha) = \left[ \alpha^{\,\prime} \,\widehat{c}^{\,\dagger} - \alpha^{\ast\,\prime}\widehat{c} + \frac{1}{2}\left(\alpha\,\alpha^{\ast\,\prime} - \alpha^{\prime}\,\alpha^{\ast}\right) \right] \widehat{{\mathcal D}}_{c}(\alpha).
\label{DRIVA8a}
\end{equation}
Recalling now that $e^{\alpha\widehat{c}^{\dagger}} \widehat{c} e^{-\alpha\widehat{c}^{\dagger}} = \widehat{c} - \alpha$ and multiplying Eq.~(\ref{DRIVA8a}) on the left by $-i\widehat{{\mathcal D}}_{c}^{\dagger}(\alpha)$, we obtain:
\begin{equation}
-i\widehat{{\mathcal D}}_{c}^{\dagger}(\alpha) \, \frac{\partial}{\partial \tau}\widehat{{\mathcal D}}_{c}(\alpha) = -i\,\alpha^{\prime} \,\widehat{c}^{\,\dagger} + i\, \alpha^{\ast\,\prime}\,\widehat{c} - \frac{i}{2}\left(\alpha\, \alpha^{\ast\, \prime} - \alpha^{\prime}\, \alpha^{\ast}\right).
\label{DRIVA8b}
\end{equation}
Using Eq.~(\ref{DRIVA8b}), the explicit expression of Eq.~(\ref{DRIVA8})
 can be written in the following manner:
\begin{equation}
\widehat{H}_{\alpha} = \omega_{c} \, \widehat{c}^{\,\,\dagger} \, \widehat{c} + \omega_{g} \, \widehat{a}_{+}^{\,\dagger} \, \widehat{a}_{+} + 2\, \overline{g} \, (\alpha - \alpha^{\ast}) \, ( \widehat{c} - \widehat{c}^{\,\,\dagger}) ( \widehat{a}_{+} + \widehat{a}_{+}^{\dagger}) + \widehat{H}^{(s)}_{\alpha},
\label{DRIVA9}
\end{equation}
where the subleading terms have been collected in $\widehat{H}^{(s)}_{\alpha}$:
\begin{eqnarray} 
\widehat{H}^{(s)}_{\alpha} &=& \omega_{c} | \alpha|^2 + \frac{i}{2}\biggl( \alpha^{\ast\,\prime}\, \alpha
- \alpha^{\prime} \, \alpha^{\ast}\biggr) + i \biggl(\varepsilon_{d} \, \alpha^{\ast} e^{-i\, \omega_{d} \tau} - 
\varepsilon_{d}^{\ast} \, \alpha e^{i \,\omega_{d} \tau} \biggr)
\nonumber\\
&+& i \biggl( \alpha^{\ast\, \prime} \, \widehat{c} - \alpha^{\prime} \, \widehat{c}^{\,\,\dagger}\biggr) +
i \biggl(\varepsilon_{d} \, e^{- i \omega_{d} \tau} \widehat{c}^{\,\,\dagger} - \varepsilon_{d}^{\ast} \,e^{ i \omega_{d} \tau} \widehat{c}\biggr) + \omega_{c}\biggl( \alpha^{\ast} \widehat{c} + \alpha \widehat{c}^{\dagger}\biggr)
\nonumber\\
&+& \overline{g} ( \alpha - \alpha^{\ast})^2 ( \widehat{a}_{+} + \widehat{a}_{+}^{\dagger}) + 
\overline{g}  ( \widehat{c} - \widehat{c}^{\,\,\dagger})^2\,\, ( \widehat{a}_{+} + \widehat{a}_{+}^{\dagger}).
\label{DRIVA10}
\end{eqnarray}
Combining the terms that are linear in $\widehat{c}$ (and in $\widehat{c}^{\,\dagger}$) across Eqs.~(\ref{DRIVA9}) and (\ref{DRIVA10}), we observe that they multiply a common factor whose vanishing yields the classical equation of motion for the coherent amplitude $\alpha(\tau)$:
\begin{equation}
i\,\alpha^{\,\prime} = \omega_{c} \, \alpha + i\,\varepsilon_{d} \,e^{-i\omega_{d} \tau} - 2\, \overline{g}\,(\alpha - \alpha^{\ast})(\widehat{a}_{+}^{\dagger} + \widehat{a}_{+}),
\label{DRIVA11}
\end{equation}
where the last term accounts for the quantum backreaction of the bright graviton mode $\widehat{a}_{+}$ and can be safely neglected since it is suppressed at ${\mathcal O}(\overline{g})$. In the presence of a cavity decay rate $\kappa_{c}$, the cavity frequency in Eq.~(\ref{DRIVA11}) is shifted according to $\omega_{c} \to \omega_{c} - i \kappa_{c}/2$. In the lossless limit ($\kappa_{c} \to 0$), the steady-state solution of Eq.~(\ref{DRIVA11}) takes the harmonic form $\alpha(\tau) = \alpha_{0} e^{- i\, \omega_{d} \tau}$, with complex amplitude $\alpha_{0} = |\alpha_{0}|\, e^{i\phi} = i \varepsilon_{d}/(\omega_{d} - \omega_{c})$. In the strong-driving regime where the intracavity coherent amplitude is large ($|\alpha_{0}| \gg 1$, i.e., $|\varepsilon_{d}| \gg |\omega_{d} - \omega_{c}|$), the quadratic fluctuation interaction at the end of Eq.~(\ref{DRIVA10}) is parametrically suppressed relative to the drive-enhanced linearized coupling in Eq.~(\ref{DRIVA9}):
\begin{equation}
2\, \overline{g}\, |\alpha - \alpha^{\ast}|\, \bigl|\langle \widehat{c} - \widehat{c}^{\,\dagger} \rangle\bigr| \gg \overline{g}\, \bigl|\langle (\widehat{c} - \widehat{c}^{\,\dagger})^2 \rangle\bigr|.
\label{DRIVA12}
\end{equation}
We finally remark on the zeroth-order classical forcing term appearing on the third line of Eq.~(\ref{DRIVA10}). Substituting the steady-state coherent amplitude $\alpha(\tau) = \alpha_{0} e^{-i\omega_{d}\tau}$ into this contribution yields a classical radiation-pressure drive that acts directly on the bright graviton mode $\widehat{a}_{+}$:
\begin{equation}
\widehat{H}_{\text{force}}(\tau) = \overline{g}\left(\alpha_{0} e^{-i\omega_{d} \tau} - \alpha_{0}^{\ast} e^{i\omega_{d} \tau}\right)^2 \left(\widehat{a}_{+}^{\,\dagger} + \widehat{a}_{+}\right) = \overline{g}\left[ \alpha_{0}^2 e^{-2i\omega_{d} \tau} + (\alpha_{0}^{\ast})^2 e^{2i\omega_{d} \tau} - 2|\alpha_{0}|^2 \right]\left(\widehat{a}_{+}^{\,\dagger} + \widehat{a}_{+}\right).
\label{DRIVA12b}
\end{equation}
The rapidly oscillating harmonics at $\pm 2\omega_{d}$ average out under the rotating-wave approximation (since $2\omega_{d} \sim 2\omega_{c} \gg \omega_{g}$), whereas the static force $-2\overline{g}|\alpha_{0}|^2(\widehat{a}_{+}^{\,\dagger} + \widehat{a}_{+})$ merely shifts the equilibrium quadrature of the mode $\widehat{a}_{+}$ by a constant displacement\footnote{ Because $\delta\beta$ is a $c$-number, this static offset is completely removed by applying a time-independent Glauber displacement $\widehat{{\mathcal D}}_{a_{+}}(\delta\beta)$ to the bright graviton mode, leaving the linearized sideband dynamics unaltered.} $\delta\beta = 2\overline{g}|\alpha_{0}|^2/\omega_{g}$.

\subsection{Red and blue sidebands}
The linearized interaction between the bright graviton mode and the cavity field has been established from the analysis of the Mollow transformation; thus the effective Hamiltonian can now be rewritten by separating, as customary, the free and interacting parts of $\widehat{H}_{\alpha}$, i.e. $\widehat{H}_{\alpha} = \widehat{H}_{0} + \widehat{H}_{I}$, where
\begin{eqnarray}
\widehat{H}_{0} &=& \omega_{c} \,\widehat{c}^{\, \dagger}\,\, \widehat{c} + \omega_{g} \,\, \widehat{a}_{+}^{\, \dagger}\,\,\widehat{a}_{+},  
\label{RB1}\\
\widehat{H}_{I} &=& 2 \,\overline{g} \,\, (\alpha - \alpha^{\ast})\,\,( \widehat{c} - \widehat{c}^{\dagger}) \,\,( \widehat{a}_{+} + \widehat{a}_{+}^{\dagger}).
\label{RB2}
\end{eqnarray}
With the purpose of isolating the resonant processes, it is practical to employ the interaction picture in which the operators evolve freely under $\widehat{H}_{0}$. In explicit terms the interaction Hamiltonian (in the interaction picture) is defined by $\widehat{H}_{I}^{\mathrm{int}}(\tau) = \widehat{{\mathcal U}}_{0}^{\dagger}(\tau,\tau_{0}) \widehat{H}_{I}(\tau) \widehat{{\mathcal U}}_{0}(\tau,\tau_{0})$, where\footnote{Under this unitary evolution, the annihilation operators acquire free harmonic phases, $\widehat{c} \to \widehat{c}\, e^{-i\omega_{c} \Delta\tau}$ and $\widehat{a}_{+} \to \widehat{a}_{+}\, e^{-i\omega_{g}\, \Delta \tau}$, while the coherent drive amplitude oscillates as $\alpha(\tau) = \alpha_{0} e^{- i \omega_{d} \Delta\tau}$ (absorbing the initial phase $e^{-i\omega_{d}\tau_{0}}$ into $\alpha_{0}$). } 
$\widehat{{\mathcal U}}_{0}(\tau,\tau_{0}) = e^{-i\widehat{H}_{0}\Delta\tau}$ and $\Delta\tau = \tau - \tau_{0}$. 
Expanding the product of the three binomial factors in Eq.~(\ref{RB2}) yields $8$ operator terms encompassing four distinct frequency combinations and their Hermitian conjugates:
\begin{eqnarray}
\widehat{H}_{I}^{\mathrm{int}}(\tau) &=& 2\, \overline{g}\, \Big[ \alpha_{0} \,\,\widehat{c}\,\,\widehat{a}_{+}^{\dagger}\, e^{-i(\omega_{d} + \omega_{c} - \omega_{g})\Delta\tau} + \alpha_{0} \,\,\widehat{c}\,\,\widehat{a}_{+} \,\,e^{-i(\omega_{d} + \omega_{c} + \omega_{g})\Delta\tau} 
\nonumber\\
&-& \alpha_{0} \,\,\widehat{c}^{\,\dagger}\,\,\widehat{a}_{+}^{\dagger} \,\,e^{-i(\omega_{d} - \omega_{c} - \omega_{g})\Delta\tau} 
- \alpha_{0} \,\,\widehat{c}^{\,\dagger}\,\,\widehat{a}_{+} \,\,e^{-i(\omega_{d} - \omega_{c} + \omega_{g})\Delta\tau} 
\nonumber\\
&-& \alpha_{0}^{\ast}\,\,\widehat{c}\,\,\widehat{a}_{+}^{\dagger} \,\, e^{i(\omega_{d} - \omega_{c} + \omega_{g})\Delta\tau} 
- \alpha_{0}^{\ast} \,\,\widehat{c}\,\,\widehat{a}_{+} \,\, e^{i(\omega_{d} - \omega_{c} - \omega_{g})\Delta\tau} 
\nonumber\\
&+& \alpha_{0}^{\ast}\,\,\widehat{c}^{\,\,\dagger}\widehat{a}_{+}^{\,\,\dagger}\,\,e^{i(\omega_{d} + \omega_{c} + \omega_{g})\Delta\tau} + \alpha_{0}^{\ast} \,\,\widehat{c}^{\,\dagger}\,\,\widehat{a}_{+} \,\,e^{i(\omega_{d} + \omega_{c} - \omega_{g})\Delta\tau} \Big].
\label{RB3}
\end{eqnarray}
Depending on how the external pump frequency $\omega_{d}$ is tuned relative to $\omega_{c}$ and $\omega_{g}$, specific terms in Eq.~(\ref{RB3}) become stationary while the remaining rapidly oscillating contributions average out under the rotating-wave approximation. To realize a state-swap (beam-splitter) interaction between $\widehat{c}$ and $\widehat{a}_{+}$, Eq.~(\ref{RB3}) shows that we must tune the drive frequency to the red sideband\footnote{This terminology, commonly employed in quantum optics, refers to pump frequencies tuned below or above a central carrier resonance $\omega_{c}$. When $\omega_{d} < \omega_{c}$, the pump is detuned to the red sideband; conversely, when $\omega_{d} > \omega_{c}$, it is detuned to the blue sideband.}, namely $\omega_{d} = \omega_{c} - \omega_{g}$ (in the standard cavity-optomechanical regime $\omega_{c} > \omega_{g}$), which renders the fourth and fifth terms stationary.

As a consequence of this choice of $\omega_{d}$, two classes of terms emerge in Eq.~(\ref{RB3}): {\em resonant terms} and {\em fast-oscillating terms}. Defining the pump--cavity detuning as $\Delta = \omega_{d} - \omega_{c}$, the red-sideband condition $\omega_{d} = \omega_{c} - \omega_{g}$ (with $\omega_{c} > \omega_{g}$) corresponds to a negative detuning $\Delta = -\omega_{g}$, meaning that each incoming drive photon lacks an energy $\omega_{g}$ to reach the cavity resonance and must absorb a graviton quantum to scatter into the resonator. For this tuning, the stationary exponents in Eq.~(\ref{RB3}) satisfy $\pm(\omega_{d} - \omega_{c} + \omega_{g}) = 0$, selecting the resonant terms $-2\,\overline{g}\,\alpha_{0}\,\widehat{c}^{\,\dagger}\widehat{a}_{+}$ and its Hermitian conjugate, $-2\,\overline{g}\,\alpha_{0}^{\ast}\,\widehat{c}\,\widehat{a}_{+}^{\dagger}$. Besides these stationary contributions, all remaining terms oscillate rapidly at frequencies $\pm 2\omega_{g}$, $\pm 2\omega_{c}$, or $\pm 2(\omega_{c} - \omega_{g})$ and can therefore be neglected under the rotating-wave approximation (RWA). Strictly speaking, this approximation holds in the weak-coupling regime $G = 2\,\overline{g}\,|\alpha_{0}| \ll \min\bigl(2\omega_{g}, \, 2\omega_{c}, \, 2|\omega_{c} - \omega_{g}|\bigr)$; in this limit, writing $\alpha_{0} = |\alpha_{0}|e^{i\phi}$, we obtain
\begin{equation}
\widehat{H}_{I}^{\mathrm{int}}(\tau) \to \widehat{H}_{\mathrm{red}} = -G \left( e^{i\phi} \,\,\widehat{c}^{\,\dagger}\,\, \widehat{a}_{+} + e^{-i\phi}\,\, \widehat{c}\,\, \widehat{a}_{+}^{\dagger} \right).
\label{RB4}
\end{equation}
 Let us now introduce the number operators associated with $\widehat{c}$ and $\widehat{a}_{+}$, namely $\widehat{n}_{c} = \widehat{c}^{\,\dagger} \widehat{c}$ and $\widehat{n}_{+} = \widehat{a}_{+}^{\,\dagger} \widehat{a}_{+}$. Neither $\widehat{n}_{c}$ nor $\widehat{n}_{+}$ commutes individually with $\widehat{H}_{\mathrm{red}}$; specifically,
\begin{equation}
[\widehat{H}_{\mathrm{red}}, \widehat{n}_{c}] = G \bigl( e^{i\phi}\widehat{c}^{\,\dagger}\widehat{a}_{+} - e^{-i\phi}\widehat{c}\,\widehat{a}_{+}^{\dagger} \bigr) \neq 0, \qquad [\widehat{H}_{\mathrm{red}}, \widehat{n}_{+}] = G \bigl( -e^{i\phi}\widehat{c}^{\,\dagger}\widehat{a}_{+} + e^{-i\phi}\widehat{c}\,\widehat{a}_{+}^{\dagger} \bigr) \neq 0.
\end{equation}
However, their sum is strictly conserved:
\begin{equation}
[ \widehat{H}_{\mathrm{red}}, \widehat{n}_{c} + \widehat{n}_{+}] = 0.
\label{RB5}
\end{equation}
The discussion leading to Eqs.~(\ref{RB4}) and (\ref{RB5}) can be repeated in the complementary regime $\omega_{c} < \omega_{g}$, where setting $\omega_{d} = \omega_{g} - \omega_{c}$ selects the first and eighth terms in Eq.~(\ref{RB3}) ($\omega_{d} + \omega_{c} - \omega_{g} = 0$). Barring minor differences (such as the overall sign in front of $G$), the physical conclusions are identical, so that the red-sideband beam-splitter regime corresponds universally to $\omega_{d} = |\omega_{c} - \omega_{g}|$.

We now turn to the blue sideband and tune the drive frequency above the cavity resonance, namely $\omega_{d} = \omega_{c} + \omega_{g}$ (corresponding to a positive pump--cavity detuning $\Delta = +\omega_{g}$, where each excess-energy drive photon scatters into a cavity photon while simultaneously creating a graviton quantum). Returning to Eq.~(\ref{RB3}), this choice renders the exponents $\pm(\omega_{d} - \omega_{c} - \omega_{g}) = 0$ stationary, thereby selecting the two-mode squeezing terms $-2\,\overline{g}\,\alpha_{0}\,\widehat{c}^{\,\dagger}\widehat{a}_{+}^{\,\dagger}$ and $-2\,\overline{g}\,\alpha_{0}^{\ast}\,\widehat{c}\,\widehat{a}_{+}$. All remaining contributions oscillate rapidly at frequencies $\pm 2\omega_{g}$, $\pm 2\omega_{c}$, or $\pm 2(\omega_{c} + \omega_{g})$. Invoking the RWA under the condition $G \ll \min(2\omega_{g}, 2\omega_{c})$, we obtain
\begin{equation}
\widehat{H}_{\mathrm{blue}} = -G \left( e^{i\phi} \widehat{c}^{\,\dagger} \,\,\widehat{a}_{+}^{\,\dagger} + e^{-i\phi} \widehat{c} \,\,\widehat{a}_{+} \right).
\label{RB6}
\end{equation}
The interaction Hamiltonian of Eq.~(\ref{RB6}) generates correlated pairs of excitations and quantum entanglement between the cavity and bright graviton modes; setting $\phi = \pi$ simply flips the overall sign to $\widehat{H}_{\mathrm{blue}} = +G(\widehat{c}^{\,\dagger}\widehat{a}_{+}^{\,\dagger} + \widehat{c}\,\widehat{a}_{+})$. In connection with Eq.~(\ref{RB6}), we note that neither $\widehat{n}_{+}$ nor $\widehat{n}_{c}$ commutes with $\widehat{H}_{\mathrm{blue}}$ ($[\widehat{H}_{\mathrm{blue}}, \widehat{n}_{+}] \neq 0$ and $[\widehat{H}_{\mathrm{blue}}, \widehat{n}_{c}] \neq 0$). Nevertheless, $\widehat{H}_{\mathrm{blue}}$ commutes with the excitation-number difference $(\widehat{n}_{c} - \widehat{n}_{+})$:
\begin{equation}
[ \widehat{H}_{\mathrm{blue}}, \widehat{n}_{c} - \widehat{n}_{+}] = 0.
\label{RB7}
\end{equation}
As detailed in Appendix~\ref{APPB} [see in particular Eq. (\ref{APPB9})], the red-sideband coupling realizes a compact $SU(2)$ number-conserving rotation analogous to a passive beam splitter, whereas the blue-sideband interaction is generated by the non-compact $SU(1,1)$ pair-creation algebra. Inspecting Eqs.~(\ref{RB4})--(\ref{RB5}) alongside Eqs.~(\ref{RB6})--(\ref{RB7}), we see that our driven cavity--graviton system interpolates between the dynamical symmetries associated, respectively, with the $SU(2)$ and $SU(1,1)$ Lie algebras. Indeed, the beam-splitter interaction governed by $\widehat{H}_{\mathrm{red}}$ is the defining building block of passive $SU(2)$ interferometers (such as Mach--Zehnder and Michelson configurations), which linearly mix two bosonic modes while conserving their total excitation number; mathematically, this number-conserving transformation corresponds to a rotation in an abstract three-dimensional Schwinger space governed by the compact $SU(2)$ Lie group. Conversely, active $SU(1,1)$ interferometers governed by $\widehat{H}_{\mathrm{blue}}$ replace passive beam splitters with parametric nonlinear elements that generate two-mode squeezing, creating or annihilating excitations in correlated pairs rather than conserving their sum. Because these parametric processes preserve the excitation-number difference between the two modes rather than their sum, their evolution is governed by the non-compact $SU(1,1)$ Lie group, enabling quantum-enhanced sensitivity beyond the standard shot-noise limit.  

\renewcommand{\theequation}{5.\arabic{equation}}
\setcounter{equation}{0}
\section{Degrees of coherence}
\label{sec5}
The central question investigated in this section can be stated concisely as follows. Let us suppose that the quantum statistical properties (and, in particular, the degrees of second-order coherence) of the relic graviton modes $\widehat{a}$ and $\widehat{b}$ are specified either theoretically or phenomenologically from the physics of their cosmological generation [ see Sec. \ref{sec2} and Eq. (\ref{DRIVA1})]. Will the degree of second-order coherence of the quantized cavity mode $\widehat{c}$ be sensitive to the intensity correlations of $\widehat{a}$ and $\widehat{b}$? Put differently, can one reconstruct the second-order coherence properties of primordial gravitons directly from intensity-correlation measurements performed on the cavity photons?

The results obtained in Eqs.~(\ref{RB4})--(\ref{RB5}) and (\ref{RB6})--(\ref{RB7}) demonstrate that applying a strong coherent laser drive to the cavity mode allows its macroscopic amplitude to be separated out via a unitary displacement, effectively reducing the nonlinear three-wave mixing interaction of Eq.~(\ref{DRIVA1}) to a linearized two-mode Hamiltonian between the cavity fluctuations and the symmetric graviton mode $\widehat{a}_{+}$. Through this parametric linearization, the inherently minute bare coupling $\overline{g}$ is parametrically enhanced to an effective interaction strength $G = 2\,\overline{g}\,|\alpha_{0}|$, where $|\alpha_{0}|$  scales as the square root of the mean intracavity coherent photon number. Consequently, strong optical pumping amplifies the effective photon--graviton coupling and selects either a passive beam-splitter ($\widehat{H}_{\mathrm{red}}$) or an active two-mode squeezing ($\widehat{H}_{\mathrm{blue}}$) interaction depending on the pump detuning. In what follows, we analyze the quantum evolution governed by Eqs.~(\ref{RB4})--(\ref{RB5}) and (\ref{RB6})--(\ref{RB7}) to determine the exact conditions under which the second-order coherence of the cavity photons faithfully encodes that of the relic gravitons.

Before entering the detailed calculations, it is worth clarifying a general technical point that is well known yet potentially a source of confusion. In the interaction (or Dirac) picture, operators evolve under the free Hamiltonian $\widehat{H}_{0}$; for instance, the cavity annihilation operator appearing in Eqs.~(\ref{RB4})--(\ref{RB5}) and (\ref{RB6})--(\ref{RB7}) evolves as $\widehat{c}_{I}(\tau) = \widehat{c}(\tau_{0})e^{-i\omega_{c} \Delta\tau}$, where $\Delta\tau = \tau - \tau_{0}$. At the same time, because the effective interaction Hamiltonians $\widehat{H}_{\mathrm{red}}$ and $\widehat{H}_{\mathrm{blue}}$ are time-independent in the interaction picture under the rotating-wave approximation, the state vector evolves simply via $|\psi_{I}(\tau)\rangle = e^{-i\widehat{H}_{I} \Delta\tau}|\psi(\tau_{0})\rangle$. Consequently, any equal-time normally ordered photon-number expectation value takes the form
\begin{equation}
\langle \psi_{I}(\tau) | \bigl[\widehat{c}_{I}^{\,\dagger}(\tau)\bigr]^k \bigl[\widehat{c}_{I}(\tau)\bigr]^k | \psi_{I}(\tau)\rangle = \langle \psi(\tau_{0}) | e^{i\widehat{H}_{I} \Delta\tau} \bigl[\widehat{c}^{\,\dagger}(\tau_{0})e^{i\omega_{c} \Delta\tau}\bigr]^k \bigl[\widehat{c}(\tau_{0})e^{-i\omega_{c} \Delta\tau}\bigr]^k e^{-i\widehat{H}_{I} \Delta\tau} | \psi(\tau_{0}) \rangle.
\label{DEG1}
\end{equation}
The free-evolution phases $e^{\pm i\,k\,\omega_{c} \Delta\tau}$ cancel identically, leaving the unitarily evolved operator products
\begin{equation}
e^{i\,\widehat{H}_{I} \Delta\tau}\,\widehat{c}^{\,\dagger\,k}(\tau_{0})\,e^{-i\widehat{H}_{I} \, \Delta\tau}, \qquad e^{i\,\widehat{H}_{I} \Delta\tau}\,\widehat{c}^{\,k}(\tau_{0})\,e^{-i\widehat{H}_{I} \, \Delta\tau},
\label{DEG2}
\end{equation}
which can be evaluated in closed form via the Baker--Campbell--Hausdorff (BCH) expansion\footnote{We recall that the BCH expansion reads $e^{\widehat{X}}\widehat{Y}e^{-\widehat{X}} = \widehat{Y} + [\widehat{X},\widehat{Y}] + [\widehat{X},[\widehat{X},\widehat{Y}]]/2! + \dots$ with $\widehat{X} = i\widehat{H}_{I} \, \Delta\tau$. We also recall that operators in the Schr\"odinger, Heisenberg, and Dirac pictures coincide at the initial time $\tau_{0}$, i.e., $\widehat{c}_{S}(\tau_{0}) = \widehat{c}_{H}(\tau_{0}) = \widehat{c}_{I}(\tau_{0}) \equiv \widehat{c}(\tau_{0})$.} \cite{GT1,GT2,GT3} (see also \cite{TECH6}).
By the exact same logic, one can evaluate two-time (delayed) normally ordered correlation functions of the general form
\begin{equation}
\langle \psi_{I}(\tau) | \bigl[\widehat{c}_{I}^{\,\dagger}(\tau)\bigr]^{q} \,\,\bigl[\widehat{c}_{I}^{\,\dagger}(\tau+\tau_{1})\bigr]^{p}\,\,\bigl[\widehat{c}_{I}(\tau+\tau_{1})\bigr]^{p} \,\,\bigl[\widehat{c}_{I}(\tau)\bigr]^q | \psi_{I}(\tau)\rangle,
\label{DEG3}
\end{equation}
where we note that in the interaction picture the state is evaluated at the single reference time $\tau$ while the Heisenberg time-shift $\tau_{1}$ enters through the two-time evolution operator $\widehat{{\mathcal U}}_{I}(\tau+\tau_{1}, \tau) = e^{-i\widehat{H}_{I}\tau_{1}}$ when relating $\widehat{c}_{H}(\tau+\tau_{1})$ to $\widehat{c}_{I}(\tau+\tau_{1})$. Both Eqs.~(\ref{DEG1}) and (\ref{DEG3}) arise repeatedly when expressing the degrees of first- and second-order coherence of the cavity photons in terms of those of the relic gravitons.

\subsection{Degrees of coherence of the initial state}
To compute the degrees of coherence of the initial states it is necessary to characterize the physics of the relic gravitons and their quantum mechanical features. Prior to switching on the cavity--graviton coupling at the initial time $\tau_{0}$, the cavity field and the relic gravitons are statistically independent, so the total density operator of the coupled system factorizes into the tensor product $\widehat{\rho}(\tau_{0}) = \widehat{\rho}_{+}(\tau_{0}) \otimes \widehat{\rho}_{c}(\tau_{0})$, where $\widehat{\rho}_{+}(\tau_{0})$ and $\widehat{\rho}_{c}(\tau_{0})$ denote, respectively, the initial density matrices of the bright graviton mode and of the cavity fluctuation mode (with the decoupled dark mode $\widehat{a}_{-}$ traced out). Here, $\tau_{0}$ marks the onset of the laboratory interaction inside the resonator, whereas the quantum state $\widehat{\rho}_{+}(\tau_{0})$ is determined entirely by the cosmological dynamics preceding $\tau_{0}$ and, more specifically, by the evolution of the averaged multiplicity of the relic gravitons across the inflationary and decelerated expansion history.

Two broad classes of initial quantum states can be preliminarily distinguished: {\em Gaussian} states and {\em non-Gaussian} states. Recalling the definition of the bright and dark modes in Eq.~(\ref{DRIVA3}), zero-mean Gaussian states (such as squeezed vacuum or thermal states) satisfy $\langle \widehat{a} \rangle = \langle \widehat{b} \rangle = 0$ at $\tau_{0}$, which immediately implies $\langle \widehat{a}_{+} \rangle = \langle \widehat{a}_{-} \rangle = 0$. Our objective is to express the second-order coherence of the cavity mode $\widehat{c}$ at $\tau > \tau_{0}$ in terms of the initial second-order coherence of the bright graviton mode $\widehat{a}_{+}$. Taking $\widehat{a}_{+}$ to start at $\tau_{0}$ in an arbitrary quantum state described by $\widehat{\rho}_{+} \equiv \widehat{\rho}_{+}(\tau_{0})$, its initial mean occupation number and zero-delay degree of second-order coherence are defined by
\begin{equation}
\overline{n}_{+} = \mathrm{Tr}\bigl[ \widehat{\rho}_{+}\,\,\widehat{a}_{+}^{\dagger} \,\widehat{a}_{+}\bigr], \qquad 
g^{(2)}_{+} =\mathrm{Tr}[ \widehat{\rho}_{+}\,\widehat{a}_{+}^\dagger \,\,\widehat{a}_{+}^\dagger \,\, \widehat{a}_{+}\,\, \widehat{a}_{+} ]/\overline{n}_{+}^2,
\label{DEG4}
\end{equation}
where, by shorthand notation, $\overline{n}_{+} \equiv \overline{n}_{+}(\tau_{0})$ and $g^{(2)}_{+} \equiv g^{(2)}_{+}(\tau_{0})$. In full analogy with Eq.~(\ref{DEG4}), we introduce the initial mean photon multiplicity and zero-delay degree of second-order coherence for the cavity fluctuation mode $\widehat{c}$ (in the displaced frame):
\begin{equation}
\overline{n}_{c} = \mathrm{Tr}\bigl[ \widehat{\rho}_{c}\,\,\widehat{c}^{\dagger} \,\widehat{c}\bigr], \qquad 
g^{(2)}_{c} = \mathrm{Tr}[ \widehat{\rho}_{c}\,\widehat{c}^\dagger \,\,\widehat{c}^\dagger \,\, \widehat{c}\,\, \widehat{c} ]/\overline{n}_{c}^2,
\label{DEG5}
\end{equation}
where $\widehat{\rho}_{c} \equiv \widehat{\rho}_{c}(\tau_{0})$. Both $g^{(2)}_{+}$ and $g^{(2)}_{c}$ can be cast in a particularly transparent form by introducing the corresponding number variances (dispersions), $\sigma_{+}^2 = \langle \widehat{n}_{+}^{\, 2} \rangle - \overline{n}_{+}^2$ and $\sigma_{c}^2 = \langle \widehat{n}_{c}^{\, 2} \rangle - \overline{n}_{c}^2$, where $\widehat{n}_{+} = \widehat{a}_{+}^{\, \dagger} \, \widehat{a}_{+}$ and $\widehat{n}_{c} = \widehat{c}^{\, \dagger} \, \widehat{c}$ denote the respective number operators. Using the canonical commutation relations to rewrite $\langle \widehat{a}_{+}^{\,\dagger\,2}\widehat{a}_{+}^{2}\rangle = \langle \widehat{n}_{+}^{2}\rangle - \overline{n}_{+}$ (and similarly for $\widehat{c}$), the initial degrees of second-order coherence take the form
\begin{equation}
g^{(2)}_{+} = 1 + (\sigma_{+}^2 - \overline{n}_{+})/\overline{n}_{+}^{\,\, 2}, \qquad 
g^{(2)}_{c} = 1 + (\sigma_{c}^2 - \overline{n}_{c})/\overline{n}_{c}^{\,\, 2}.
\label{DEG6}
\end{equation}
From Eq.~(\ref{DEG6}), it is immediately transparent that whenever $\sigma_{+}^2 = \overline{n}_{+}$ and $\sigma_{c}^2 = \overline{n}_{c}$, one finds $g^{(2)}_{+} = g_{c}^{(2)} = 1$. Thus, when the number variance coincides with the mean multiplicity (as is characteristic of a Poissonian number distribution), the degree of second-order coherence equals unity. By contrast, states exhibiting super-Poissonian number fluctuations ($\sigma^2 > \overline{n}$) yield a degree of second-order coherence strictly greater than unity, and shall accordingly be referred to\footnote{In standard quantum optics, the benchmark $g^{(2)}(0) = 1$ is customarily illustrated using pure coherent states (which are coherent to all orders in Glauber's sense); our classification based on Eq.~(\ref{DEG6}), however, applies equally to arbitrary mixed states.} as {\em super-Poissonian} (while states with $g^{(2)} < 1$ are {\em sub-Poissonian}).

\subsection{Red-sideband beam splitter}
To compute the zero-delay degree of second-order coherence $g_{c}^{(2)}(\tau)$ of the cavity fluctuations at an arbitrary interaction time $\tau \geq \tau_{0}$,
\begin{equation}
g^{(2)}_{c}(\tau) = \frac{\langle \psi_{I}(\tau) | \widehat{c}^{\,\,\dagger}(\tau) \,\,\widehat{c}^{\,\,\dagger}(\tau) \,\, 
\widehat{c}(\tau)\,\,\widehat{c}(\tau) | \psi_{I}(\tau) \rangle}{\bigl[\langle \psi_{I}(\tau) | \widehat{c}^{\,\,\dagger}(\tau) \widehat{c}(\tau)| \psi_{I}(\tau)\rangle\bigr]^{2}},
\label{DEG7}
\end{equation}
we specialize to the red-sideband beam-splitter Hamiltonian of Eq.~(\ref{RB4}) with pump phase $\phi = \pi$, so that $\widehat{H}_{\mathrm{red}} = +G(\widehat{c}^{\,\dagger}\widehat{a}_{+} + \widehat{c}\,\widehat{a}_{+}^{\dagger})$. Applying the BCH operator evolution of Eqs.~(\ref{DEG1})--(\ref{DEG2}), the unitarily evolved annihilation operators undergo a passive $SU(2)$ beam-splitter rotation:
\begin{equation}
e^{i\widehat{H}_{\mathrm{red}}\Delta\tau}\,\widehat{c}(\tau_{0})\,e^{-i\widehat{H}_{\mathrm{red}}\Delta\tau} = \cos(G\Delta\tau)\,\widehat{c}(\tau_{0}) - i\sin(G\Delta\tau)\,\widehat{a}_{+}(\tau_{0}),
\label{DEG7b}
\end{equation}
where $\Delta\tau = \tau - \tau_{0}$. Because the initial density operator factorizes as $\widehat{\rho}_{+}(\tau_{0}) \otimes \widehat{\rho}_{c}(\tau_{0})$ and the cross-expectations $\langle \widehat{c}^{\,\dagger}\widehat{a}_{+}\rangle$ vanish for zero-mean or phase-insensitive states (or more generally when taking phase-averaged expectations), the mean cavity fluctuation multiplicity at $\tau \geq \tau_{0}$ takes the familiar beam-splitter form
\begin{equation}
\overline{n}_{c}(\tau) = [1 - \eta(\tau)] \,\overline{n}_{c} + \eta(\tau)\, \overline{n}_{+}, \qquad \eta(\tau) = \sin^2(G\Delta\tau),
\label{DEG8}
\end{equation}
where $\eta(\tau) \in [0, 1]$ represents the effective state-swap (conversion) efficiency of the beam-splitter interaction in Eq.~(\ref{RB4}), and we recall from Eqs.~(\ref{DEG4})--(\ref{DEG5}) that $\overline{n}_{c} \equiv \overline{n}_{c}(\tau_{0})$ and $\overline{n}_{+} \equiv \overline{n}_{+}(\tau_{0})$. Substituting Eq.~(\ref{DEG7b}) into the fourth-order normally ordered correlator in the numerator of Eq.~(\ref{DEG7}) and dividing by $\overline{n}_{c}^{\,2}(\tau)$ yields the general closed-form transfer relation:
\begin{equation}
g_{c}^{(2)}(\tau) = \frac{\eta^2(\tau)\, \overline{n}_{+}^2 \,\,g_{+}^{(2)} + 4\eta(\tau)[1-\eta(\tau)]\,\,\overline{n}_{+} \,\,\overline{n}_{c} + [1-\eta(\tau)]^2\,\, \overline{n}_{c}^2 \,\,g_{c}^{(2)}}{\bigl\{ \eta(\tau) \,\overline{n}_{+} + [1-\eta(\tau)] \,\overline{n}_{c} \bigr\}^2}.
\label{DEG9}
\end{equation}
In the single-mode cavity approximation (see Appendix~\ref{APPA}, and in particular Eqs.~(\ref{HBT9})--(\ref{HBT10})), the zero-delay degree of second-order coherence of the quantized electromagnetic fluctuations reduces directly to the normally ordered creation and annihilation correlator $g_{c}^{(2)}(\tau) = \langle \widehat{c}^{\,\dagger\,2}(\tau)\widehat{c}^{\,2}(\tau)\rangle / \langle \widehat{c}^{\,\dagger}(\tau)\widehat{c}(\tau)\rangle^{2}$.
Notice that Eq.~(\ref{DEG9}) cleanly decomposes into three distinct physical contributions: the converted graviton intensity correlation ($\propto \eta^{2}$), a cross-term representing Hanbury Brown--Twiss intensity interference between the converted gravitons and the residual intracavity background ($\propto 4\eta[1-\eta]$), and the attenuated initial cavity correlation ($\propto [1-\eta]^{2}$). Crucially, because $\widehat{H}_{\mathrm{red}}$ conserves total excitation number, it introduces no spontaneous vacuum noise; as a result, $g_{c}^{(2)}(\tau)$ preserves non-classical graviton signatures such as anti-bunching whenever cavity background noise is suppressed\footnote{This is in sharp contrast to the blue-sideband two-mode squeezing interaction, where spontaneous parametric pair creation adds an unavoidable quantum noise floor that masks weak graviton signals and pulls $g_{c}^{(2)}(\tau)$ toward thermal bunching ($g_{c}^{(2)} \to 2$).}.
\begin{figure}[!htb]
\centering
\includegraphics[height=8.7cm]{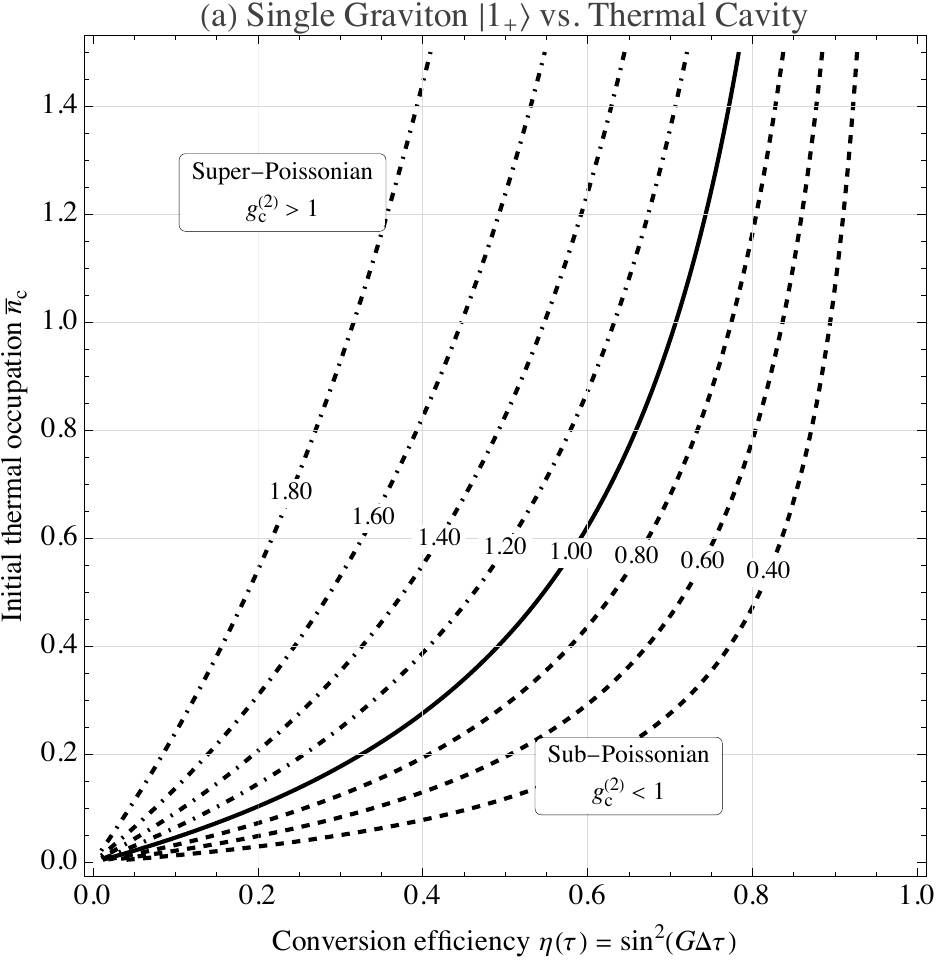}
\includegraphics[height=8.7cm]{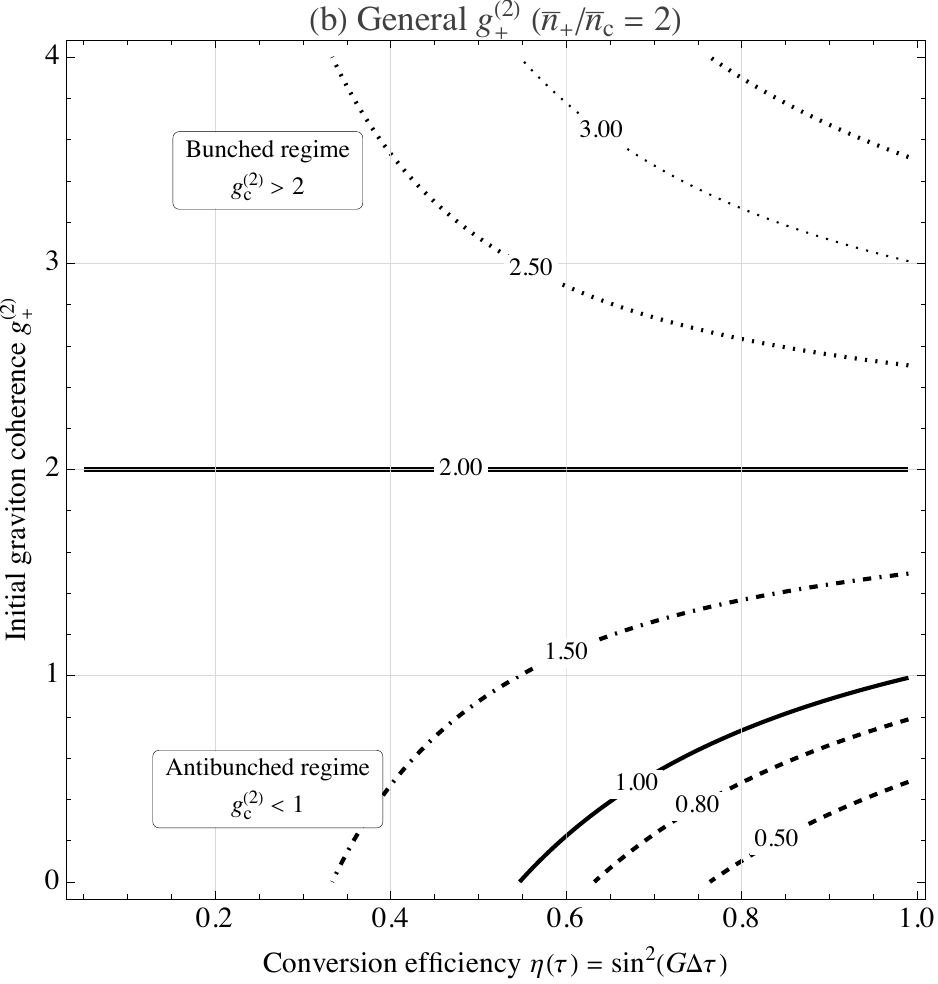}
\caption[a]{Zero-delay degree of second-order coherence $g_{c}^{(2)}(\tau)$ of the cavity fluctuations in the red-sideband beam-splitter regime, evaluated from Eq.~(\ref{DEG9}) against an initial thermal cavity background [$g_{c}^{(2)}(0) = 2$]. \textbf{[(a) left plot]}~Contours of $g_{c}^{(2)}(\tau)$ in the $(\eta, \overline{n}_{c})$ plane for a single-graviton Fock state [$|1_{+}\rangle$, with $\overline{n}_{+} = 1$ and $g_{+}^{(2)} = 0$], where $\eta(\tau) = \sin^{2}(G\Delta\tau)$ is the beam-splitter conversion efficiency and $\overline{n}_{c}$ is the initial thermal photon multiplicity. The thick solid line marks the Poissonian boundary $g_{c}^{(2)}(\tau) = 1$ defined by Eq.~(\ref{DEG9d}), separating the non-classical sub-Poissonian domain [$g_{c}^{(2)} < 1$, dashed curves] from the thermal-dominated super-Poissonian domain ($g_{c}^{(2)} > 1$, dot-dashed curves). \textbf{[(b) right plot]}~Contours of $g_{c}^{(2)}(\tau)$ as a function of $\eta(\tau)$ and the initial bright-mode graviton coherence $g_{+}^{(2)}$ at fixed occupation ratio $\overline{n}_{+}/\overline{n}_{c} = 2$. The two thick solid contours correspond to $g_{c}^{(2)}(\tau) = 1$ and $g_{c}^{(2)}(\tau) = 2$, delineating the antibunched [$g_{c}^{(2)} < 1$, dashed curves], intermediate bunched [$1 < g_{c}^{(2)} < 2$, dot-dashed curve], and strongly super-Poissonian [$g_{c}^{(2)} > 2$, dotted curves] regimes.}
\label{fig:red_sideband_1}      
\end{figure}

We now examine the physical implications of Eq.~(\ref{DEG9}) across representative initial quantum states. Consider first the ideal situation in which the cavity fluctuation mode $\widehat{c}$ starts in the displaced vacuum $|0\rangle_{c}$ prepared by the coherent pump ($\overline{n}_{c} = 0$). In this limit, Eq.~(\ref{DEG9}) reduces identically to
\begin{equation}
g_{c}^{(2)}(\tau) = g_{+}^{(2)} \qquad (\overline{n}_{c} \to 0),
\label{DEG9b}
\end{equation}
meaning that the second-order coherence of the bright graviton mode is mapped onto the cavity photons without distortion for any non-vanishing conversion efficiency $\eta(\tau) > 0$, even when $\eta(\tau) \ll 1$. In particular, if $g_{+}^{(2)} = 0$ (as occurs for a single-graviton Fock state $|1_{+}\rangle$), one obtains $g_{c}^{(2)}(\tau) = 0$, signaling perfect photon anti-bunching. More generally, for a vacuum-initialized cavity ($\overline{n}_{c} = 0$), Eq.~(\ref{DEG9b}) implies the following hierarchy:
\begin{itemize} 
\item If the bright graviton mode is prepared in a definite Fock state $|n_{+}\rangle$ (with $n_{+} \geq 1$), for which $g_{+}^{(2)} = 1 - 1/n_{+}$, the cavity photon statistics remain strictly sub-Poissonian, $g_{c}^{(2)}(\tau) = 1 - 1/n_{+} < 1$, for all $\tau > \tau_{0}$ (with $\sin(G\Delta\tau) \neq 0$).
\item If the graviton mode is in a coherent state $|\beta_{+}\rangle$, for which $g_{+}^{(2)} = 1$, Eq.~(\ref{DEG9b}) yields $g_{c}^{(2)}(\tau) = 1$, corresponding to Poissonian photon statistics.
\item If the graviton mode is in a thermal state (or a single-mode squeezed vacuum state, for which $g_{+}^{(2)} = 3 + 1/\overline{n}_{+}$), the cavity field exhibits super-Poissonian photon bunching, with $g_{c}^{(2)}(\tau) = 2$ for thermal gravitons and $g_{c}^{(2)}(\tau) > 3$ for squeezed-vacuum gravitons.
\end{itemize}

While the preceding results hold for a cavity initialized in the displaced vacuum, realistic resonators may contain a residual thermal photon population ($\overline{n}_{c} > 0$ with $g_{c}^{(2)} = 2$) prior to the interaction. In this noisy regime, Eq.~(\ref{DEG9}) shows that a non-classical sub-Poissonian graviton state ($g_{+}^{(2)} < 1$) does not automatically produce sub-Poissonian cavity light for arbitrary signal-to-noise ratios; rather, imposing $g_{c}^{(2)}(\tau) < 1$ in Eq.~(\ref{DEG9}) yields the explicit observability threshold
\begin{equation}
\bigl[1 - g_{+}^{(2)}\bigr]\,\eta^{2}(\tau)\,\overline{n}_{+}^{\,2} > 2\eta(\tau)[1-\eta(\tau)]\,\overline{n}_{+}\,\overline{n}_{c} + \bigl[g_{c}^{(2)} - 1\bigr]\,[1-\eta(\tau)]^{2}\,\overline{n}_{c}^{\,2}.
\label{DEG9c}
\end{equation}
Specializing to a single-graviton state ($g_{+}^{(2)} = 0$) competing against a thermal cavity background ($g_{c}^{(2)} = 2$), Eq.~(\ref{DEG9c}) becomes the quadratic inequality $\eta^{2}\overline{n}_{+}^{\,2} - 2\eta(1-\eta)\overline{n}_{+}\overline{n}_{c} - (1-\eta)^{2}\overline{n}_{c}^{\,2} > 0$, whose positive root requires the converted graviton signal to exceed the residual thermal background by
\begin{equation}
\eta(\tau)\,\overline{n}_{+} > \bigl(1 + \sqrt{2}\bigr)\,[1 - \eta(\tau)]\,\overline{n}_{c} \simeq 2.414\,[1 - \eta(\tau)]\,\overline{n}_{c}.
\label{DEG9d}
\end{equation}
Whenever Eq.~(\ref{DEG9d}) is satisfied, the cavity photons retain non-classical sub-Poissonian statistics [$g_{c}^{(2)}(\tau) < 1$] despite the thermal background, providing a sharp quantitative criterion for witnessing single-graviton non-classicality. The passive, noise-free state-swap behavior established here for the red-sideband beam splitter must now be contrasted with the active parametric dynamics governed by the blue-sideband Hamiltonian of Eq.~(\ref{RB6}).
\begin{figure}[!ht]
\centering
\includegraphics[height=8.6cm]{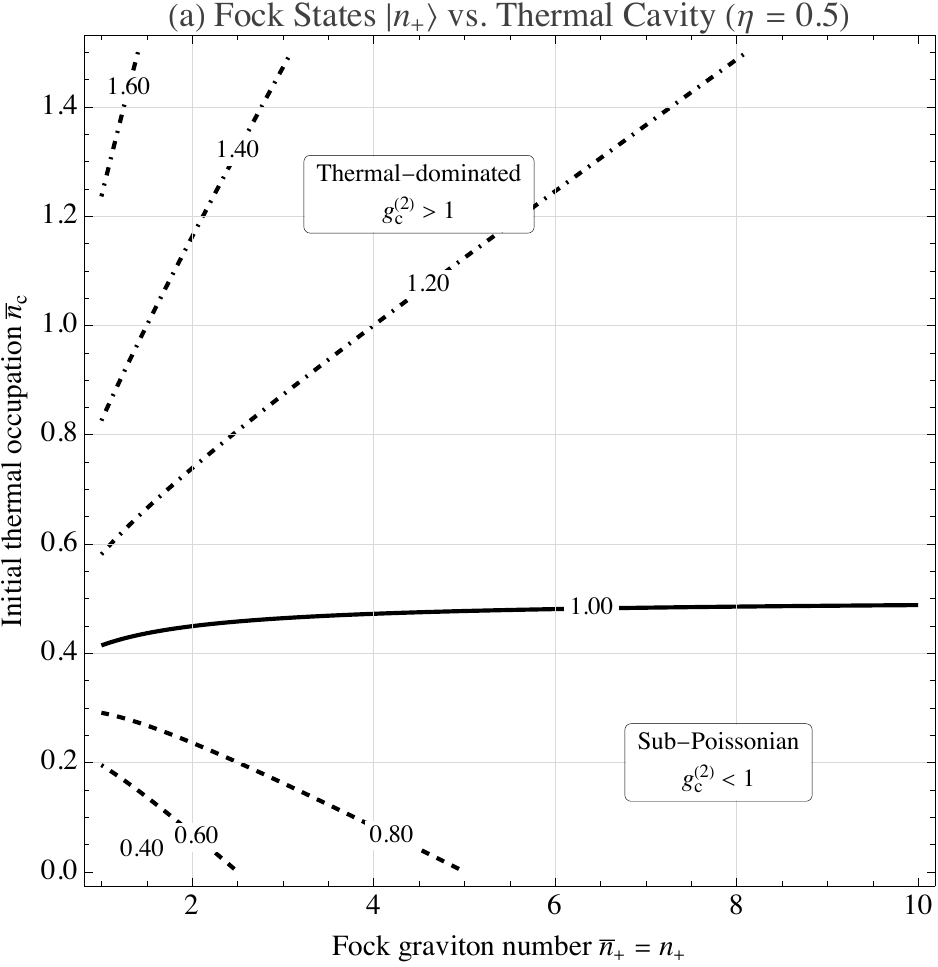}
\includegraphics[height=8.6cm]{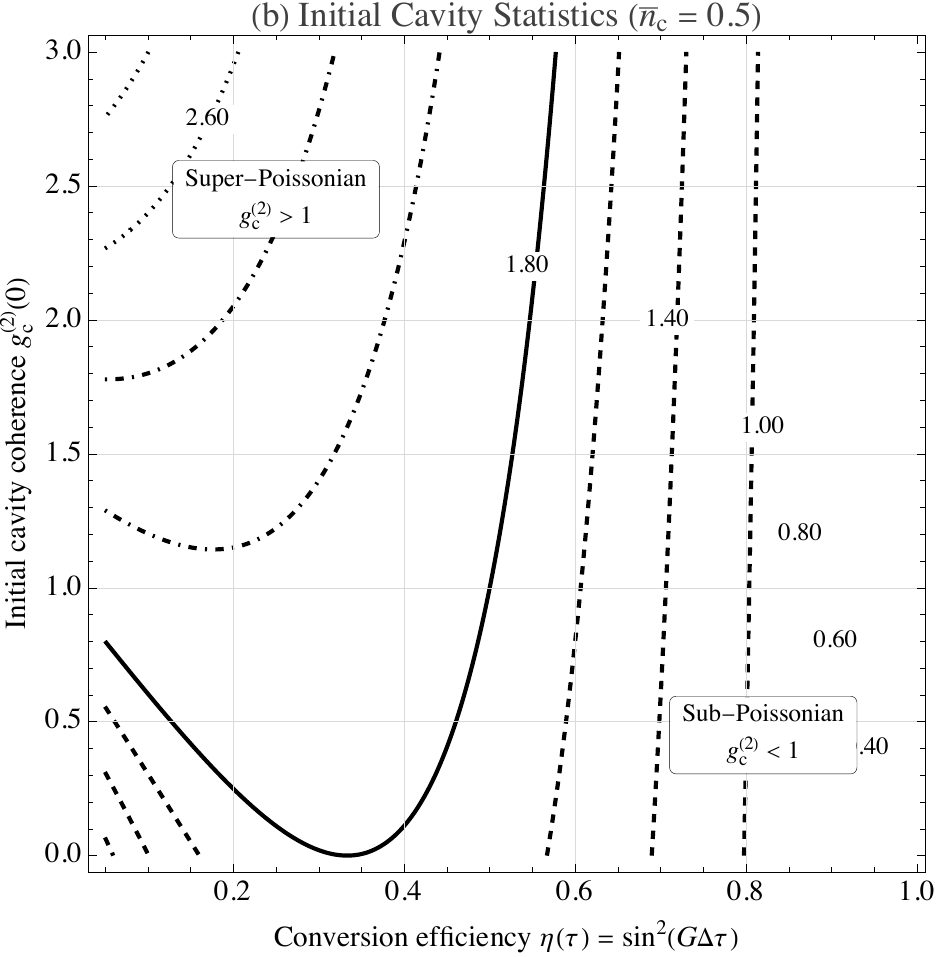}
\caption[a]{Contour maps of the zero-delay cavity second-order coherence $g_{c}^{(2)}(\tau)$ for the red-sideband beam-splitter interaction [Eq.~(\ref{DEG9})], extending the parameter scan of Fig.~\ref{fig:red_sideband_1}. \textbf{[(a) left plot]} Contours of $g_{c}^{(2)}(\tau)$ in the $[n_{+}, \overline{n}_{c}]$ plane for multi-graviton Fock states $|n_{+}\rangle$ [$\overline{n}_{+} = n_{+}$, $g_{+}^{(2)} = 1 - 1/n_{+}$] competing against a thermal cavity background [$g_{c}^{(2)}(0) = 2$] at fixed conversion efficiency $\eta(\tau) = 0.5$. \textbf{[(b) right plot]} Contours of $g_{c}^{(2)}(\tau)$ in the $(\eta, g_{c}^{(2)}(0))$ plane for a single-graviton input [$n_{+} = 1$, $g_{+}^{(2)} = 0$] at fixed initial cavity occupation $\overline{n}_{c} = 0.5$. In both panels, dashed curves denote sub-Poissonian photon statistics [$g_{c}^{(2)}(\tau) < 1$], the thick solid curve marks the exact Poissonian boundary $g_{c}^{(2)}(\tau) = 1$ [Eq.~(\ref{DEG9c})], and dot-dashed/dotted curves correspond to super-Poissonian bunching [$g_{c}^{(2)}(\tau) > 1$].}
    \label{fig:red_sideband_2}
\end{figure}
The interplay between the graviton quantum statistics, the beam-splitter conversion efficiency, and the intracavity thermal background is illustrated in Fig.~\ref{fig:red_sideband_1}. In Fig.~\ref{fig:red_sideband_1}(a), we display the contours of $g_{c}^{(2)}(\tau)$ in the $(\eta, \overline{n}_{c})$ plane for an incident single-graviton Fock state ($|1_{+}\rangle$, corresponding to $\overline{n}_{+} = 1$ and $g_{+}^{(2)} = 0$) competing against a thermal cavity background ($g_{c}^{(2)}(0) = 2$). The thick solid contour $g_{c}^{(2)}(\tau) = 1$ traces the exact observability boundary of Eq.~(\ref{DEG9d}): everywhere below this curve, the converted graviton signal dominates over the residual thermal photons and the output cavity field preserves non-classical sub-Poissonian statistics ($g_{c}^{(2)}(\tau) < 1$, dashed contours), whereas above this threshold thermal fluctuations prevail and drive the field into the super-Poissonian regime ($g_{c}^{(2)}(\tau) > 1$, dot-dashed contours). Figure~\ref{fig:red_sideband_1}(b) broadens this analysis to an arbitrary initial graviton coherence $g_{+}^{(2)} \in [0, 4]$ as a function of the conversion efficiency $\eta(\tau)$ at a fixed signal-to-background occupation ratio $\overline{n}_{+}/\overline{n}_{c} = 2$ (with $g_{c}^{(2)}(0) = 2$). This panel highlights how the red-sideband beam splitter smoothly interpolates between the initial thermal cavity statistics ($g_{c}^{(2)} \to 2$ as $\eta \to 0$) and the intrinsic graviton correlation ($g_{c}^{(2)} \to g_{+}^{(2)}$ as $\eta \to 1$), cleanly separating the sub-Poissonian antibunched domain ($g_{c}^{(2)} < 1$, below the lower thick contour) from the strongly bunched super-Poissonian regime ($g_{c}^{(2)} > 2$, above the upper thick contour).

To further map out the parameter space governing non-classicality transfer in the red-sideband beam-splitter channel, Fig.~\ref{fig:red_sideband_2} explores how the output photon coherence $g_{c}^{(2)}(\tau)$ responds both to multi-graviton Fock excitations and to arbitrary initial cavity statistics. In Fig.~\ref{fig:red_sideband_2}(a), we fix the conversion efficiency at the balanced $50:50$ beam-splitter operating point $\eta(\tau) = 0.5$ and examine the interplay between the Fock-state graviton number $n_{+}$ (for which $\overline{n}_{+} = n_{+}$ and $g_{+}^{(2)} = 1 - 1/n_{+}$) and the initial thermal cavity occupation $\overline{n}_{c}$ (with $g_{c}^{(2)}(0) = 2$). Although increasing $n_{+}$ enhances the converted graviton flux $\eta\overline{n}_{+}$, it simultaneously pushes the intrinsic graviton coherence $g_{+}^{(2)} = 1 - 1/n_{+}$ closer to the classical Poissonian limit $g_{+}^{(2)} \to 1$, thereby narrowing the sub-Poissonian window $g_{c}^{(2)}(\tau) < 1$ along the vertical $\overline{n}_{c}$ axis; indeed, substituting $\eta = 0.5$, $g_{+}^{(2)} = 1 - 1/n_{+}$, and $g_{c}^{(2)}(0) = 2$ into Eq.~(\ref{DEG9c}) shows that sub-Poissonian cavity statistics persist only when $\overline{n}_{c} < \sqrt{n_{+}(n_{+}+1)} - n_{+}$ (which approaches $1/2$ for $n_{+} \gg 1$, whereas the single-graviton state $n_{+} = 1$ yields the widest tolerance $\overline{n}_{c} < \sqrt{2} - 1 \simeq 0.414$). Complementary behavior is illustrated in Fig.~\ref{fig:red_sideband_2}(b), where we hold the graviton input fixed in a single-graviton Fock state ($n_{+} = 1$, $g_{+}^{(2)} = 0$) at moderate cavity noise ($\overline{n}_{c} = 0.5$) and vary the initial cavity coherence $g_{c}^{(2)}(0) \in [0, 3]$ against the conversion efficiency $\eta(\tau)$. The contours confirm that even strongly super-Poissonian initial cavity states ($g_{c}^{(2)}(0) > 2$) are smoothly purified into sub-Poissonian photon states ($g_{c}^{(2)}(\tau) < 1$) once the beam-splitter efficiency crosses the critical threshold determined by Eq.~(\ref{DEG9c}), demonstrating the robustness of passive $SU(2)$ state swapping against imperfect cavity preparation.

\subsection{Blue-sideband parametric amplifier}
Whereas the zero-delay degree of second-order coherence $g_{c}^{(2)}(\tau)$ of Eq.~(\ref{DEG7}) was evaluated in Eq.~(\ref{DEG9}) for the passive red-sideband beam-splitter Hamiltonian, we now carry out the corresponding derivation for the active blue-sideband interaction of Eq.~(\ref{RB6}), which governs two-mode parametric squeezing between the cavity fluctuation mode $\widehat{c}$ and the bright graviton mode $\widehat{a}_{+}$. To facilitate a direct comparison with the preceding subsection, we again fix the pump phase to $\phi = \pi$, so that $\widehat{H}_{\mathrm{blue}} = +G(\widehat{c}^{\,\dagger}\widehat{a}_{+}^{\,\dagger} + \widehat{c}\,\widehat{a}_{+})$. Applying the BCH operator evolution of Eqs.~(\ref{DEG1})--(\ref{DEG2}), the unitarily evolved annihilation operator undergoes a non-compact $SU(1,1)$ transformation:
\begin{equation}
e^{i\widehat{H}_{\mathrm{blue}}\Delta\tau}\,\widehat{c}(\tau_{0})\,e^{-i\widehat{H}_{\mathrm{blue}}\Delta\tau} = \cosh(G\Delta\tau)\,\widehat{c}(\tau_{0}) - i\sinh(G\Delta\tau)\,\widehat{a}_{+}^{\,\dagger}(\tau_{0}),
\label{DEG9e}
\end{equation}
where $\Delta\tau = \tau - \tau_{0}$. Because the initial density operator factorizes as $\widehat{\rho}_{+}(\tau_{0}) \otimes \widehat{\rho}_{c}(\tau_{0})$ and phase-sensitive cross-correlations $\langle \widehat{c}\,\widehat{a}_{+}\rangle$ vanish for zero-mean or phase-insensitive initial states, the mean cavity photon multiplicity at $\tau \geq \tau_{0}$ is given by
\begin{equation}
\overline{n}_{c}(\tau) = [s(\tau) + 1]\,\overline{n}_{c} + s(\tau)\,(\overline{n}_{+} + 1),
\label{DEG11}
\end{equation}
where we have introduced the dimensionless parametric gain parameter $s(\tau) = \sinh^2(G\Delta\tau) \geq 0$, and we recall that $\overline{n}_{c} \equiv \overline{n}_{c}(\tau_{0})$ and $\overline{n}_{+} \equiv \overline{n}_{+}(\tau_{0})$. Crucially, unlike Eq.~(\ref{DEG8}), Eq.~(\ref{DEG11}) contains an irreducible $+1$ inside the factor $(\overline{n}_{+} + 1)$, representing spontaneous parametric pair creation triggered by vacuum fluctuations even when $\overline{n}_{+} = \overline{n}_{c} = 0$. Substituting Eq.~(\ref{DEG9e}) into Eq.~(\ref{DEG7}) and dividing by $\overline{n}_{c}^{\,2}(\tau)$, the zero-delay degree of second-order coherence takes the exact closed form
\begin{equation}
g_{c}^{(2)}(\tau) = \frac{[s(\tau)+1]^2\,\overline{n}_{c}^2\,g_{c}^{(2)} + 4\,s(\tau)\,[s(\tau)+1]\,\overline{n}_{c}\,(\overline{n}_{+} + 1) + s^2(\tau) \bigl[ \overline{n}_{+}^2 \,g_{+}^{(2)} + 4\overline{n}_{+} + 2 \bigr]}{\bigl\{ [s(\tau)+1] \overline{n}_{c} + s(\tau) (\overline{n}_{+} + 1) \bigr\}^2}.
\label{DEG10}
\end{equation}
\begin{figure}[!ht]
\centering
\includegraphics[height=8.7cm]{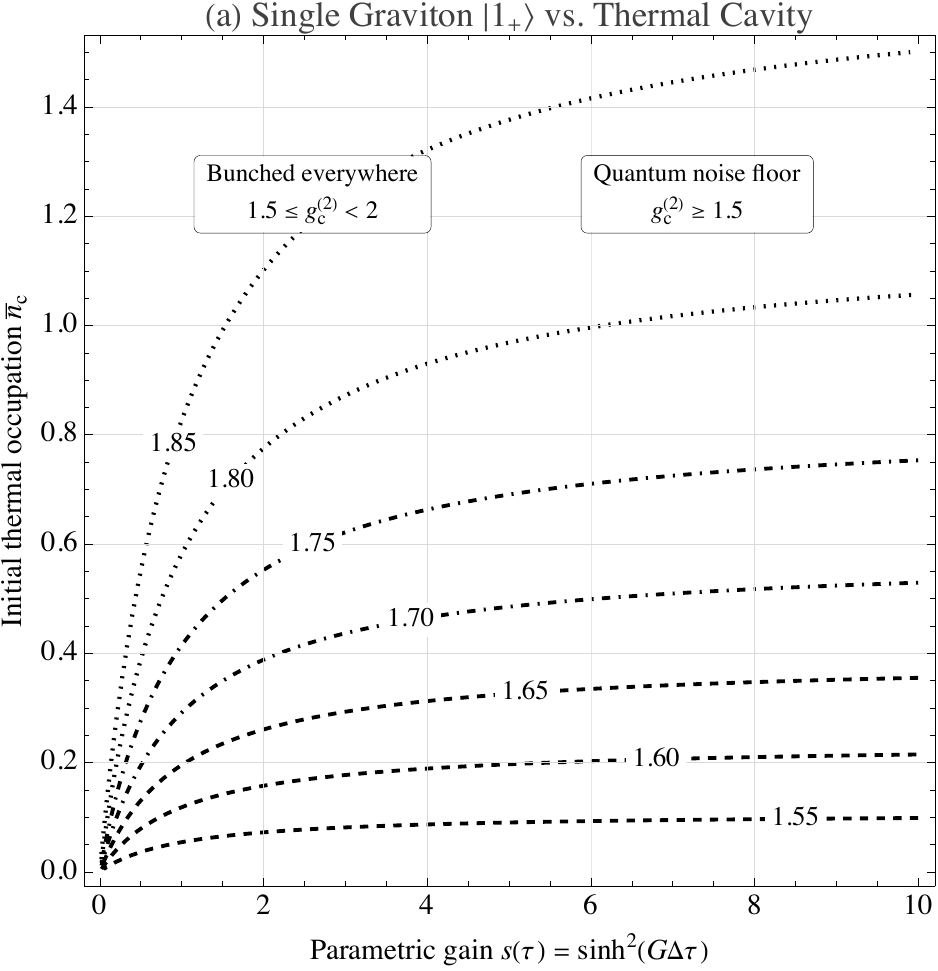}
\includegraphics[height=8.7cm]{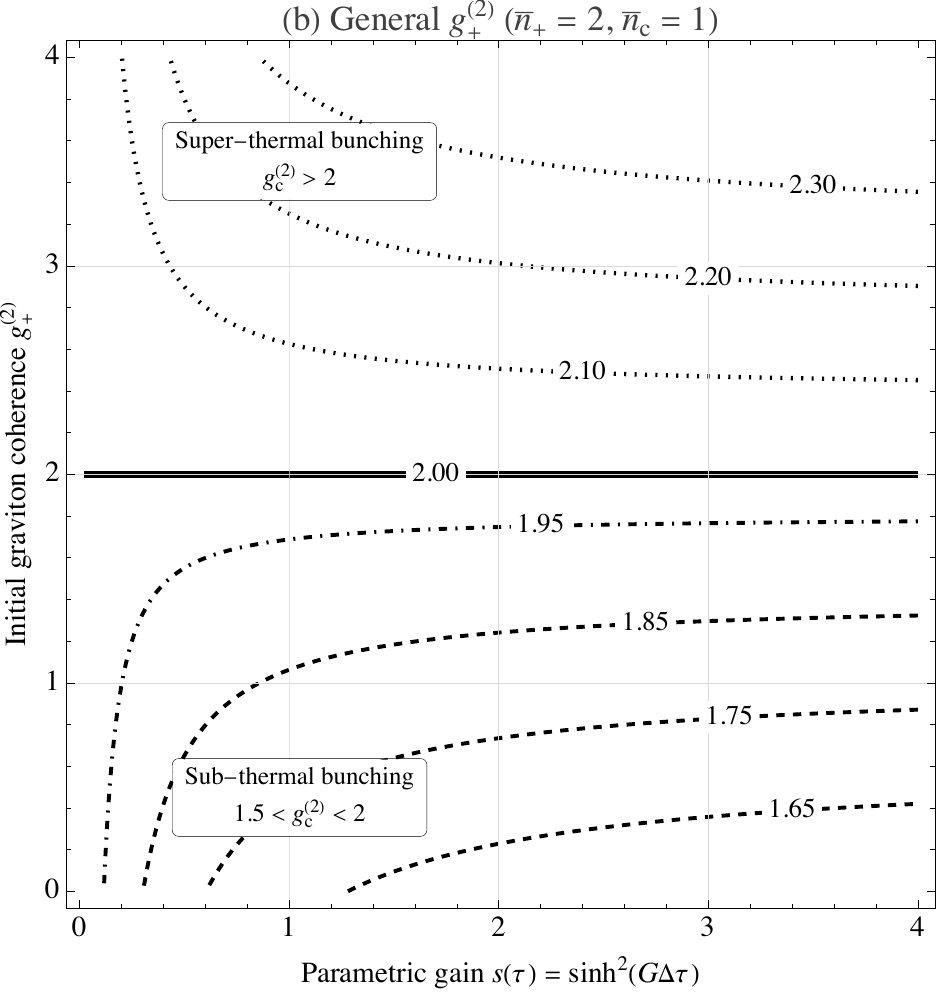}
\caption[a]{Contours of the zero-delay cavity second-order coherence $g_{c}^{(2)}(\tau)$ in the blue-sideband parametric amplification regime, evaluated from Eq.~(\ref{DEG10}) with  an initial thermal cavity state [$g_{c}^{(2)}(0) = 2$].
\textbf{[(a) left plot]} Dependence on the parametric gain $s(\tau) = \sinh^{2}(G\Delta\tau)$ and the initial thermal cavity occupation $\overline{n}_{c}$ for a single-graviton Fock state [$|1_{+}\rangle$, $\overline{n}_{+} = 1$, $g_{+}^{(2)} = 0$]. Unlike the red-sideband beam splitter, $g_{c}^{(2)}(\tau)$ remains confined within the bunched interval $1.5 \leq g_{c}^{(2)}(\tau) < 2$ across the entire plane [dashed lines: $g_{c}^{(2)} = 1.55\text{--}1.65$; dot-dashed lines: $1.70\text{--}1.75$; dotted lines: $1.80\text{--}1.85$], reaching its lower bound $1.5$ only in the zero-background limit $\overline{n}_{c} \to 0$ of Eq.~(\ref{DEG12}).
\textbf{[(b) right plot]} Dependence on $s(\tau)$ and the general initial graviton coherence $g_{+}^{(2)}$ for fixed multiplicities $\overline{n}_{+} = 2$ and $\overline{n}_{c} = 1$. Spontaneous parametric pair creation compresses the output coherence around the thermal benchmark $g_{c}^{(2)} = 2.00$ (thick solid line), separating the sub-thermal bunched regime $1.65 \leq g_{c}^{(2)} < 2$ [dashed and dot-dashed lines: $1.65, 1.75, 1.85, 1.95$] from the compressed super-thermal regime $2 < g_{c}^{(2)} \leq 2.30$ [dotted lines: $2.10, 2.20, 2.30$].}
    \label{fig:blue_sideband_1}
\end{figure}

Setting $\overline{n}_{c} = 0$ (so that the cavity fluctuation mode starts in the displaced vacuum $|0\rangle_{c}$), the gain factor $s^2(\tau)$ cancels identically between the numerator and the denominator for any $\tau > \tau_{0}$ (with $G\Delta\tau > 0$), revealing a stark physical contrast with the red-sideband beam splitter of Eq.~(\ref{DEG9b}):
\begin{equation}
\lim_{\overline{n}_{c} \to 0} g_{c}^{(2)}(\tau) = \frac{\overline{n}_{+}^2 \,g_{+}^{(2)} + 4\,\overline{n}_{+} + 2}{(\overline{n}_{+} + 1)^2} = 2 - \frac{\overline{n}_{+}^2 \bigl[ 2 - g_{+}^{(2)} \bigr]}{(\overline{n}_{+} + 1)^2}.
\label{DEG12}
\end{equation}
\begin{figure}[!ht]
\centering
\includegraphics[height=8.7cm]{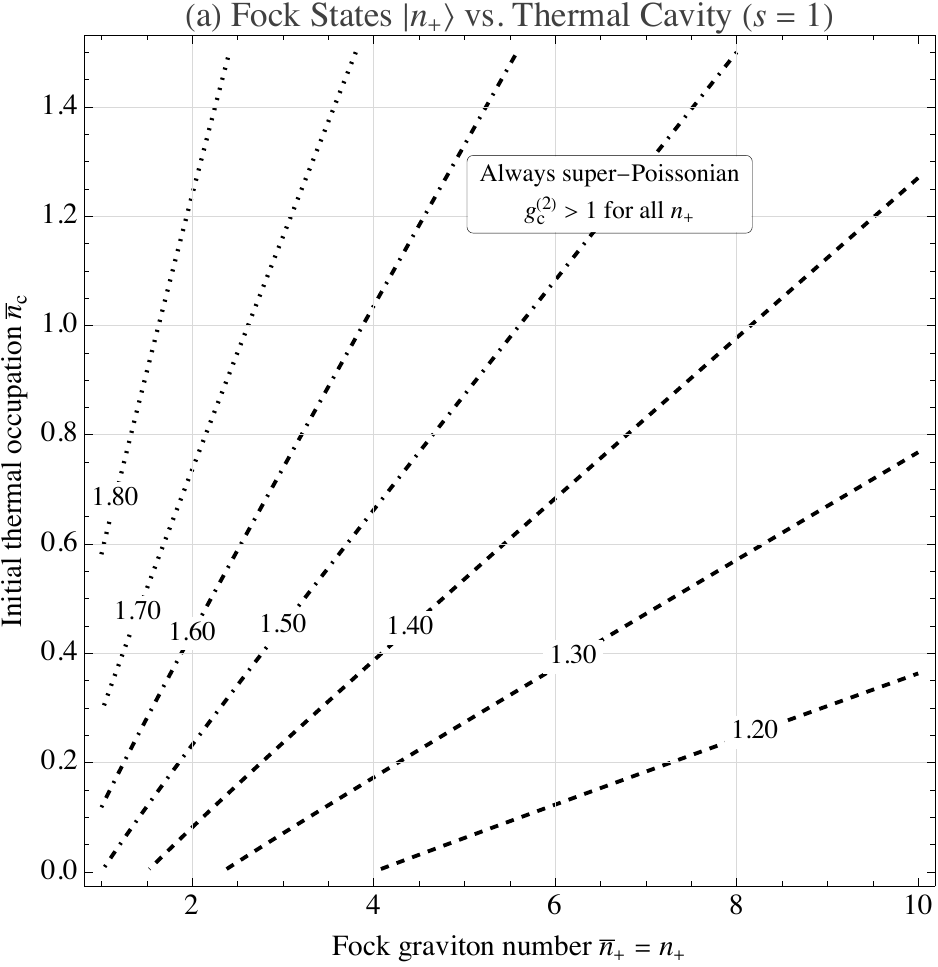}
\includegraphics[height=8.7cm]{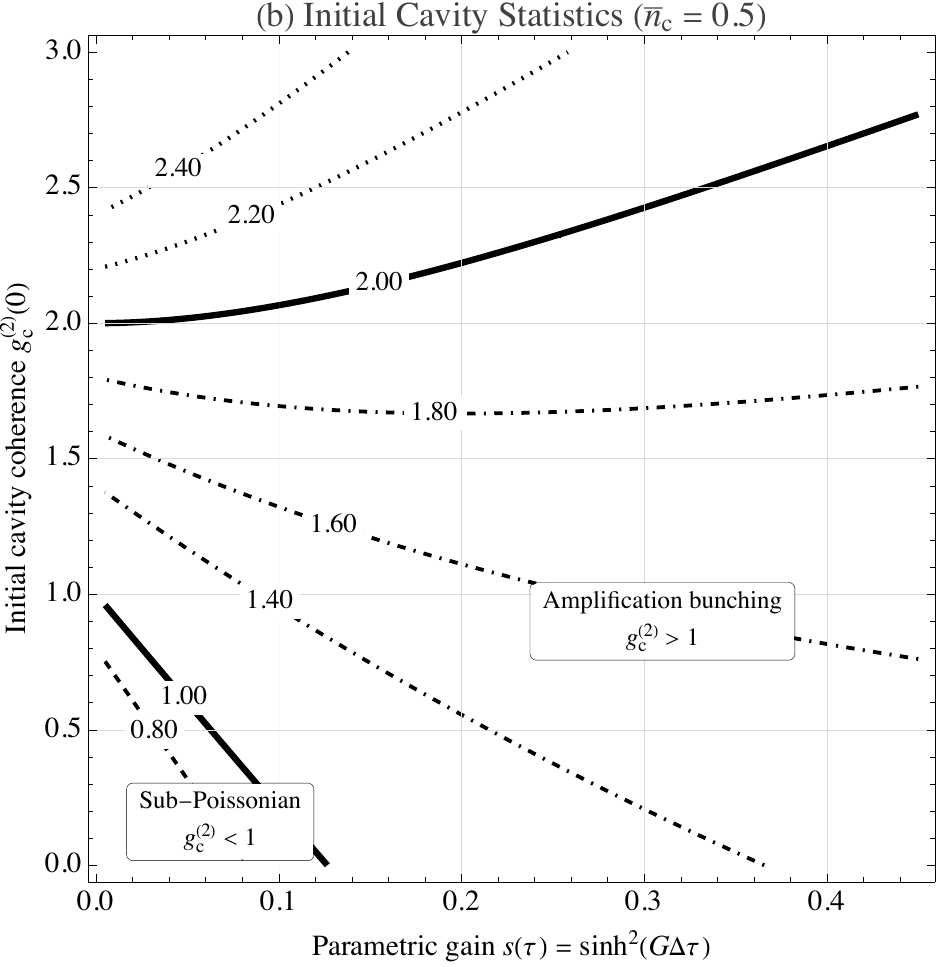}
\caption[a]{Further parameter slices of the cavity second-order coherence $g_{c}^{(2)}(\tau)$ in the blue-sideband regime of Eq.~(\ref{DEG10}).
\textbf{[(a) left plot]} Contours in the $(n_{+}, \overline{n}_{c})$ plane for multi-graviton Fock states [$|n_{+}\rangle$, with $\overline{n}_{+} = n_{+}$ and $g_{+}^{(2)} = 1 - 1/n_{+}$] competing against a thermal cavity background [$g_{c}^{(2)}(0) = 2$] at fixed parametric gain $s = 1$. In agreement with Eq.~(\ref{DEG13}), $g_{c}^{(2)}(\tau)$ remains strictly super-Poissonian [$1 < g_{c}^{(2)}(\tau) < 2$] across the entire plane [dashed lines: $g_{c}^{(2)} = 1.20\text{--}1.40$; dot-dashed lines: $1.50\text{--}1.60$; dotted lines: $1.70\text{--}1.80$], eliminating any sub-Poissonian signature.
\textbf{[(b) right plot]} Contours in the $(s(\tau), g_{c}^{(2)}(0))$ plane for a single graviton [$|1_{+}\rangle$, $\overline{n}_{+} = 1$, $g_{+}^{(2)} = 0$] at fixed initial cavity occupation $\overline{n}_{c} = 0.5$. The dashed line marks the sub-Poissonian contour $g_{c}^{(2)}(\tau) = 0.80$, the lower thick solid line marks the Poissonian boundary $g_{c}^{(2)}(\tau) = 1.00$, dot-dashed lines correspond to $1.40\text{--}1.80$, the upper thick solid line marks the thermal benchmark $g_{c}^{(2)}(\tau) = 2.00$, and dotted lines indicate $2.20\text{--}2.40$, showing that spontaneous pair creation rapidly drives $g_{c}^{(2)}(\tau)$ above unity even when $g_{c}^{(2)}(0) < 1$.}
    \label{fig:blue_sideband_2}
\end{figure}

Because of the spontaneous vacuum noise terms $4\overline{n}_{+} + 2$ in the numerator of Eq.~(\ref{DEG12}), the resulting cavity photon statistics differ profoundly from those obtained under the red-sideband interaction across every benchmark initial graviton state (with $\overline{n}_{c} = 0$):
\begin{itemize}
\item When $\overline{n}_{+} \to 0$ (gravitons initially in the vacuum state $|0_{+}\rangle$), Eq.~(\ref{DEG12}) yields $g_{c}^{(2)}(\tau) \to 2$, corresponding to thermal-like bunched photon statistics generated purely by spontaneous two-mode squeezing of the vacuum. For a single-graviton Fock state ($|1_{+}\rangle$, for which $\overline{n}_{+} = 1$ and $g_{+}^{(2)} = 0$), Eq.~(\ref{DEG12}) gives $g_{c}^{(2)}(\tau) = 1.5 > 1$ for all $\tau > \tau_{0}$. Consequently, the cavity photons are never anti-bunched even when seeded by a pure single-graviton state in a zero-temperature resonator: spontaneous pair creation injects the $4\overline{n}_{+} + 2$ quantum noise floor that keeps $g_{c}^{(2)}(\tau) = 1.5 > 1$ (still super-Poissonian, albeit noticeably suppressed below the vacuum benchmark of $2$).
\item For a general $n_{+}$-graviton Fock state ($|n_{+}\rangle$, with $\overline{n}_{+} = n_{+}$ and $g_{+}^{(2)} = 1 - 1/n_{+}$ for $n_{+} \geq 1$), Eq.~(\ref{DEG12}) simplifies algebraically to
\begin{equation}
g_{c}^{(2)}(\tau) = \frac{n_{+} + 2}{n_{+} + 1} = 1 + \frac{1}{n_{+} + 1} > 1.
\label{DEG13}
\end{equation}
Thus, for any Fock occupation $n_{+} \geq 0$, $g_{c}^{(2)}(\tau)$ lies strictly within the interval $[1, 2]$, demonstrating that active parametric amplification never yields sub-Poissonian photon statistics ($g_{c}^{(2)} < 1$) from an uncorrelated initial product state.
\item For thermal initial gravitons ($g_{+}^{(2)} = 2$), the second term on the right-hand side of Eq.~(\ref{DEG12}) vanishes identically, giving $g_{c}^{(2)}(\tau) = 2$ regardless of the mean graviton occupation $\overline{n}_{+}$---making a thermal graviton background completely indistinguishable from the graviton vacuum in zero-delay $g_{c}^{(2)}$ measurements.
\end{itemize}
In summary, comparing Eqs.~(\ref{DEG9}) and (\ref{DEG10}) highlights a fundamental operational trade-off between the two sideband regimes: whereas the red-sideband beam splitter acts as a noise-free quantum state-swap channel that directly transcribes $g_{+}^{(2)}$ onto $g_{c}^{(2)}(\tau)$ (preserving sub-Poissonian anti-bunching whenever thermal cavity noise is suppressed), the blue-sideband parametric amplifier amplifies the signal at the price of adding an unavoidable spontaneous-emission noise floor that masks weak graviton signatures and pulls $g_{c}^{(2)}(\tau)$ toward the thermal bunching limit $g_{c}^{(2)} \to 2$.

These general features are illustrated quantitatively in Figs.~\ref{fig:blue_sideband_1} and \ref{fig:blue_sideband_2}, displaying contour maps of the cavity second-order coherence $g_{c}^{(2)}(\tau)$ governed by Eq.~(\ref{DEG10}) across representative slices of the parameter space. In Fig.~\ref{fig:blue_sideband_1}(a), we examine the case of a single-graviton Fock state ($|1_{+}\rangle$, with $\overline{n}_{+} = 1$ and $g_{+}^{(2)} = 0$) interacting with a resonator initialized in a thermal state ($g_{c}^{(2)}(0) = 2$) as a function of the parametric gain $s(\tau) = \sinh^{2}(G\Delta\tau)$ and the (initial) thermal cavity occupation $\overline{n}_{c}$. In contrast to the red-sideband beam splitter of Fig.~\ref{fig:red_sideband_1}(a), the contours never cross below $g_{c}^{(2)}(\tau) = 1$: instead, $g_{c}^{(2)}(\tau)$ remains strictly bounded within the bunched interval $1.5 \leq g_{c}^{(2)}(\tau) < 2$ throughout the entire parameter plane, attaining its lower bound $g_{c}^{(2)} = 1.5$ only along the zero-temperature axis $\overline{n}_{c} \to 0$ [as predicted by Eq.~(\ref{DEG12})] and asymptotically approaching $2$ whenever $s(\tau) \ll 1$ or $\overline{n}_{c}$ dominates. Figure~\ref{fig:blue_sideband_1}(b) explores the dependence on the general initial graviton coherence $g_{+}^{(2)} \in [0, 4]$ and the parametric gain $s(\tau)$ at fixed multiplicities $\overline{n}_{+} = 2$ and $\overline{n}_{c} = 1$. Here, the spontaneous pair-creation floor $4\overline{n}_{+} + 2$ compresses the dynamic range of the output statistics into a narrow bunched band around the thermal value $g_{c}^{(2)} \simeq 2$, preventing even strongly anti-bunched input states ($g_{+}^{(2)} \to 0$) from yielding sub-Poissonian cavity light while simultaneously damping extreme super-Poissonian fluctuations ($g_{+}^{(2)} > 2$).

Figure~\ref{fig:blue_sideband_2} further clarifies the interplay between multi-quantum Fock inputs and initial cavity statistics in the blue-sideband amplifier. In Fig.~\ref{fig:blue_sideband_2}(a), we vary the Fock graviton number $n_{+} \in [1, 10]$ (with $\overline{n}_{+} = n_{+}$ and $g_{+}^{(2)} = 1 - 1/n_{+}$) against the initial thermal cavity occupation $\overline{n}_{c}$ at fixed parametric gain $s = 1$. In agreement with Eq.~(\ref{DEG13}) (which gives $g_{c}^{(2)}(\tau) = (n_{+} + 2)/(n_{+} + 1) \in [1, 1.5]$ along the $\overline{n}_{c} \to 0$ axis), the contours remain strictly super-Poissonian ($1 < g_{c}^{(2)}(\tau) < 2$) across the entire plane, monotonically drifting toward the thermal limit $g_{c}^{(2)} \to 2$ as either $n_{+}$ or $\overline{n}_{c}$ increases. Finally, Fig.~\ref{fig:blue_sideband_2}(b) varies the initial cavity coherence $g_{c}^{(2)}(0) \in [0, 3]$ against the parametric gain $s(\tau)$ for a single graviton ($|1_{+}\rangle$, $\overline{n}_{+} = 1$, $g_{+}^{(2)} = 0$) at fixed cavity background $\overline{n}_{c} = 0.5$. When the resonator itself is initialized in a strongly sub-Poissonian state ($g_{c}^{(2)}(0) < 1$), $g_{c}^{(2)}(\tau)$ starts below unity at infinitesimal gain ($s(\tau) \ll 1$), but spontaneous twin-beam pair creation rapidly drives $g_{c}^{(2)}(\tau)$ across the Poissonian threshold $g_{c}^{(2)}(\tau) = 1$ as $s(\tau)$ increases, confirming that active two-mode squeezing cannot preserve sub-Poissonian signatures once parametric amplification sets in.

\subsection{The quantum state of cosmic gravitons}
As already stressed, prior to switching on the cavity--graviton coupling at the initial time $\tau_{0}$, the cavity field and the relic gravitons are statistically independent. In our discussion, $\tau_{0}$ marks the onset of the laboratory interaction inside the resonator, whereas the quantum state of the relic gravitons is determined entirely by the cosmological dynamics preceding $\tau_{0}$. We are now going to compute the quantum state of relic gravitons and the corresponding second-order coherence of the bright mode at $\tau_{0}$. From Eq.~(\ref{DRIVA1}), we deduce the following pair of coupled Heisenberg equations during cosmological expansion:
\begin{equation}
\widehat{a}^{\,\,\prime} = 
- i \omega_{g}\,\, \widehat{a} + {\mathcal H} \,\,\widehat{b}^{\dagger}, \qquad \widehat{b}^{\,\, \prime} =  
- i \omega_{g}\,\, \widehat{b} +  {\mathcal H} \,\, \widehat{a}^{\dagger}.
\label{HHH}
\end{equation}
The two equations for $\widehat{a}$ and $\widehat{b}$ can be decoupled by introducing the linear combinations $\widehat{F}_{\pm} = \widehat{a} \pm \widehat{b}^{\dagger}$, which obey
\begin{equation}
\widehat{F}_{+}^{\,\,\prime} - {\mathcal H} \,\,\widehat{F}_{+} = - i \, \omega_{g}\, \widehat{F}_{-},\qquad \widehat{F}_{-}^{\,\,\prime} + {\mathcal H} \,\, \widehat{F}_{-} = - i \,\omega_{g}\,\widehat{F}_{+}.
\label{HHH2}
\end{equation}
From the first relation in Eq.~(\ref{HHH2}), we can express $\widehat{F}_{-}$ in terms of $\widehat{F}_{+}$ and its conformal-time derivative, namely $\widehat{F}_{-} = i\, [\widehat{F}_{+}^{\prime} - {\mathcal H} \widehat{F}_{+}]/\omega_{g}$; substituting this expression into the second relation of Eq.~(\ref{HHH2}) yields a decoupled second-order equation for $\widehat{F}_{+}$:
\begin{equation}
\widehat{F}_{+}^{\,\prime\prime} + \biggl[ \omega_{g}^2 - \frac{a^{\prime\prime}}{a} \biggr] \widehat{F}_{+} = 0.
\label{HHH3}
\end{equation}
Once $\widehat{F}_{+}$ is determined from Eq.~(\ref{HHH3}), $\widehat{F}_{-}$ follows directly by differentiation. Equation~(\ref{HHH3}) exhibits two distinct physical regimes. When $\omega_{g}^2 \gg |a^{\prime\prime}/a|$, the operator $\widehat{F}_{+}(\tau)$ oscillates as a free plane wave; this regime governs the initial adiabatic vacuum normalization deep inside the inflationary stage. Later on, the gravitational pump field exceeds the mode frequency ($|a^{\prime\prime}/a| \gg \omega_{g}^2$), and the approximate super-horizon solution of Eq.~(\ref{HHH3}) takes the form
\begin{equation}
\widehat{F}_{+}(\tau) = 
a(\tau) \widehat{A} + a(\tau) \widehat{B}\int^{\tau} \frac{d\tau^{\prime}}{a^2(\tau^{\prime})},
\label{HHH4}
\end{equation}
where $\widehat{A}$ and $\widehat{B}$ are two constant operators ultimately fixed by the initial data during the inflationary stage of expansion.
Finally, upon horizon re-entry ($\tau \to \tau_{0}$), the solution returns to a superposition of positive- and negative-frequency plane waves. These asymptotic regimes are matched across the two turning points $\tau_{\mathrm{ex}}$ and $\tau_{\mathrm{re}}$, defined by $\omega_{g}^2 \simeq |a^{\prime\prime}/a|$. This approach can be followed, for instance, in Ref. \cite{WWW}. We recall, in this respect, that
\begin{equation}
a^{\prime\prime}/a = {\mathcal H}^2 + {\mathcal H}^{\prime} = a^2 \, H^2 \biggl(2 + \dot{H}/H^2\biggr) \equiv {\mathcal H}^2 
[2 - \epsilon(\tau)],
\label{HHH5}
\end{equation}
where $H = \dot{a}/a$ is the Hubble rate, the overdot denotes differentiation with respect to cosmic time $t$, and $\epsilon(\tau) = - \dot{H}/H^2$ is the standard slow-roll parameter. During the inflationary stage $\epsilon \ll 1$, and a sharper bound follows from the inflationary consistency relations $n_{T} \simeq - 2 \epsilon \simeq - r_{T}/8$, where $r_{T} < {\mathcal O}(0.03)$ denotes the tensor-to-scalar ratio. During the subsequent radiation- and matter-dominated stages of decelerated expansion, we have instead $\epsilon = {\mathcal O}(1)$.

At late times $\tau \gg \tau_{\mathrm{re}}$ [and in particular at the onset of the cavity measurement for $\tau = {\mathcal O}(\tau_{0})$], the Heisenberg operators are related to the initial adiabatic modes $(\widehat{a}_{\mathrm{in}}, \widehat{b}_{\mathrm{in}})$ via the transformation
\begin{eqnarray}
\widehat{a}(\tau) &=& u(\tau) \,\, \widehat{a}_{\mathrm{in}}  - v(\tau)\,\, \widehat{b}_{\mathrm{in}}^{\dagger},
\label{HHHa}\\
\widehat{b}^{\dagger}(\tau) &=& u^{\ast}(\tau) \,\, \widehat{b}^{\dagger}_{\mathrm{in}}  - v^{\ast}(\tau)\,\, \widehat{a}_{\mathrm{in}},
\label{HHHb}
\end{eqnarray}
where unitarity enforces $|u(\tau)|^{2} - |v(\tau)|^{2} = 1$. The two complex functions 
$u(\tau)$ and $v^{\ast}(\tau)$ are in fact given by:
\begin{eqnarray}
u(\tau) &=& \frac{1}{2} \bigl[A(\omega_{g}, \tau_{\mathrm{ex}},\tau_{\mathrm{re}}) + i\, B(\omega_{g}, \tau_{\mathrm{ex}},\tau_{\mathrm{re}})\bigr] e^{- i \, \omega_{g} (\Delta \tau + \tau_{\mathrm{ex}})}
\label{BC1}\\
v^{\ast}(\tau) &=& - \frac{1}{2} \bigl[A(\omega_{g}, \tau_{\mathrm{ex}},\tau_{\mathrm{re}}) - i\, B(\omega_{g}, \tau_{\mathrm{ex}},\tau_{\mathrm{re}})\bigr] e^{i \, \omega_{g} (\Delta \tau + \tau_{\mathrm{ex}})}
\label{BC2}
\end{eqnarray}
where, in these formulas, $\Delta\tau= (\tau - \tau_{re})$; we stress that in connection with 
the explicit form of the degrees of coherence $\Delta \tau = \tau -\tau_{0}$ but since 
the phases will eventually cancel in the final result, no confusion is possible. With these caveats 
the transfer coefficients $A(\omega_{g}, \tau_{\mathrm{ex}}, \tau_{\mathrm{re}})$ and $B(\omega_{g}, \tau_{\mathrm{ex}}, \tau_{\mathrm{re}})$ are defined by
\begin{eqnarray}
A(\omega_{g}, \tau_{\mathrm{ex}},\tau_{\mathrm{re}}) &=& \biggl(\frac{a_{\mathrm{re}}}{a_{\mathrm{ex}}}\biggr) \, Q(\omega_{g}, \tau_{\mathrm{ex}}, \tau_{\mathrm{re}}),
\label{BC3}\\
B(\omega_{g}, \tau_{\mathrm{ex}}, \tau_{\mathrm{re}}) &=& \biggl(\frac{{\mathcal H}_{\mathrm{re}}}{\omega_{g}} \biggr) \, \biggl(\frac{a_{\mathrm{re}}}{a_{\mathrm{ex}}}\biggr) \, Q(\omega_{g}, \tau_{\mathrm{ex}}, \tau_{\mathrm{re}})
- \biggl(\frac{a_{\mathrm{ex}}}{a_{\mathrm{re}}}\biggr) \biggl(\frac{{\mathcal H}_{\mathrm{ex}} + i \omega_{g}}{\omega_{g}}\biggr),
\label{BC4}\\
Q(\omega_{g}, \tau_{\mathrm{ex}}, \tau_{\mathrm{re}}) &=& 1 - ({\mathcal H}_{\mathrm{ex}} + i \omega_{g}) \int_{\tau_{\mathrm{ex}}}^{\tau_{\mathrm{re}}} \frac{a_{\mathrm{ex}}^2}{a^2(\tau^{\prime})} \,\, d \tau^{\prime}.
\label{BC5}
\end{eqnarray}
When the scale factor grows substantially between horizon exit and re-entry ($a_{\mathrm{re}}/a_{\mathrm{ex}} \gg 1$), the integral in $Q(\omega_{g}, \tau_{\mathrm{ex}}, \tau_{\mathrm{re}})$ is dominated near its lower limit $\tau_{\mathrm{ex}}$, so that $Q(\omega_{g}, \tau_{\mathrm{ex}}, \tau_{\mathrm{re}}) \sim \mathcal{O}(1)$ while the first term in $B(\omega_{g}, \tau_{\mathrm{ex}}, \tau_{\mathrm{re}})$ scales as $\mathcal{O}(a_{\mathrm{re}}/a_{\mathrm{ex}}) \gg 1$. Since  the leading $\mathcal{O}(a_{\mathrm{re}}/a_{\mathrm{ex}})$ components of $A$ and $B$ share a purely real ratio (${\mathcal H}_{\mathrm{re}}/\omega_{g}$), preserving the condition $|u(\tau)|^{2} - |v(\tau)|^{2} = 1$ requires retaining the subleading $\mathcal{O}(a_{\mathrm{ex}}/a_{\mathrm{re}})$.
We can therefore expand the results of Eq. (\ref{BC3})--(\ref{BC4}) by enforcing 
the condition $|u(\tau)|^{2} - |v(\tau)|^{2} = 1$ and the result of this strategy 
becomes 
\begin{eqnarray} 
u(\tau) &=& \frac{e^{- i \omega\tau}}{2} \biggl\{ \biggl[ i + (1 - i\, q_{\mathrm{ex}}) \, {\mathcal I}(\tau_{\mathrm{ex}}, \tau_{\mathrm{re}}) \biggr] (q_{\mathrm{re}} - i) \biggl(\frac{a_{\mathrm{re}}}{a_{\mathrm{ex}}}\biggr) + (1 - i \, q_{\mathrm{ex}}) \biggl(\frac{a_{\mathrm{ex}}}{a_{\mathrm{re}}}\biggr) \biggr\}, \nonumber\\
 v(\tau) &=& \frac{e^{- i \omega_{g} \tau}}{2} \biggl\{ \biggl[ - 1 + (q_{\mathrm{ex}} + i)\,{\mathcal I}(\tau_{\mathrm{ex}}, \tau_{\mathrm{re}}) \biggr] (q_{\mathrm{re}} - i) \biggl(\frac{a_{\mathrm{re}}}{a_{\mathrm{ex}}}\biggr) + (1 + i \, q_{\mathrm{ex}}) \biggl(\frac{a_{\mathrm{ex}}}{a_{\mathrm{re}}}\biggr) \biggr\}, 
 \label{BC6} 
 \end{eqnarray}
where the three auxiliary quantities  introduced in Eq. (\ref{BC6}), are
\begin{equation}
q_{ex} = a_{ex} \, H_{ex}/\omega_{g}, \qquad q_{re} = a_{re} \, H_{re}/\omega_{g}, \qquad  {\mathcal I}(\tau_{ex}, \tau_{re}) = \omega_{g} \, 
\int_{\tau_{ex}}^{\tau_{re}} \biggl[\frac{a_{ex}}{a(\tau)}\biggr]^2 \, d\tau.
\label{BC7}
\end{equation}
Equation (\ref{BC6}) can be further simplified and the final (approximate) result is given by:
\begin{equation}
u(\tau) \,\simeq\,  \frac{1}{2}\biggl[ \biggl(\frac{a_{\mathrm{re}}}{a_{\mathrm{ex}}}\biggr) + \biggl(\frac{a_{\mathrm{ex}}}{a_{\mathrm{re}}}\biggr)\biggl], \qquad 
v(\tau) \,\simeq\, \frac{1}{2}\biggl[ \biggl(\frac{a_{\mathrm{ex}}}{a_{\mathrm{re}}}\biggr) - \biggl(\frac{a_{\mathrm{re}}}{a_{\mathrm{ex}}}\biggr)\biggl].
\label{BC8}
\end{equation}
Substituting Eqs.~(\ref{HHHa})--(\ref{HHHb}) into the bright-mode definition of Eq.~(\ref{DRIVA3}) and dropping unessential arguments for the sake of conciseness, the bright graviton operator at $\tau_{0}$ can be written as
\begin{equation}
\widehat{a}_{+}(\tau_{0}) = \frac{u(\tau_{0}) \bigl[ \widehat{a}_{\mathrm{in}} + \widehat{b}_{\mathrm{in}} \bigr] - v(\tau_{0}) \bigl[ \widehat{a}^{\,\,\dagger}_{\mathrm{in}} + \widehat{b}^{\,\,\dagger}_{\mathrm{in}} \bigr]}{\sqrt{2}} \equiv u(\tau_{0})\,\widehat{a}_{+,\mathrm{in}} - v(\tau_{0})\,\widehat{a}_{+,\mathrm{in}}^{\,\dagger},
\label{ap14}
\end{equation}
where $\widehat{a}_{+,\mathrm{in}} = (\widehat{a}_{\mathrm{in}} + \widehat{b}_{\mathrm{in}})/\sqrt{2}$ denotes the initial bright-mode annihilation operator. Notice that Eq.~(\ref{ap14}) has the exact structure of a single-mode transformation acting on $\widehat{a}_{+,\mathrm{in}}$.

\begin{figure}[!ht]
\centering
\includegraphics[height=8.7cm]{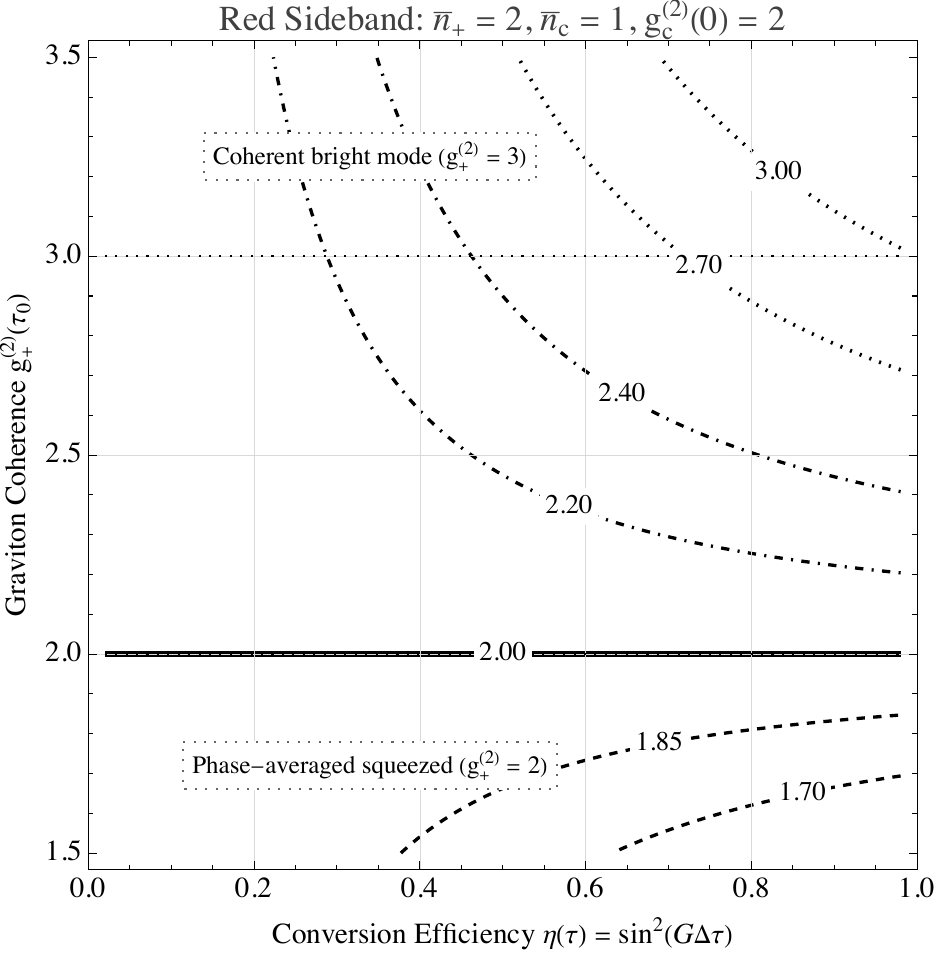}
\includegraphics[height=8.7cm]{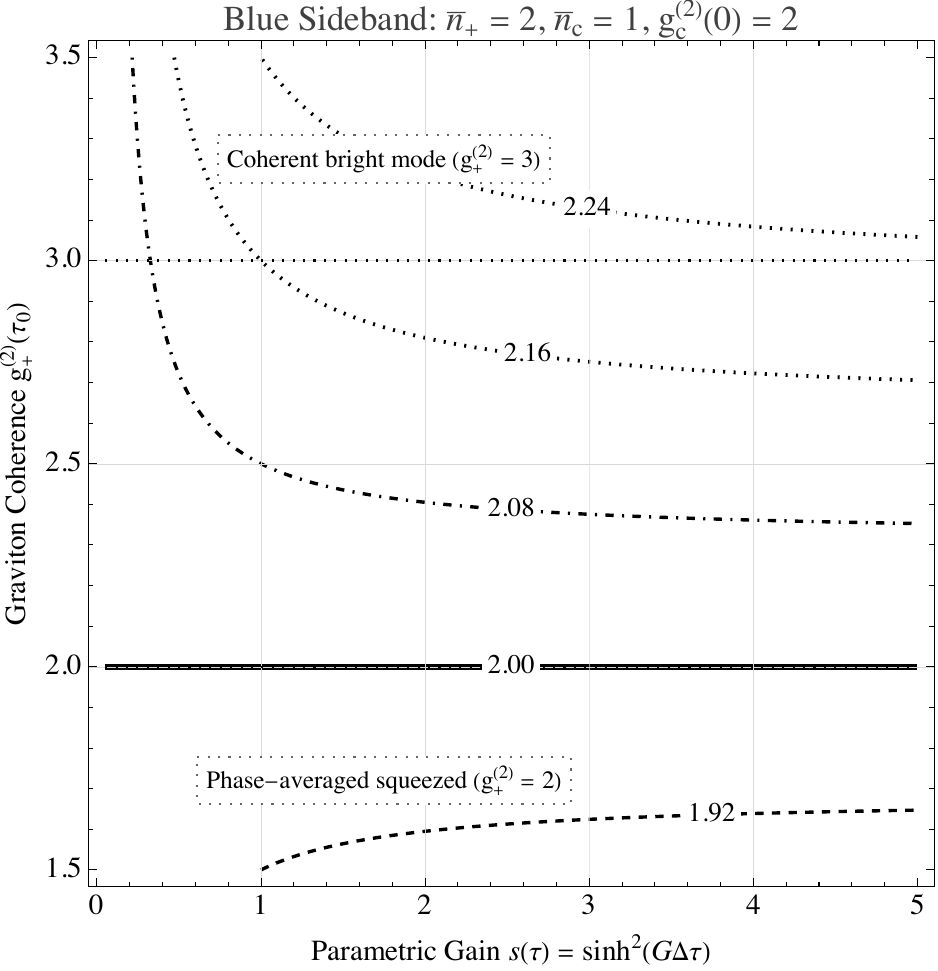}
\caption{Zero-delay degree of second-order coherence $g_{c}^{(2)}(\tau)$ of the cavity fluctuations as a function of the initial graviton coherence $g_{+}^{(2)}(\tau_{0}) \in [1.5, 3.5]$ for fixed multiplicities $\overline{n}_{+} = 2$ and $\overline{n}_{c} = 1$ against a thermal cavity background ($g_{c}^{(2)}(0) = 2$). Horizontal dotted reference lines mark the two cosmological squeezed-state benchmarks: phase-averaged or single-mode reduced relic gravitons ($g_{+}^{(2)} = 2$) and the phase-coherent bright mode of a two-mode squeezed vacuum ($g_{+}^{(2)} = 3$).
\textbf{[(a) left plot]} Red-sideband beam-splitter regime of Eq.~(\ref{DEG9}) versus conversion efficiency $\eta(\tau) = \sin^{2}(G\Delta\tau)$ (dashed lines: $g_{c}^{(2)} = 1.70, 1.85$; thick solid line: invariant thermal benchmark $g_{c}^{(2)} = 2.00$; dot-dashed lines: $2.20, 2.40$; dotted lines: $2.70, 3.00$).
\textbf{[(b) right plot]} Blue-sideband parametric amplification regime of Eq.~(\ref{DEG10}) versus parametric gain $s(\tau) = \sinh^{2}(G\Delta\tau)$ (dashed lines: $g_{c}^{(2)} = 1.85, 1.92$; thick solid line: $g_{c}^{(2)} = 2.00$; dot-dashed line: $2.08$; dotted lines: $2.16, 2.24$), illustrating how spontaneous parametric pair creation compresses super-thermal graviton bunching.}
\label{fig:cosmic_vs_gplus}
\end{figure}

To evaluate the initial degree of second-order coherence $g_{+}^{(2)}(\tau_{0})$, let us first consider an initial Fock state in the bright/dark basis, $|\mathrm{in}\rangle = |n_{+}^{(\mathrm{in})}, n_{-}^{(\mathrm{in})}\rangle$ [or, more generally, a product state $|n_{a}^{(\mathrm{in})}, n_{b}^{(\mathrm{in})}\rangle$ projected onto the bright occupation $n_{+}^{(\mathrm{in})}$]. Because $\widehat{a}_{+}(\tau_{0})$ in Eq.~(\ref{ap14}) depends solely on $\widehat{a}_{+,\mathrm{in}}$ and $\widehat{a}_{+,\mathrm{in}}^{\,\dagger}$, the mean bright-mode multiplicity is $\overline{n}_{+}(\tau_{0}) = |u(\tau_{0})|^{2} n_{+}^{(\mathrm{in})} + |v(\tau_{0})|^{2} [n_{+}^{(\mathrm{in})} + 1]$, and the exact zero-delay degree of second-order coherence evaluates to
\begin{equation}
g_{+}^{(2)}(\tau_{0}) = \frac{|v(\tau_{0})|^4 \,[n_{+}^{(\mathrm{in})} +1] \, [n_{+}^{(\mathrm{in})} +2] + |u(\tau_{0})|^4 \, n_{+}^{(\mathrm{in})}  \, [n_{+}^{(\mathrm{in})} -1]  + 
|u(\tau_{0})|^2 \,   |v(\tau_{0})|^2 \, \bigl[2n_{+}^{(\mathrm{in})} + 1\bigr]^{2}}{\Bigl\{|u(\tau_{0})|^2 n_{+}^{(\mathrm{in})} + |v(\tau_{0})|^2 \bigl[n_{+}^{(\mathrm{in})} + 1\bigr]\Bigr\}^2}.
\label{ap15}
\end{equation}
Equation~(\ref{ap15}) clarifies the distinction between the cases $g_{+}^{(2)}(\tau_{0}) \to 3$ and $g^{(2)}(\tau_{0}) \to 2$ for squeezed relic gravitons. In short the most relevant physical regimes are the following.
\begin{itemize}
\item {\em Single-mode squeezed bright state ($g_{+}^{(2)}(\tau_{0}) \to 3$):} When the gravitons originate from the adiabatic vacuum ($n_{+}^{(\mathrm{in})} \to 0$, i.e., $|0_{+}, 0_{-}\rangle = |0_{a}, 0_{b}\rangle$), Eq.~(\ref{ap15}) simplifies directly to
\begin{equation}
g_{+}^{(2)}(\tau_{0}) = \frac{2 |v(\tau_{0})|^{4}}{|v(\tau_{0})|^{4}} + \frac{|u(\tau_{0})|^{2}}{|v(\tau_{0})|^{2}} = 3 + \frac{1}{|v(\tau_{0})|^{2}} = 3 + \frac{1}{\overline{n}_{+}(\tau_{0})},
\label{ap16}
\end{equation}
where we used $|u(\tau_{0})|^{2} = 1 + |v(\tau_{0})|^{2}$ and $\overline{n}_{+}(\tau_{0}) = |v(\tau_{0})|^{2} = |c_{-}(\omega_{g})|^{2}$. In the large-squeezing cosmological regime ($\overline{n}_{+}(\tau_{0}) \gg 1$), the degree of second-order coherence of the phase-coherent bright mode approaches $g_{+}^{(2)}(\tau_{0}) \to 3$, reflecting the characteristic super-thermal bunching of a single-mode squeezed vacuum.
\item {\em Individual mode or phase-averaged / uncorrelated limit ($g^{(2)}(\tau_{0}) \to 2$):} By contrast, if one evaluates the second-order coherence of a \emph{single} momentum mode $\widehat{a}(\tau_{0})$ individually (tracing over its opposite-momentum partner $\widehat{b}(\tau_{0})$ in Eqs.~(\ref{HHHa})--(\ref{HHHb})), the reduced density operator is purely thermal with $\overline{n}_{a}(\tau_{0}) = |v(\tau_{0})|^{2}$ and $\langle \widehat{a}^{\,\dagger\,2}\widehat{a}^{2}\rangle = 2|v(\tau_{0})|^{4}$, yielding $g_{a}^{(2)}(\tau_{0}) = g_{b}^{(2)}(\tau_{0}) = 2$ for all squeezing parameters. The same thermal value $g_{+}^{(2)}(\tau_{0}) = 2$ also arises if the cross-mode squeezing correlations between $\widehat{a}$ and $\widehat{b}$ are washed out (for instance, upon averaging over the squeezing phase or combining two uncorrelated polarization modes, where $\langle \widehat{a}^{\,\dagger}\widehat{b}^{\,\dagger}\widehat{b}\widehat{a}\rangle = \overline{n}_{a}\overline{n}_{b}$ instead of $2\overline{n}_{a}\overline{n}_{b} + \overline{n}_{a}$).
\item {\em Large initial occupation limit ($g_{+}^{(2)}(\tau_{0}) \to 1$):} Finally, in the opposite classical limit of a highly populated initial state ($n_{+}^{(\mathrm{in})} \to \infty$), Eq.~(\ref{ap15}) reduces to $g_{+}^{(2)}(\tau_{0}) \to 1$, recovering Poissonian statistics.
\end{itemize}
To directly contrast the imprint of cosmological squeezed states across both driving regimes, Fig.~\ref{fig:cosmic_vs_gplus} displays the cavity degree of second-order coherence $g_{c}^{(2)}(\tau)$ as a function of the initial graviton coherence $g_{+}^{(2)}(\tau_{0}) \in [1.5, 3.5]$ for fixed occupations $\overline{n}_{+} = 2$ and $\overline{n}_{c} = 1$ in a thermal resonator background ($g_{c}^{(2)}(0) = 2$). In the red-sideband beam-splitter configuration of Fig.~\ref{fig:cosmic_vs_gplus}(a), increasing the conversion efficiency $\eta(\tau) = \sin^{2}(G\Delta\tau)$ smoothly maps the graviton statistics onto the cavity light: for phase-averaged or single-mode thermalized relic gravitons ($g_{+}^{(2)} = 2$), the output remains locked along the invariant contour $g_{c}^{(2)}(\tau) = 2.00$, whereas for a phase-coherent bright squeezed-vacuum mode ($g_{+}^{(2)} \to 3$), $g_{c}^{(2)}(\tau)$ rises monotonically from the thermal floor into the hyper-bunched regime ($g_{c}^{(2)} > 2$). Conversely, in the blue-sideband parametric amplifier of Fig.~\ref{fig:cosmic_vs_gplus}(b), spontaneous twin-beam pair creation injects an unavoidable quantum noise floor that compresses the output contours as the parametric gain $s(\tau) = \sinh^{2}(G\Delta\tau)$ increases, pulling the $g_{+}^{(2)} = 2$ trajectory slightly below $2$ while confining the $g_{+}^{(2)} = 3$ regime within a narrow bunched band ($2 < g_{c}^{(2)}(\tau) \lesssim 2.25$).

\subsection{The averaged multiplicity of the relic gravitons}
The total averaged multiplicity of the relic gravitons, 
$\overline{n}_{+}(\tau_{0}) = |u(\tau_{0})|^{2} n_{+}^{(\mathrm{in})} + |v(\tau_{0})|^{2} [n_{+}^{(\mathrm{in})} + 1]$ ultimately depends upon $\omega_{g}$ and also upon the maximal frequency of the spectrum. To clarify this point  
$|v(\tau_{0})|^2$ and $|u(\tau_{0})|^2$ can be explicitly estimated from Eq. (\ref{BC8}). Since 
both the approximate expression of Eq. (\ref{BC8}) and the exact results of Eqs. (\ref{BC1})--(\ref{BC2}) imply 
$|u(\tau_{0})|^2 = 1 + |v(\tau_{0})|^2$, only $|v(\tau_{0})|^2$  determines the total averaged multiplicity 
\begin{equation}
\overline{n}_{+}(\tau_{0}) = [|v(\tau_{0})|^{2} +1] n_{+}^{(\mathrm{in})} + |v(\tau_{0})|^{2} [n_{+}^{(\mathrm{in})} + 1].
\label{AVMULT0}
\end{equation}
Thus, in the limit $n_{+}^{(\mathrm{in})}\to 0$ the total averaged multiplicity is simply given by $\overline{n}_{+}(\tau_{0}) = |v(\tau_{0})|^{2}$. For the direct estimate $|v(\tau_{0})|^2$ we consider 
the standard situation where $\tau_{\mathrm{ex}}$ takes place during an inflationary stage where 
\begin{equation}
H\, a = - \frac{1}{(1 - \epsilon) \, \tau}, \qquad \epsilon = - \dot{H}/H^2\ll 1, \qquad \tau \leq - \tau_{1}.
\label{AVMULT1}
\end{equation}
In Eq. (\ref{AVMULT1}) $\tau_{1}$ marks the end of the inflationary stage and since $\epsilon \ll 1$ 
during inflation $a_{1} H_{1} = {\mathcal O}(1/\tau_{1})$. The reentry $\tau_{re}$ occurs in the decelerated stage of expansion for $\tau \geq - \tau_{1}$ 
\begin{equation}
H\, a = \frac{\delta}{ \tau + \tau_{1} [ 1 + y] }, \qquad y = y(\epsilon, \delta)= (1 - \epsilon)\delta, \qquad \tau \geq - \tau_{1}.
\label{AVMULT2}
\end{equation}
Equation (\ref{AVMULT2}) describes a stage of decelerated expansion (i.e. $\delta > 0$); more specifically 
when $\delta \to 1$ the background is dominated by radiation; conversely when $\delta \neq 1$ the expansion rate is, respectively, either 
slower (i.e. $\delta < 1$) or faster (i.e. $\delta > 1$) than radiation. Because of the presence of $y(\epsilon, \delta)$ in Eqs. (\ref{AVMULT1})--(\ref{AVMULT2})  
the scale factor and the expansion rate are explicitly continuous across the transition for any value of $\delta$ and $\epsilon$. The post-inflationary evolution might not be directly dominated by radiation and, in this case, 
between the end of inflation (at a typical curvature scale $H_{1}$) and the onset of radiation (at 
$H_{r}$) a long intermediate stage can arise, as suggested in Refs. \cite{WWW,WWW1}; during the 
intermediate stage the expansion rate is controlled by $\delta$. Different scenarios lead to distinct averaged multiplicities since $(a_{re}/a_{ex})^2$ [following  from Eqs. (\ref{AVMULT1})--(\ref{AVMULT2})] is given by:
\begin{equation}
\frac{a_{re}^2}{a_{ex}^2} = \frac{[(\tau_{re}/\tau_{1} +1)/y +1]^{2 \delta}}{(\tau_{ex}/\tau_{1})^{- 2/(1 - \epsilon)}} = y^{-2 \delta} \, \biggl(\frac{\omega_{g}}{a_{1} \, H_{1}}\biggr)^{- 2\delta - 2/(1 - \epsilon)}.
\label{AVMULT3}
\end{equation}
In Eq. (\ref{AVMULT3}) $a_{1} \, H_{1}$ is related to the maximal frequency of the spectrum \cite{QM3} (see also \cite{numax}); more specifically we have 
\begin{equation}
\frac{\omega_{g}}{\omega_{\mathrm{max}}} = \frac{\omega_{g}}{a_{0} \, H_{0}} \biggl(\frac{a_{0} \, H_{0}}{a_{eq} \, H_{eq}}\biggr) \biggl(\frac{a_{eq} \, H_{eq}}{a_{r} \, H_{r}}\biggr) \biggl(\frac{a_{r} \, H_{r}}{a_{1} \, H_{1}}\biggr).
\label{AVMULT3a}
\end{equation}
The $\delta$-phase described by Eq. (\ref{AVMULT2}) extends between $H_{1}$ down to a curvature scale $H_{r}$ at the beginning of the radiation-dominated stage\footnote{When $H < H_{r}$ the conventional evolution of the concordance paradigm implies that
$ 3 H_{eq}^2 \overline{M}_{P}^2 = 2 \rho_{M0}(a_{0}/a_{eq})^3$ at the time of matter-radiation 
equality so that  $(a_{0}/a_{eq}) = \Omega_{M\,0}/\Omega_{R\,0}$; with the same logic we can also
compute  $(a_{0} \, H_{0})/(a_{eq}\, H_{eq}) = (2 \, \Omega_{R\, 0})^{-1/4} \sqrt{H_{0}/H_{eq}}$. We recall that $\Omega_{R\,0}$ and  $\Omega_{M0}$ are two of the key parameters of the concordance scenario \cite{CCa,CCb,CCc} namely the present critical fractions of radiation and matter.}. 
Since between $H_{r}$ and $H_{eq}$  the evolution is dominated by radiation we also have that
\begin{equation}
\biggl(\frac{a_{eq}^4 \, H_{eq}^2}{a_{r}^4 H_{r}^2}\biggr) = \frac{a_{eq}^4 \, T_{eq}^4 \, g_{\rho,\,eq}}{a_{r}^4 \, T_{r}^4 g_{\rho,\, r}} = \biggl(\frac{g_{\rho,\,eq}}{g_{\rho,\,r}}\biggr)  \biggl(\frac{g_{s,\,r}}{g_{s,\,eq}}\biggr)^{4/3}.
\label{AVMULT4}
\end{equation} 
In Eq. (\ref{AVMULT4}) $g_{\rho}$ and $g_{s}$ denote, respectively, the number of effective relativistic degrees of freedom appearing in the energy and entropy densities of the plasma. This simplified estimate follows by assuming local thermal 
equilibrium at $H_{r}$; thus if the entropy density is conserved $g_{s,\,r} \, a_{r}^3 \, T_{r}^3 = g_{s,\,eq} \, a_{eq}^3 \, T_{eq}^3$ and this observation determines the redshift between the two epochs. In the standard situation where $g_{s,\, r}= g_{\rho,\, r} = 106.75$ and $g_{s,\, eq}= g_{\rho,\, eq} = 3.94$ so that difference due to $g_{s}$ and $g_{\rho}$ in the final results is actually negligible for the present purposes\footnote{The difference due to $g_{s}$ and $g_{\rho}$ in the final results actually involves a factor $1.3$ (instead of $1$) at the level of Eq. (\ref{AVMULT4}).}. This means that 
\begin{equation}
|v(\tau_{0})|^2 = \frac{1}{4} \biggl|\frac{a_{\mathrm{re}}}{a_{\mathrm{ex}}}\biggr|^2 = 
\biggl(\frac{\omega_{g}}{\omega_{\mathrm{max}}}\biggr)^{- 4 + n_{T}(\delta,r_{T})},
\label{AVMULT5}
\end{equation}
where the slope $n_{T}(\delta\, r_{T})$ is given by:
\begin{equation}
n_{T}(\delta,r_{T})= 4 - \frac{32}{16 - r_{T}} - 2 \delta \simeq 2 - 2 \delta + {\mathcal O}(r_{T}).
\label{AVMULT6}
\end{equation}
where we used $\epsilon \simeq r_{T}/16$. According to eq. (\ref{AVMULT6}), when $\delta \to 1$ (and the post-inflationary evolution is dominated by radiation) we have that $n_{T} \to - 2\epsilon = - r_{T}/8 \ll 1$. 
where the explicit value of the maximal frequency $\omega_{\mathrm{max}}$ is now given by:
\begin{equation}
\omega_{\mathrm{max}} = \frac{\sqrt{H_{0} \, M_{P}}}{2 \pi} \, (2 \, \Omega_{R\,0})^{1/4} \sqrt{\frac{H_{1}}{M_{P}}}
\biggl(\frac{g_{\rho,\, r}}{g_{\rho,\,eq}}\biggr)^{1/4} \biggl(\frac{g_{s,\, eq}}{g_{s,r}}\biggr)^{1/3} 
\biggl(\frac{H_{r}}{H_{1}}\biggr)^{(\delta-1)/[2 (\delta +1)]}.
\label{AVMULT7}
\end{equation}
We recall that, in our discussion, we preferred to employ angular frequencies; in Eq. (\ref{AAINT}) (as well as in other observational analyses \cite{LIGO1,LIGO2,LIGO3}) 
the frequencies $\nu$ are preferred. This distinction is unessential 
for the present ends but we recall, however that the two are related, in natural units,  as $\omega = k= 2 \pi \nu$. The result of Eq. (\ref{AVMULT7}) can also be be expressed, with shorthand notation, as 
$\omega_{max} = (H_{r}/H_{1})^{(\delta-1)/[2(\delta+1)]}\, \overline{\omega}_{max}$ where 
$\overline{\omega}_{max}$ corresponds to the maximal frequency when the post-inflationary evolution 
is dominated by radiation from $H_{1}$ down to $H_{eq}$. 
In this limit the explicit value of $\overline{\omega}_{\mathrm{max}}$ falls in the range of ${\mathcal O}(2)\, \mathrm{GHz}$ while $\overline{\nu}_{\mathrm{max}} = {\mathcal O}(300)\, \mathrm{MHz}$; more precisely, we have 
\begin{equation}
\overline{\nu}_{\mathrm{max}} = 1.708 \, \biggl(\frac{h_{0}^2 \, \Omega_{R\, 0}}{4.15\times 10^{-5}}\biggr) 
\biggl(\frac{r_{T}}{0.06}\biggr)^{1/4} \, \biggl(\frac{{\mathcal A}_{{\mathcal R}}}{2.41\times 10^{-9}}\biggr)^{1/4} \, \biggl(\frac{g_{\rho,\, r}}{g_{\rho,\,eq}}\biggr)^{1/4} \biggl(\frac{g_{s,\, eq}}{g_{s,r}}\biggr)^{1/3} \, \mathrm{GHz}.
\label{AVMULT8}
\end{equation}
When $g_{s,\, r}= g_{\rho,\, r} = 106.75$ and $g_{s,\, eq}= g_{\rho,\, eq} = 3.94$ the evolution of the relativistic species suppresses $\overline{\nu}_{max}$ by a factor ${\mathcal O}(0.75)$; this means that $\overline{\nu}_{max}$ moves from $1.7\, \mathrm{GHz}$ down to $1.2$ GHz. In Eq. (\ref{AVMULT8}) 
${\mathcal A}_{{\mathcal R}} = 2.41\times 10^{-9}$ denotes the characteristic amplitude of curvature 
inhomogeneities evaluated at the pivot scale $k_{p} = 0.002\, \mathrm{Mpc}^{-1}$; this quantity 
enters the estimate of $H_{1}$ (see Eq. (\ref{AVMULT7})) since $(H_{1}/M_{P}) = \sqrt{\pi\, \epsilon {\mathcal A}}_{{\mathcal R}}$ \cite{BBa,BBb,BBc,BBd,BBe}. If the consistency relations are enforced 
we can also estimate $(H_{1}/M_{P}) =\sqrt{\pi\, r_{T} {\mathcal A}_{{\mathcal R}}}/4$.

From Eq. (\ref{AVMULT0}) and (\ref{AVMULT5}) we have that, in the case of vacuum initial data (and for $\delta\to 1$), $\overline{n}_{+}(\tau_{0}) = {\mathcal O}(10^{24}) (\omega_{g}/\mathrm{kHz})^{-4}$. Similar figures are obtained for different values of $\delta$.
 \begin{figure}[!ht]
\centering
\includegraphics[height=8.7cm]{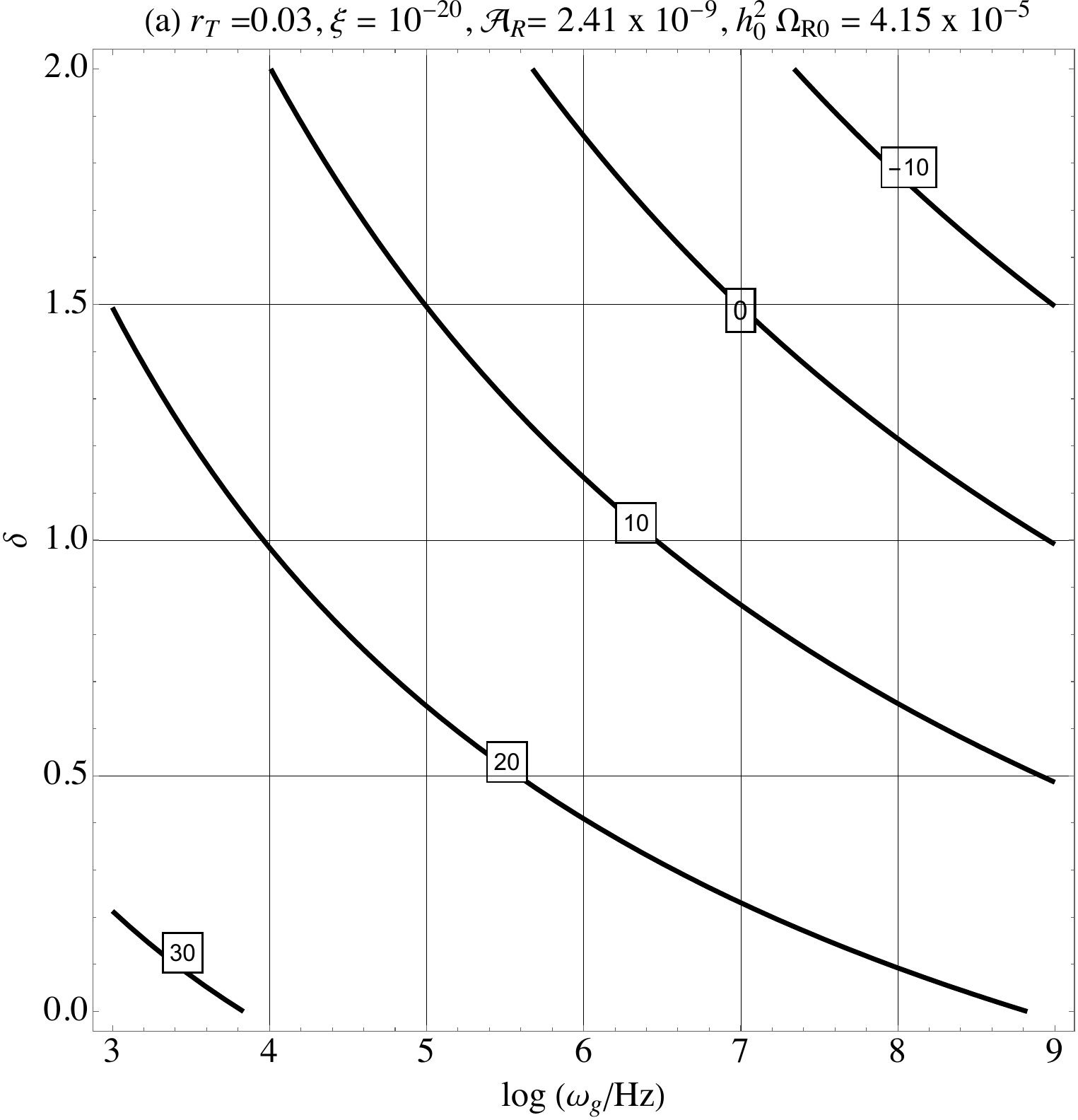}
\includegraphics[height=8.7cm]{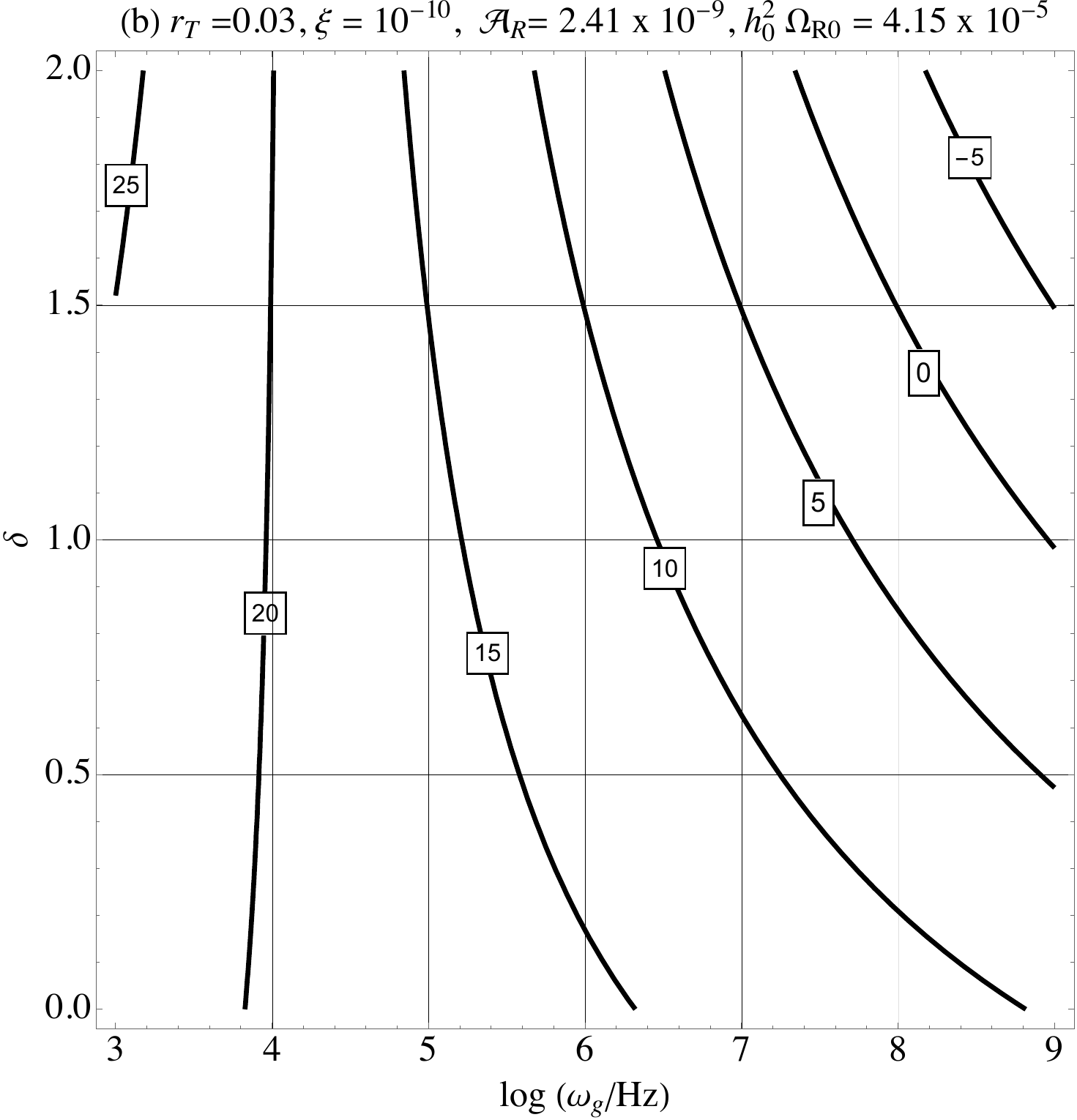}
\caption{We illustrate the common logarithm of $\overline{n}_{+}(\tau_{0})$ (see Eq. (\ref{AVMULT0})) 
in the case of vacuum initial data (i.e. $n_{+}^{(\mathrm{in})}\to 0$). 
\textbf{[(a) left plot]} The value of $\xi = H_{r}/H_{1}$ has been fixed to $10^{-20}$ while 
$\delta \leq 2$; we recall that for $\delta <1$ the expansion rate is slower than radiation while 
for $\delta > 1$ it is larger than radiation. \textbf{[(b) right plot]} The value of $\xi = H_{r}/H_{1}$ has been fixed to $10^{-10}$ for the same ranges of $\delta$ and $\omega_{g}$. When the averaged multiplicity 
goes to $1$ (or its logarithm goes to zero) the frequency approaches $\omega_{\mathrm{max}}$. }
\label{fig:avmult1}
\end{figure}
In Fig. \ref{fig:avmult1} we illustrate the common logarithm of the averaged 
multiplicity deduced from Eqs. (\ref{AVMULT0}) and (\ref{AVMULT5})--(\ref{AVMULT6}) in the case 
$n_{+}^{(\mathrm{in})}\to 0$. For different values of $\delta$ and $\xi$ we clearly see that $\overline{n}_{+}(\tau_{0}) \gg 1$ since the labels of the plots correspond to the common logarithms of the averaged 
multiplicity. In both plots, for the selected values of the parameters, there is 
a line where $\overline{n}_{+}(\tau_{0})\to 1$: this curve corresponds to the maximal frequency of the 
spectrum where a single graviton pair is produced for a given (comoving) frequency $\omega_{g}$.
Since $\omega_{\mathrm{max}} < {\mathcal O}(\mathrm{THz})$ the values of $\xi$ and $\delta$ are eventually constrained \cite{MG3}. In Fig. \ref{fig:avmult1} we required that $H_{r} \geq 10^{-44} \, M_{P}$ 
and this implies that the dominance of radiation must take place before the onset of big-bang 
nucleosynthesis; in terms of $\xi$ this requirement implies $\xi \geq 10^{-38}$.
So far we focused on a single angular frequency $\omega_{g}$; we can however compute 
the spectral energy density, namely the energy density of the gravitons in units 
of the spectral energy density for all the generic frequencies $\omega$
\begin{equation}
\Omega_{gw}(\omega,\tau_{0}) = \frac{1}{\rho_{c}} \frac{d \rho}{d \ln{\omega}} = \frac{r_{T}\, {\mathcal A}_{{\mathcal R}}\,  \Omega_{R\,0} \, c(\epsilon)}{12 \, y^{2 \delta}} \, \biggl(\frac{H_{r}}{H_{1}}\biggr)^{\alpha(\delta)} \biggl(\frac{g_{\rho,\,r}}{g_{\rho,\,eq}}\biggr)  \biggl(\frac{g_{s,\,eq}}{g_{s\,r}}\biggr)^{4/3} \biggl(\frac{\omega}{\omega_{\mathrm{max}}}\biggr)^{n_{T}(\delta,r_{T})},
\label{AVMULT9}
\end{equation}
where $\ln{}$ denotes, as before, the natural logarithm and $\rho_{c} = 3 \,H_{0}^2 \, \overline{M}_{P}^2$ 
is the current value of the critical energy density. The limits on $h_{0}^2 \Omega_{gw}(\omega,\tau_{0})$ follow
both from observational data \cite{NANO,PPTA,EPTA,LIGO1,LIGO2,LIGO3} and from other phenomenological considerations \cite{HIF}. The typical bounds coming from the presence of massless 
species (like the gravitons) at the big-bang nucleosynthesis time demand 
\cite{BBN1,BBN2,BBN3,BBN4}
\begin{equation}
h_{0}^2 \, \int_{\omega_{\mathrm{bbn}}}^{\omega_{\mathrm{max}}} \,\Omega_{gw}(\nu,\tau_{0}) \,\,d\ln{\nu} < 5.61\times 10^{-6} \biggl(\frac{h_{0}^2 \,\Omega_{\gamma0}}{2.47 \times 10^{-5}}\biggr) \, \Delta N_{\nu},
\label{GGG5}
\end{equation}
where $\Omega_{\gamma\,0}$ is the (present) critical fraction of CMB photons and $\omega_{\mathrm{bbn}} = {\mathcal O}(10^{-2})\, \mathrm{nHz}$.  Equation (\ref{GGG5}) sets a constraint  on the extra-relativistic species possibly present at the time of nucleosynthesis. Since this limit is relevant in the context of neutrino physics, the bound is often expressed via\footnote{The actual bounds on $\Delta N_{\nu}$ range from $\Delta N_{\nu} \leq 0.2$ to $\Delta N_{\nu} \leq 1$ so that the integrated spectral density in Eq. (\ref{GGG5}) must range, at most, between  $10^{-6}$ and $10^{-5}$. }  $\Delta N_{\nu}$ (i.e. the contribution of supplementary neutrino species). 

\renewcommand{\theequation}{6.\arabic{equation}}
\setcounter{equation}{0}
\section{SU(1,1) interferometry}
\label{sec6}
From the previous discussion it follows that, by applying strong external coherent drives to the optical cavity modes ($\widehat{c}_i$ and $\widehat{c}_s$),  the optical operators can be 
displaced around their (large) steady-state mean fields. A proper tuning of the frequencies of these optical drives relative to the cavity resonances selectively enhances the specific frequency-matching conditions under the rotating-wave approximation. This process yields an effective linearized Hamiltonian governed by both red-sideband (state-swapping beam-splitter) and blue-sideband (parametric two-mode squeezing) interactions that couple the optical quantum fluctuations to the low-frequency modes ($\widehat{a}$ and $\widehat{b}$). Taken together, the red and blue sideband processes serve as the active nonlinear wave-mixing elements required to construct an effective $SU(1,1)$ interferometer, replacing traditional passive beam splitters with parametric amplification. Within this interferometric architecture, any phase shift induced by a weak gravitational signal directly modulates the amplified bright mode, enabling the system to transduce and read out gravitational perturbations with quantum-enhanced sensitivity beyond the standard quantum limit. The Hamiltonian we consider follows from the two fundamental modes of a ring cavity  of Eqs. (\ref{TWOD5}) and (\ref{TWOD8}):
\begin{equation}
\widehat{H} = \omega_{c} \widehat{c}_{i}^{\dagger} \widehat{c}_{i} + \omega_{c} \widehat{c}_{s}^{\dagger} \widehat{c}_{s} + \omega_{g} (\widehat{a}^{\dagger} \widehat{a} + \widehat{b}^{\dagger} \widehat{b}) + g \left[ (\widehat{c}_{i} - \widehat{c}_{i}^{\dagger})^2 + (\widehat{c}_{s} - \widehat{c}_{s}^{\dagger})^2 \right] ( \widehat{a}^{\dagger} + \widehat{b} + \widehat{a} + \widehat{b}^{\dagger}).
\label{SUA1}
\end{equation}
The free cavity modes ($\widehat{c}_i, \widehat{c}_s$) are two degenerate modes (commonly denoting \textit{idler} and \textit{signal} modes) oscillating at frequency $\omega_c$. As in the previous sections we also include the  gravitational modes ($\widehat{a}, \widehat{b}$) oscillating at frequency $\omega_g$.
 
\subsection{Red and blue sidebands}
Some of the steps already discussed in the previous section are now repeated (without 
specific details) but in connection with the Hamiltonian of Eq. (\ref{SUA1}); since these discussions have been already developed in detail in Sec. \ref{sec4} we streamline the derivation. The basic logic is that now the cavity modes play the roles of the signal and of the idler. With this identification in mind we are going to spell out the basic architecture of the $SU(1,1)$ interferometer that could be used for the analysis of the degrees of coherence. The first step along this direction is then to define the dark and bright modes, keeping the idler and signal modes in their original basis. Recalling therefore the operators $\widehat{a}_{+}$ and $\widehat{a}_{-}$ the Hamiltonian 
of Eq. (\ref{SUA1}) can be rewritten as 
\begin{equation}
\widehat{H} = \omega_{g} \widehat{a}_{-}^{\dagger} \,\widehat{a}_{-} + \omega_{c} \left(\widehat{c}_{i}^{\dagger} \,\widehat{c}_{i} + \widehat{c}_{s}^{\dagger} \,\widehat{c}_{s}\right) + \omega_{g} \,\widehat{a}_{+}^{\dagger}\, \widehat{a}_{+}  + \sqrt{2}\,g \left[ (\widehat{c}_{i} - \widehat{c}_{i}^{\dagger})^2 + (\widehat{c}_{s} - \widehat{c}_{s}^{\dagger})^2 \right]\, (\widehat{a}_{+} + \widehat{a}_{+}^{\dagger}).
\label{SUA2}
\end{equation}
The dark mode $\widehat{a}_{-}$ is completely isolated from the dynamics, while both the signal and idler modes couple to the bright mode (i.e. $\widehat{a}_{+}$) with a slightly enhanced effective coupling strength of $\sqrt{2} g$. The Hamiltonian (\ref{SUA2}) is closely related to the origin of the idler and of the signal as they emerge from the analysis of ring cavity and while more complicated situations can be envisaged, this serves as the baseline framework analyzed below. Dropping the decoupled dark mode $\omega_g \widehat{a}_{-}^{\dagger} \widehat{a}_{-}$, in full analogy 
with the discussion of Sec. \ref{sec5} we apply the Mollow (displacement) transformation to the idler and signal modes separately around large classical coherent amplitudes $\alpha_i$ and $\alpha_s$:
\begin{equation}
\widehat{c}_i \longrightarrow \widehat{c}_i + \alpha_i, \qquad \widehat{c}_s \longrightarrow \widehat{c}_s + \alpha_s.
\label{SUA3}
\end{equation}
We may choose, for convenience, purely imaginary displacement amplitudes $\alpha_i = i\,|\alpha_i|$ and $\alpha_s = i\,|\alpha_s|$ so that $\alpha_k - \alpha_k^{\ast} = 2\, i\, |\alpha_k|$ for $k \in \{i, s\}$.
Substituting $\widehat{c}_k \to \widehat{c}_k + \alpha_k$ into the quadratic operator $(\widehat{c}_k - \widehat{c}_k^\dagger)^2$ gives:
\begin{equation}
\left[ (\widehat{c}_k - \widehat{c}_k^\dagger) + 2i|\alpha_k| \right]^2 = (\widehat{c}_k - \widehat{c}_k^\dagger)^2 + 4\,i\,|\alpha_k|\,(\widehat{c}_k - \widehat{c}_k^\dagger) - 4\,|\alpha_k|^2.
\label{SUA4}
\end{equation}
We then multiply by $\sqrt{2}g(\widehat{a}_{+} + \widehat{a}_{+}^\dagger)$ and apply the strong-driving approximation (i.e. $|\alpha_k| \gg 1$). Since $g \ll 1$ the  sub-leading (i.e. $\mathcal{O}(g)$) cubic terms
can be neglected and the interaction Hamiltonian becomes (up to a static displacement force on $\widehat{a}_{+}$):
\begin{equation}
\widehat{H}_{I} = 4\sqrt{2}\, i\, g|\alpha_i|(\widehat{c}_i - \widehat{c}_i^\dagger)(\widehat{a}_{+} + \widehat{a}_{+}^\dagger) + 4\,\sqrt{2}\,i\,g\,|\alpha_s|(\widehat{c}_s - \widehat{c}_s^\dagger)(\widehat{a}_{+} + \widehat{a}_{+}^{\dagger}).
\label{SUA5}
\end{equation}
We apply next the Rotating Wave Approximation (RWA) by driving (detuning) the idler and signal modes into two distinct sideband regimes relative to $\omega_g$.  The idler mode (red-sideband) beam-splitter regime  is driven at the red sideband ($\omega_{d,i} = \omega_c - \omega_g$) by keeping the co-rotating terms $\widehat{c}_i \widehat{a}_{+}^\dagger$ and $\widehat{c}_i^\dagger \widehat{a}_{+}$ while dropping terms oscillating at $\pm 2\omega_g$. The signal mode 
is driven at the blue sideband ($\omega_{d,s} = \omega_c + \omega_g$), keeping co-rotating terms $\widehat{c}_s \widehat{a}_{+}$ and $\widehat{c}_s^\dagger \widehat{a}_{+}^\dagger$. Defining the enhanced coupling rates $G_i = 4\sqrt{2}g|\alpha_i|$ and $G_s = 4\sqrt{2}g|\alpha_s|$ (and absorbing phase factors via a trivial gauge rotation $\widehat{c}_{i,s} \to -i\widehat{c}_{i,s}$), the interaction Hamiltonians reduce to:
\begin{equation}
\widehat{H}_{I} = G_i \left(\widehat{c}_i \,\,\widehat{a}_{+}^\dagger + \widehat{c}_i^\dagger \,\,\widehat{a}_{+}\right) + G_s \left(\widehat{c}_s \,\,\widehat{a}_{+} + \widehat{c}_s^\dagger \,\,\widehat{a}_{+}^\dagger\right),
\label{SUA6}
\end{equation}
where the first term accounts for the beam splitter interaction while the second part produces the two-mode squeezing between graviton mode and photon mode.  

\subsection{Constructing an $SU(1,1)$ interferometer with the bright mode}
In direct analogy with the optical $SU(1,1)$ architecture reviewed in Appendix~\ref{APPB} [Eqs.~(\ref{APPB9})--(\ref{APPB11})], cascading blue-sideband parametric amplification with an intermediate gravitational phase shift and red-sideband recombination maps the $SU(1,1)$ symmetry of relic gravitons directly onto the optical readout ports.
From the two interactions of Eq.~(\ref{SUA6}), we can now outline an interferometric protocol to read out both the amplitude (or phase) perturbations and the quantum statistical coherence of the bright graviton mode $\widehat{a}_{+}$, with the cavity modes $\widehat{c}_{i}$ and $\widehat{c}_{s}$ serving as the idler and signal readout ports of a hybrid three-mode $SU(1,1)$ interferometer. Specifically, we describe an idealized pulsed sequence in which the quantum state undergoes active parametric pair creation (which entangles the optical signal with the bright graviton mode), free evolution (during which the gravitational perturbation imprints a phase or displacement), and a time-reversed de-amplification followed by coherent state transfer onto the optical readout port. These are, more concretely, the three consecutive stages:
\begin{itemize}
\item {\em Entanglement and two-mode squeezing ($0 \le \tau \le \tau_{1}$).} Switching on the signal pump ($G_{s} \neq 0$, $G_{i} = 0$) implements the active two-mode squeezing evolution $\widehat{\Sigma}_{s,+}(r_{1}) = \exp\bigl[-i r_{1}(\widehat{c}_{s}^{\,\dagger} \widehat{a}_{+}^{\,\dagger} + \widehat{c}_{s} \widehat{a}_{+})\bigr]$ with squeezing parameter $r_{1} = G_{s}\tau_{1}$. In the Heisenberg picture, the input operators $\widehat{a}_{+,\mathrm{in}}$ and $\widehat{c}_{s,\mathrm{in}}$ transform into
\begin{equation}
\widehat{a}_{+}^{(1)} = \widehat{a}_{+,\mathrm{in}}\cosh r_{1} - i\,\widehat{c}_{s,\mathrm{in}}^{\,\dagger} \sinh r_{1}, \qquad 
\widehat{c}_{s}^{(1)} = \widehat{c}_{s,\mathrm{in}}\cosh r_{1} - i\,\widehat{a}_{+,\mathrm{in}}^{\,\dagger} \sinh r_{1}.
\label{SUA7}
\end{equation}
\item {\em Gravitational signal encoding ($\tau_{1} < \tau < \tau_{1} + \tau_{g}$).} With both optical drives switched off ($G_{i} = G_{s} = 0$), a passing gravitational perturbation imparts a coherent displacement $\beta_{g}$ and/or a relative phase shift $\phi_{g}$ onto the bright gravitational mode $\widehat{a}_{+}$:
\begin{equation}
\widehat{a}_{+}^{(2)} = e^{-i\phi_{g}}\widehat{a}_{+}^{(1)} + \beta_{g}.
\label{SUA8}
\end{equation}
\item {\em Anti-squeezing and beam-splitter recombination ($\tau_{1} + \tau_{g} \le \tau \le \tau_{1} + \tau_{g} + \tau_{2}$).} Applying the inverse squeezing\footnote{Anti-squeezing followed by beam-splitter recombination refers to a two-step continuous-variable quantum-optical sequence in which a parametric de-amplification pulse undoes the initial two-mode squeezing to cancel amplified vacuum fluctuations, and a subsequent passive beam-splitter swap transfers the resulting state onto an optical readout mode.} pulse $\widehat{\Sigma}_{s,+}(-r_{1})$ (realized by shifting the signal pump phase by $\pi$) yields the de-amplified bright mode $\widehat{a}_{+}^{(3)} = \widehat{a}_{+}^{(2)}\cosh r_{1} + i\,\widehat{c}_{s}^{(1)\,\dagger}\sinh r_{1}$ and the output signal mode $\widehat{c}_{s}^{\,\mathrm{out}} = \widehat{c}_{s}^{(1)}\cosh r_{1} + i\,\widehat{a}_{+}^{(2)\,\dagger}\sinh r_{1}$. Immediately thereafter, switching on the idler drive ($G_{i} \neq 0$, $G_{s} = 0$) for an interaction time $\tau_{2} = \pi/(2G_{i})$ implements a complete coherent state exchange between the bright graviton mode and the optical idler channel, transferring the de-amplified gravitational state onto $\widehat{c}_{i}^{\,\mathrm{out}}$ via $\widehat{c}_{i}^{\,\mathrm{out}} = -i\,\widehat{a}_{+}^{(3)}$.
\end{itemize}
Combining Eqs.~(\ref{SUA7})--(\ref{SUA8}) with the de-amplification and state-transfer steps, the resulting input--output relations for the idler and signal ports take the canonical form
\begin{eqnarray}
\widehat{c}_{i}^{\,\mathrm{out}} &=& -i\Bigl[ \bigl(e^{-i\phi_{g}}\cosh^{2} r_{1} - \sinh^{2} r_{1}\bigr)\widehat{a}_{+,\mathrm{in}} - i\sinh r_{1}\cosh r_{1}\bigl(e^{-i\phi_{g}} - 1\bigr)\widehat{c}_{s,\mathrm{in}}^{\,\dagger} + \beta_{g} \cosh r_{1} \Bigr],
\nonumber\\
\widehat{c}_{s}^{\,\mathrm{out}} &=& \bigl(\cosh^{2} r_{1} - e^{i\phi_{g}}\sinh^{2} r_{1}\bigr)\widehat{c}_{s,\mathrm{in}} - i\sinh r_{1}\cosh r_{1}\bigl(e^{i\phi_{g}} - 1\bigr)\widehat{a}_{+,\mathrm{in}}^{\,\dagger} + i\,\beta_{g}^{\ast} \sinh r_{1},
\label{SUA9}
\end{eqnarray}
which manifestly preserve the canonical bosonic commutation relations $[\widehat{c}_{i}^{\,\mathrm{out}}, \widehat{c}_{i}^{\,\mathrm{out}\,\dagger}] = [\widehat{c}_{s}^{\,\mathrm{out}}, \widehat{c}_{s}^{\,\mathrm{out}\,\dagger}] = 1$ for arbitrary $\phi_{g}$ and $r_{1}$.
Equation~(\ref{SUA9}) highlights three complementary mechanisms enabled by this hybrid $SU(1,1)$ architecture:
\begin{enumerate}
\item \emph{Coherent signal amplification.} Near the dark fringe ($\phi_{g} = 0$), the weak gravitational displacement $\beta_{g}$ is amplified by $\cosh r_{1}$ in $\widehat{c}_{i}^{\,\mathrm{out}}$ and by $\sinh r_{1}$ in $\widehat{c}_{s}^{\,\mathrm{out}}$.
\item \emph{Quantum noise cancellation.} Exactly at $\phi_{g} = 0$, the coefficients proportional to $\sinh r_{1}\cosh r_{1}(e^{\mp i\phi_{g}} - 1)$ vanish identically while $e^{-i\phi_{g}}\cosh^{2} r_{1} - \sinh^{2} r_{1} = 1$, completely canceling the amplified vacuum fluctuations injected during the first squeezing pulse and enhancing the signal-to-noise ratio (SNR) by $\cosh^{2} r_{1}$ (or achieving sub-shot-noise phase sensitivity scaling as $e^{-2r_{1}}$ for small $\phi_{g} \neq 0$).
\item \emph{Continuous-wave back-action evasion.} When both optical drives are operated simultaneously with balanced coupling rates ($G_{i} = G_{s} = G$), the combination $\widehat{c}_{i} + \widehat{c}_{s}^{\,\dagger}$ commutes identically with $\widehat{H}_{I}$ in Eq.~(\ref{SUA6}), defining a subsystem that evades quantum measurement back-action noise.
\end{enumerate}
\subsection{Degrees of second-order coherence}
Let us now suppose that the incoming bright graviton mode possesses a prescribed degree of second-order coherence. What are the resulting degrees of second-order coherence of the output optical photons, and how sensitively do they depend on the graviton statistics? For the incoming bright graviton mode $\widehat{a}_{+,\mathrm{in}}$ (with mean occupation $\overline{n}_{+} = \langle \widehat{a}_{+,\mathrm{in}}^{\,\dagger} \widehat{a}_{+,\mathrm{in}} \rangle$), its zero-delay degree of second-order coherence is defined as
\begin{equation}
g_{+,\mathrm{in}}^{(2)}(0) = \frac{\langle \widehat{a}_{+,\mathrm{in}}^{\,\dagger} \widehat{a}_{+,\mathrm{in}}^{\,\dagger} \widehat{a}_{+,\mathrm{in}} \widehat{a}_{+,\mathrm{in}} \rangle}{\langle \widehat{a}_{+,\mathrm{in}}^{\,\dagger} \widehat{a}_{+,\mathrm{in}} \rangle^{2}}.
\label{SUA10}
\end{equation}
Assuming vacuum optical inputs $|0_{i}, 0_{s}\rangle$, a phase-insensitive graviton state ($\langle \widehat{a}_{+,\mathrm{in}}^{\,2} \rangle = 0$), and net interferometric gain $\mathcal{G} = 1 + \sinh^{2}(2r_{1})\sin^{2}(\phi_{g}/2)$, the output optical modes in Eq.~(\ref{SUA9}) are equivalent (up to local phases) to the two-mode  relations $\widehat{c}_{i}^{\,\mathrm{out}} = -i\bigl(\sqrt{\mathcal{G}}\,\widehat{a}_{+,\mathrm{in}} + \sqrt{\mathcal{G}-1}\,\widehat{c}_{s,\mathrm{in}}^{\,\dagger}\bigr)$ and $\widehat{c}_{s}^{\,\mathrm{out}} = \sqrt{\mathcal{G}}\,\widehat{c}_{s,\mathrm{in}} + \sqrt{\mathcal{G}-1}\,\widehat{a}_{+,\mathrm{in}}^{\,\dagger}$, with mean output photon numbers $\langle \widehat{N}_{i}^{\,\mathrm{out}} \rangle = \mathcal{G}\overline{n}_{+} + (\mathcal{G}-1)$ and $\langle \widehat{N}_{s}^{\,\mathrm{out}} \rangle = (\mathcal{G}-1)(\overline{n}_{+} + 1)$. Following the same operator-expansion procedure developed in Sec.~\ref{sec5}, we obtain the zero-delay optical degrees of second-order coherence for the idler and signal output ports:
\begin{eqnarray}
g_{i,\mathrm{out}}^{(2)}(0) &=& \frac{\langle \widehat{c}_{i}^{\,\mathrm{out}\,\dagger\,2} \widehat{c}_{i}^{\,\mathrm{out}\,2} \rangle}{\langle \widehat{N}_{i}^{\,\mathrm{out}} \rangle^{2}} = \frac{\mathcal{G}^{2}\overline{n}_{+}^{\,2} \, g_{+,\mathrm{in}}^{(2)}(0) + 4\mathcal{G}(\mathcal{G}-1)\overline{n}_{+} + 2(\mathcal{G}-1)^{2}}{\bigl[ \mathcal{G}\overline{n}_{+} + (\mathcal{G}-1) \bigr]^{2}},
\label{SUA11}\\
g_{s,\mathrm{out}}^{(2)}(0) &=& \frac{\langle \widehat{c}_{s}^{\,\mathrm{out}\,\dagger\,2} \widehat{c}_{s}^{\,\mathrm{out}\,2} \rangle}{\langle \widehat{N}_{s}^{\,\mathrm{out}} \rangle^{2}} = \frac{\overline{n}_{+}^{\,2} \, g_{+,\mathrm{in}}^{(2)}(0) + 4\overline{n}_{+} + 2}{(\overline{n}_{+} + 1)^{2}}.
\label{SUA12}
\end{eqnarray}
Equations~(\ref{SUA11}) and (\ref{SUA12}) demonstrate that the output optical fields are directly sensitive to $g_{+,\mathrm{in}}^{(2)}(0)$. We can quantify this statistical transfer by evaluating the partial derivatives of $g_{k,\mathrm{out}}^{(2)}(0)$ ($k \in \{i, s\}$) with respect to $g_{+,\mathrm{in}}^{(2)}(0)$. Thus, the idler statistical sensitivity is given by
\begin{equation}
\mathcal{S}_{i} \equiv \frac{\partial g_{i,\mathrm{out}}^{(2)}(0)}{\partial g_{+,\mathrm{in}}^{(2)}(0)} = \frac{\mathcal{G}^{2}\overline{n}_{+}^{\,2}}{\bigl[\mathcal{G}\overline{n}_{+} + (\mathcal{G}-1)\bigr]^{2}}.
\label{SUA13}
\end{equation}
At the balanced dark fringe ($\phi_{g} = 0$, so that $\mathcal{G} = 1$), the spontaneous parametric noise $(\mathcal{G}-1)$ vanishes identically, yielding $g_{i,\mathrm{out}}^{(2)}(0) = g_{+,\mathrm{in}}^{(2)}(0)$ with unit sensitivity $\mathcal{S}_{i} = 1$ regardless of how small $\overline{n}_{+}$ is. Conversely, at high interferometric gain ($\mathcal{G} \gg 1$) and low graviton occupation ($\overline{n}_{+} \ll 1$), the sensitivity is suppressed as $\mathcal{S}_{i} \simeq \overline{n}_{+}^{\,2}$ because spontaneous pair creation injects thermal-like background photons ($g^{(2)} = 2$). By the same token, the signal statistical sensitivity is
\begin{equation}
\mathcal{S}_{s} \equiv \frac{\partial g_{s,\mathrm{out}}^{(2)}(0)}{\partial g_{+,\mathrm{in}}^{(2)}(0)} = \frac{\overline{n}_{+}^{\,2}}{(\overline{n}_{+} + 1)^{2}}.
\label{SUA14}
\end{equation}
Remarkably, the signal sensitivity of Eq.~(\ref{SUA14}) is completely independent of the interferometric gain $\mathcal{G}$ for any $\mathcal{G} > 1$; it approaches unity in the classical occupation limit $\overline{n}_{+} \gg 1$ and scales as $\overline{n}_{+}^{\,2}$ in the single-graviton regime $\overline{n}_{+} \ll 1$. Using the same strategy that led to Eqs.~(\ref{SUA11})--(\ref{SUA14}), we can also evaluate the cross-correlation (mixed) degree of second-order coherence between the idler and signal ports. Computing the normally ordered coincidence expectation $\langle \widehat{N}_{i}^{\,\mathrm{out}} \widehat{N}_{s}^{\,\mathrm{out}} \rangle = \mathcal{G}(\mathcal{G}-1)\overline{n}_{+}^{\,2}\,g_{+,\mathrm{in}}^{(2)}(0) + (\mathcal{G}-1)(4\mathcal{G}-1)\overline{n}_{+} + (\mathcal{G}-1)(2\mathcal{G}-1)$ yields
\begin{equation}
g_{i,s}^{(2)}(0) = \frac{\langle \widehat{c}_{i}^{\,\mathrm{out}\,\dagger} \widehat{c}_{s}^{\,\mathrm{out}\,\dagger} \widehat{c}_{s}^{\,\mathrm{out}} \widehat{c}_{i}^{\,\mathrm{out}} \rangle}{\langle \widehat{N}_{i}^{\,\mathrm{out}} \rangle \langle \widehat{N}_{s}^{\,\mathrm{out}} \rangle} = \frac{\mathcal{G}\overline{n}_{+}^{\,2} \, g_{+,\mathrm{in}}^{(2)}(0) + (4\mathcal{G} - 1)\overline{n}_{+} + (2\mathcal{G} - 1)}{\bigl[ \mathcal{G}\overline{n}_{+} + (\mathcal{G} - 1) \bigr](\overline{n}_{+} + 1)}.
\label{SUA15}
\end{equation}
The corresponding cross-port statistical sensitivity is therefore
\begin{equation}
\mathcal{S}_{i,s} \equiv \frac{\partial g_{i,s}^{(2)}(0)}{\partial g_{+,\mathrm{in}}^{(2)}(0)} = \frac{\mathcal{G}\overline{n}_{+}^{\,2}}{\bigl[ \mathcal{G}\overline{n}_{+} + (\mathcal{G} - 1) \bigr](\overline{n}_{+} + 1)}.
\label{SUA16}
\end{equation}

\subsection{Open quantum system modifications and sensitivity}
Having analyzed an idealized lossless interferometer, we now evaluate how cavity dissipation and environmental noise modify these coherence relations in an open quantum system \cite{CG1,CG2,CG3}. Including optical cavity decay rates $\kappa_{i}, \kappa_{s}$ (accompanied by vacuum input noise operators $\widehat{c}_{k,\mathrm{in}}(\tau)$) and effective gravitational damping $\gamma_{g}$ (accompanied by environmental bath noise combined with the incoming graviton signal in $\widehat{a}_{+,\mathrm{in}}(\tau)$), the resonant Heisenberg--Langevin equations of motion in the rotating frame read
\begin{eqnarray}
\widehat{c}_{i}^{\,\prime} &=& -\frac{\kappa_{i}}{2}\widehat{c}_{i} - i G_{i} \widehat{a}_{+} + \sqrt{\kappa_{i}}\,\widehat{c}_{i,\mathrm{in}}(\tau),
\label{SUA17}\\
\widehat{c}_{s}^{\,\prime} &=& -\frac{\kappa_{s}}{2}\widehat{c}_{s} - i G_{s} \widehat{a}_{+}^{\,\dagger} + \sqrt{\kappa_{s}}\,\widehat{c}_{s,\mathrm{in}}(\tau),
\label{SUA18}\\
\widehat{a}_{+}^{\,\prime} &=& -\frac{\gamma_{g}}{2}\widehat{a}_{+} - i G_{i} \widehat{c}_{i} - i G_{s} \widehat{c}_{s}^{\,\dagger} + \sqrt{\gamma_{g}}\,\widehat{a}_{+,\mathrm{in}}(\tau),
\label{SUA19}
\end{eqnarray}
where primes denote differentiation with respect to the interaction time $\tau$. Introducing the dimensionless cooperativities $\mathcal{C}_{i} = 4 G_{i}^{2}/(\kappa_{i} \gamma_{g})$ and $\mathcal{C}_{s} = 4 G_{s}^{2}/(\kappa_{s} \gamma_{g})$—which measure the ratio of coherent graviton–photon exchange rates to the geometric mean of optical and gravitational dissipation—dynamical stability requires $\mathcal{C}_{s} < 1 + \mathcal{C}_{i}$. At resonance ($\omega = 0$ in the rotating frame), solving Eqs.~(\ref{SUA17})--(\ref{SUA19}) together with the standard input--output relations $\widehat{c}_{k,\mathrm{out}} = \sqrt{\kappa_{k}}\,\widehat{c}_{k} - \widehat{c}_{k,\mathrm{in}}$ yields the steady-state scattering amplitudes
\begin{equation}
\mathcal{T}_{i+}(0) = \frac{-2i\sqrt{\mathcal{C}_{i}}}{1 + \mathcal{C}_{i} - \mathcal{C}_{s}}, \qquad \mathcal{T}_{s+}(0) = \frac{-2i\sqrt{\mathcal{C}_{s}}}{1 + \mathcal{C}_{i} - \mathcal{C}_{s}}, \qquad \mathcal{T}_{is}(0) = \frac{2\sqrt{\mathcal{C}_{i} \mathcal{C}_{s}}}{1 + \mathcal{C}_{i} - \mathcal{C}_{s}}.
\label{SUA20}
\end{equation}
Generally speaking, dissipation and thermal noise introduce three main modifications to the lossless coherence relations. In the first place {\em thermal noise dilution} modifies the effective incoming gravitational excitation. Specifically, an environmental thermal occupation $\overline{n}_{\mathrm{th}}$ combines incoherently with the primordial graviton occupation $\overline{n}_{+}$ to yield a total effective occupation $\overline{n}_{\mathrm{eff}} = \overline{n}_{+} + \overline{n}_{\mathrm{th}}$ and a diluted effective second-order coherence
\begin{equation}
g_{+,\mathrm{eff}}^{(2)}(0) = \frac{\overline{n}_{+}^{\,2} \, g_{+,\mathrm{in}}^{(2)}(0) + 4\overline{n}_{+} \overline{n}_{\mathrm{th}} + 2\overline{n}_{\mathrm{th}}^{\,2}}{(\overline{n}_{+} + \overline{n}_{\mathrm{th}})^{2}}.
\label{SUA21}
\end{equation}
In complete analogy with Eq.~(\ref{DEG9d}), preserving non-classical anti-bunching ($g_{+,\mathrm{eff}}^{(2)}(0) < 1$) for a single-graviton signal ($g_{+,\mathrm{in}}^{(2)}(0) = 0$) requires cryogenic cooling below the threshold $\overline{n}_{\mathrm{th}} < (\sqrt{2} - 1)\overline{n}_{+} \simeq 0.414\,\overline{n}_{+}$.

The second modification is that the output optical coherences are governed by {\em rescaled transduction and fluorescence coefficients}. We define the idler and signal transduction efficiencies as $\eta_{i} \equiv \vert{}\mathcal{T}_{i+}(0)\vert{}^{2}$ and $\eta_{s} \equiv \vert{}\mathcal{T}_{s+}(0)\vert{}^{2}$, while the spontaneous pair-creation (parametric fluorescence) backgrounds generated by the blue-sideband drive are given by $A_{i} \equiv |\mathcal{T}_{is}(0)|^{2}$ (so that $A_{i}/\eta_{i} = \mathcal{C}_{s}$ at resonance) and $A_{s} \equiv \bigl[(1+\mathcal{C}_{i}+\mathcal{C}_{s})/(1+\mathcal{C}_{i}-\mathcal{C}_{s})\bigr]^{2}$. In terms of these parameters, the open-system idler and cross-port zero-delay coherences take the form
\begin{eqnarray}
g_{i}^{(2)}(0) &=& \frac{\eta_{i}^{2} \overline{n}_{\mathrm{eff}}^{\,2} \, g_{+,\mathrm{eff}}^{(2)}(0) + 4\eta_{i} A_{i} \overline{n}_{\mathrm{eff}} + 2 A_{i}^{2}}{\bigl( \eta_{i} \overline{n}_{\mathrm{eff}} + A_{i} \bigr)^{2}},
\label{SUA22}\\
g_{i,s}^{(2)}(0) &=& \frac{\eta_{i} \eta_{s} \overline{n}_{\mathrm{eff}}^{\,2} \, g_{+,\mathrm{eff}}^{(2)}(0) + \bigl(\eta_{i} A_{s} + \eta_{s} A_{i} + 2\sqrt{\eta_{i} \eta_{s} A_{i} A_{s}}\bigr)\overline{n}_{\mathrm{eff}} + A_{i} A_{s} + \sqrt{\eta_{i} \eta_{s} A_{i} A_{s}}}{\bigl(\eta_{i} \overline{n}_{\mathrm{eff}} + A_{i}\bigr)\bigl(\eta_{s} \overline{n}_{\mathrm{eff}} + A_{s}\bigr)}.
\label{SUA23}
\end{eqnarray}

Finally the third modification is that the dissipation induces a {\em finite correlation decay time}. In the unresolved-sideband regime ($\kappa_{i,s} \gg \gamma_{g}$), where the optical cavities adiabatically follow the bright gravitational mode, second-order intensity correlations decay exponentially with delay time $\tau$ at the cooperativity-broadened effective damping rate $\Gamma_{\mathrm{eff}} = \gamma_{g}(1 + \mathcal{C}_{i} - \mathcal{C}_{s})$:
\begin{equation}
g_{i}^{(2)}(\tau) - 1 = \bigl[ g_{i}^{(2)}(0) - 1 \bigr] e^{-\Gamma_{\mathrm{eff}} |\tau|}.
\label{SUA24}
\end{equation}
Following the general multi-detector coincidence definitions summarized in Appendix~\ref{APPA} (see Eqs.~(\ref{COIN4})--(\ref{HBT8})), both the auto-correlation functions of the individual ports and the cross-mode idler--signal coincidence function $g_{i,s}^{(2)}(\tau)$ can be evaluated directly from the normally ordered Heisenberg output operators.
All in all, both the idler and signal output ports remain sensitive to the initial graviton coherence $g_{+,\mathrm{in}}^{(2)}(0)$, with the open-system idler sensitivity factorizing into the product of a thermal dilution factor $\mathcal{F}_{\mathrm{th}}$ and an optical parametric noise factor $\mathcal{F}_{\mathrm{opt}}$:
\begin{eqnarray}
\mathcal{S}_{i}^{\mathrm{open}} = \frac{\partial g_{i}^{(2)}(0)}{\partial g_{+,\mathrm{in}}^{(2)}(0)} = \mathcal{F}_{\mathrm{th}}\,\, \mathcal{F}_{\mathrm{opt}},\qquad 
 \mathcal{F}_{\mathrm{th}} = \left( \frac{\overline{n}_{+}}{\overline{n}_{+} + \overline{n}_{\mathrm{th}}} \right)^{2}, \qquad \mathcal{F}_{\mathrm{opt}}= \left( \frac{\overline{n}_{\mathrm{eff}}}{\overline{n}_{\mathrm{eff}} + \mathcal{C}_{s}} \right)^{2}.
\label{SUA25}
\end{eqnarray}
In the optimal idler readout regime strong red-sideband cooperativity ($\mathcal{C}_{i} \gg 1$) ensures rapid state extraction relative to gravitational damping; in this regime weak parametric gain ($\mathcal{C}_{s} \ll \overline{n}_{+}$) suppresses spontaneous pair-creation noise, and cryogenic cooling ($\overline{n}_{\mathrm{th}} \ll \overline{n}_{+}$) eliminates environmental thermal dilution. Thus both suppression factors approach unity, yielding $\mathcal{S}_{i}^{\mathrm{open}} \simeq 1$. Conversely, the signal port exhibits a reciprocal cooperativity trade-off: at resonance, the ratio of signal transduction efficiency $\eta_{s} = |\mathcal{T}_{s+}|^{2}$ to added signal fluorescence noise $A_{s} = |\mathcal{T}_{ss}|^{2}$ scales as $\eta_{s}/A_{s} = 4\mathcal{C}_{s}/(1+\mathcal{C}_{i}+\mathcal{C}_{s})^{2}$ (reducing to $\eta_{s}/A_{s} \simeq 1/\mathcal{C}_{i}$ in the weak-gain limit $\mathcal{C}_{s} \ll 1 \ll \mathcal{C}_{i}$, or more generally $A_{s}/\eta_{s} = (1+\mathcal{C}_{i}+\mathcal{C}_{s})^{2}/(4\mathcal{C}_{s})$), so that
\begin{equation}
\mathcal{S}_{s}^{\mathrm{open}} = \frac{\partial g_{s}^{(2)}(0)}{\partial g_{+,\mathrm{in}}^{(2)}(0)} = \left( \frac{\overline{n}_{+}}{\overline{n}_{+} + \overline{n}_{\mathrm{th}}} \right)^{2} \left( \frac{\overline{n}_{\mathrm{eff}}}{\overline{n}_{\mathrm{eff}} + A_{s}/\eta_{s}} \right)^{2} \xrightarrow{\mathcal{C}_{s} \ll 1 \ll \mathcal{C}_{i}} \left( \frac{\overline{n}_{+}}{\overline{n}_{+} + \overline{n}_{\mathrm{th}}} \right)^{2} \left( \frac{\overline{n}_{\mathrm{eff}}}{\overline{n}_{\mathrm{eff}} + \mathcal{C}_{i}} \right)^{2}.
\label{SUA26}
\end{equation}
Consequently, increasing the red-sideband cooperativity $\mathcal{C}_{i}$ enhances idler coherence transfer while simultaneously suppressing signal sensitivity once $\mathcal{C}_{i} \gtrsim \overline{n}_{\mathrm{eff}}$. Finally, inspecting Eq.~(\ref{SUA23}), the cross-port mixed sensitivity $\mathcal{S}_{i,s}^{\mathrm{open}} = \partial g_{i,s}^{(2)}(0)/\partial g_{+,\mathrm{in}}^{(2)}(0)$ scales precisely as the geometric mean $\sqrt{\mathcal{S}_{i}^{\mathrm{open}}\,\mathcal{S}_{s}^{\mathrm{open}}}$, achieving its optimal balance when the two cooperativities are matched around $\mathcal{C}_{i} \sim \mathcal{C}_{s} \sim \overline{n}_{+}$.

\begin{figure}[!ht]
\centering
\includegraphics[height=8.7cm]{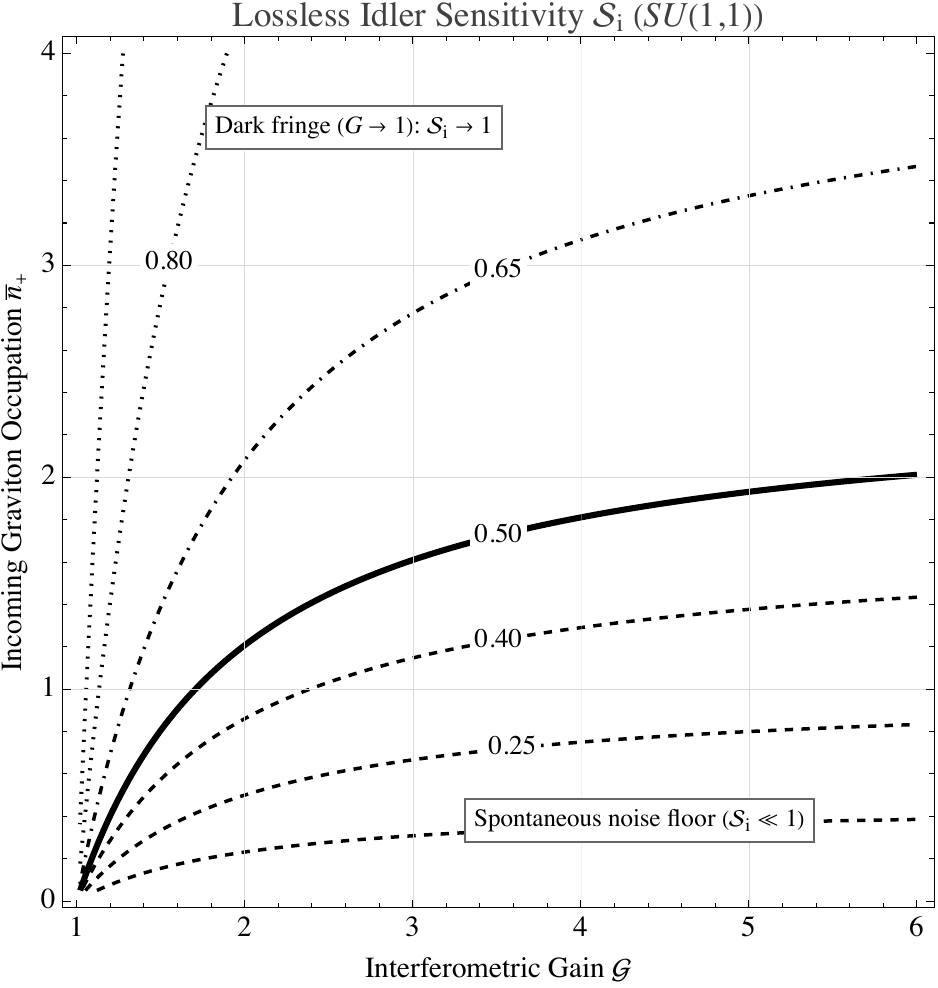}
\includegraphics[height=8.7cm]{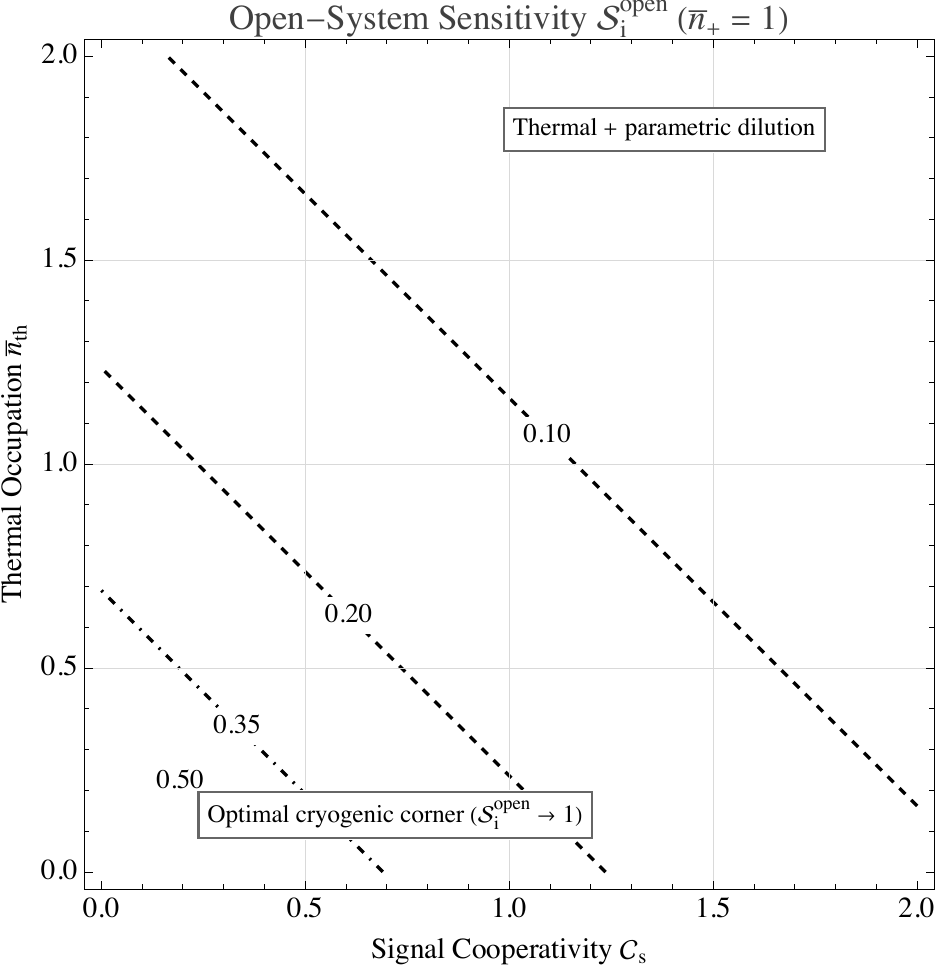}
\caption[a]{Contours of the idler sensitivity $\mathcal{S}_{i} = \partial g_{i,\mathrm{out}}^{(2)}/\partial g_{+,\mathrm{in}}^{(2)}$ quantifying the transfer of initial graviton second-order coherence onto the optical idler readout port of the hybrid $SU(1,1)$ interferometer.
\textbf{[(a) left plot]} Lossless idler sensitivity of Eq.~(\ref{SUA13}) in the $(\mathcal{G}, \overline{n}_{+})$ plane, where $\mathcal{G} = 1 + \sinh^{2}(2r_{1})\sin^{2}(\phi_{g}/2)$ is the net interferometric gain and $\overline{n}_{+}$ is the incoming bright-mode graviton multiplicity (dashed lines: $\mathcal{S}_{i} = 0.10, 0.25, 0.40$; thick solid line: $\mathcal{S}_{i} = 0.50$; dot-dashed line: $\mathcal{S}_{i} = 0.65$; dotted lines: $\mathcal{S}_{i} = 0.80, 0.90$). Near the balanced dark fringe (${\mathcal G} \to 1$), $\mathcal{S}_{i} \to 1$ even for $\overline{n}_{+} \ll 1$, whereas high gain (${\mathcal G} \gg 1$) suppresses $\mathcal{S}_{i}$ at low graviton occupation due to spontaneous parametric pair noise.
\textbf{[(b) right plot]} Open-system idler sensitivity $\mathcal{S}_{i}^{\mathrm{open}}$ of Eq.~(\ref{SUA25}) in the $(\mathcal{C}_{s}, \overline{n}_{\mathrm{th}})$ plane for a single-graviton benchmark ($\overline{n}_{+} = 1$), illustrating the combined thermal dilution $\mathcal{F}_{\mathrm{th}}$ and optical parametric noise suppression $\mathcal{F}_{\mathrm{opt}}$ (dashed lines: $\mathcal{S}_{i}^{\mathrm{open}} = 0.10, 0.20$; dot-dashed line: $\mathcal{S}_{i}^{\mathrm{open}} = 0.35$; thick solid line: $\mathcal{S}_{i}^{\mathrm{open}} = 0.50$; dotted lines: $\mathcal{S}_{i}^{\mathrm{open}} = 0.65, 0.80$). High sensitivity is recovered in the bottom-left cryogenic, low-fluorescence corner ($\overline{n}_{\mathrm{th}}, \mathcal{C}_{s} \ll \overline{n}_{+}$).}
\label{fig:su11_sensitivity}
\end{figure}

These analytical sensitivity laws are illustrated quantitatively in Fig.~\ref{fig:su11_sensitivity}, which contrasts the lossless interferometric response of Eq.~(\ref{SUA13}) with the open-system degradation governed by Eq.~(\ref{SUA25}). In the ideal lossless regime of Fig.~\ref{fig:su11_sensitivity}(a), the idler sensitivity $\mathcal{S}_{i} = \partial g_{i,\mathrm{out}}^{(2)}/\partial g_{+,\mathrm{in}}^{(2)}$ approaches unity across the entire vertical axis as the interferometer is tuned toward the balanced dark fringe (${\mathcal G} \to 1$), demonstrating that quantum noise cancellation enables distortion-free readout of arbitrarily weak graviton occupations ($\overline{n}_{+} \ll 1$). Away from the dark fringe (${\mathcal G} > 1$), however, spontaneous parametric pair creation injects uncorrelated background photons proportional to $({\mathcal G} - 1)$, carving out a low-sensitivity corner at large ${\mathcal G}$ and small $\overline{n}_{+}$ where $\mathcal{S}_{i}$ scales as $\overline{n}_{+}^{\,2}$. When environmental dissipation and parametric fluorescence are included in Fig.~\ref{fig:su11_sensitivity}(b) for a single-graviton benchmark ($\overline{n}_{+} = 1$), Eq.~(\ref{SUA25}) simplifies to $\mathcal{S}_{i}^{\mathrm{open}} = [\overline{n}_{+}/(\overline{n}_{+} + \overline{n}_{\mathrm{th}} + \mathcal{C}_{s})]^{2}$, yielding straight diagonal iso-sensitivity contours in the $(\mathcal{C}_{s}, \overline{n}_{\mathrm{th}})$ plane. Restoring near-unit sensitivity ($\mathcal{S}_{i}^{\mathrm{open}} \to 1$) therefore requires operating simultaneously inside the cryogenic regime ($\overline{n}_{\mathrm{th}} \ll \overline{n}_{+}$) and the low-fluorescence regime ($\mathcal{C}_{s} \ll \overline{n}_{+}$) while maintaining large idler cooperativity ($\mathcal{C}_{i} \gg 1$) so that coherent state extraction outpaces thermal decoherence.

\subsection{Effective couplings, conservative benchmarks, and foundational outlook}
\label{subsec:outlook}
Before concluding, it is essential to place the parametric enhancement mechanism $G = 2\,\overline{g}\,|\alpha_{0}|$ into a realistic physical perspective. Restoring dimensional constants ($\ell_{P} \approx 8.10 \times 10^{-35}\,\mathrm{m}$), the bare single-graviton--single-photon coupling ratio scales with the cavity resonance frequency $\omega_{c}$, the gravitational-wave frequency $\omega_{g}$, and the effective mode volume $V$ as\footnote{Here $V$ denotes the effective quantization volume projected onto the localized cavity mode. If the gravitational field is instead normalized over a free-space cubic wavelength $V \sim \omega_{g}^{-3}$, the factor $\omega_{g}^{-3/2}$ cancels against $V^{-1/2}$ and yields the even smaller Planck-suppressed ratio $\overline{g}/\omega_{g} \sim \ell_{P}\omega_{c} \sim \mathcal{O}(10^{-30})$ for optical frequencies.}
\begin{equation}
\frac{\overline{g}}{\omega_{g}} = \frac{\ell_{P}\,\omega_{c}}{4\,\sqrt{2} \sqrt{V\,\omega_{g}^{3}}} \sim \mathcal{O}\!\left(10^{-14}\right) \left(\frac{\omega_{c}}{10^{2}\,\mathrm{THz}}\right) \left(\frac{\omega_{g}}{\mathrm{Hz}}\right)^{-3/2} \left(\frac{V}{\mathrm{cm}^{3}}\right)^{-1/2}.
\label{OUT0}
\end{equation}
While strong coherent pumping linearly amplifies this bare coupling by the square root of the mean intracavity photon number $|\alpha_{0}| = \sqrt{\overline{n}_{c}}$, overcoming an intrinsically tiny ratio $\overline{g}/\omega_{g} \sim \mathcal{O}(10^{-14})$ lies far beyond any foreseeable experimental capability. We therefore emphasize from the outset that the interferometric architecture analyzed in this work is \emph{not} proposed as a practical detection blueprint; rather, any direct laboratory implementation remains highly speculative. Nevertheless, examining the physical scales and fundamental ceilings governing $|\alpha_{0}|$ clarifies both the severe experimental bottlenecks and why this idealized model serves as an instructive theoretical laboratory for quantum gravitational optics. In existing and near-term resonant cavities, the achievable intracavity boost factor $|\alpha_{0}|$ spans several distinct operational regimes.

{\em Tabletop resolved-sideband quantum-optical cavities ($L \sim 1\,\mathrm{cm}\text{--}1\,\mathrm{m}$)}: In rigid, high-finesse optical resonators designed for quantum-state manipulation and photon-counting experiments, circulating powers $P_{\mathrm{cav}} \sim 10\text{--}100\,\mathrm{kW}$ at $\lambda_{L} \approx 1064\,\mathrm{nm}$ ($\omega_{c} \approx 1.87 \times 10^{-19}\,\mathrm{J}$) \cite{OPTO2} correspond to $|\alpha_{0}|^{2} \sim 10^{15}\text{--}10^{16}$ photons ($|\alpha_{0}| \sim 10^{7.5}\text{--}10^{8}$). However, in actual Hanbury Brown--Twiss coincidence measurements, the need to suppress the bright carrier laser by $10^{10}\text{--}10^{12}$ via cascaded filter cavities without swamping single-photon detectors typically restricts practical photon-counting operation to $|\alpha_{0}|^{2} \sim 10^{10}\text{--}10^{14}$ ($|\alpha_{0}| \sim 10^{5}\text{--}10^{7}$).

{\em Superconducting microwave resonators ($\omega_{c}/2\pi \sim 10\,\mathrm{GHz}$)}: Although the single-photon energy $\omega_{c}$ is five orders of magnitude smaller than in the optical domain, critical magnetic fields limit superconducting cavities to $|\alpha_{0}|^{2} \sim 10^{10}\text{--}10^{12}$ photons ($|\alpha_{0}| \sim 10^{5}\text{--}10^{6}$) before quenching superconductivity.

{\em Km-scale gravitational-wave interferometers ($L \sim 4\,\mathrm{km}$):} High-power suspended-mirror cavities operating at $P_{\mathrm{cav}} \sim 0.75\text{--}1\,\mathrm{MW}$ \cite{LIGO2} store $|\alpha_{0}|^{2} \sim 2 L P_{\mathrm{cav}}/(\omega_{c}) \sim 1.4 \times 10^{20}$ photons ($|\alpha_{0}| \sim 1.2 \times 10^{10}$), though these facilities operate in the classical audio band rather than the resolved-sideband photon-counting regime.

Even if technical limits (such as dielectric mirror damage\footnote{Typically $I_{\max} \sim 10^{6}\text{--}10^{7}\,\mathrm{W/cm^{2}}$, which restricts tabletop resonators to $|\alpha_{0}| \lesssim 10^{9}$. }  and radiation-pressure instabilities) were bypassed, the ultimate theoretical limit in vacuum is set by the Schwinger critical electric field $E_{\mathrm{crit}} = m_{e}^{2}/e \approx 1.32 \times 10^{18}\,\mathrm{V/m}$, which limits a $1\,\mathrm{cm}^{3}$ optical mode to $|\alpha_{0}|_{\mathrm{QED}} \sim 10^{22}$ before spontaneous $e^{+}e^{-}$ pair production occurs.
 \begin{table}[tbp]
\centering
\renewcommand{\arraystretch}{1.25}
\begin{tabular}{lcc}
\hline
\textbf{Regime} & \textbf{Boost Factor $|\alpha_{0}|$} & \textbf{Effective Coupling $G/\omega_{g}$} \\
\hline
Conservative Photon-Counting Cavity & $10^{5}\text{--}10^{7}$ & $\sim 10^{-9}\text{--}10^{-7}$ \\
Tabletop High-Finesse Cavity & $10^{8}$ & $\sim 10^{-6}$ \\
km-Scale High-Power Interferometer & $10^{10}$ & $\sim 10^{-4}$ \\
Strong-Coupling Threshold & $10^{14}$ & $\sim 1$ \\
\hline
\end{tabular}
\caption{Summary of the estimated parametric coupling enhancement $G = 2\,\overline{g}\,|\alpha_{0}|$ across conservative quantum-optical benchmarks and idealized regimes for the bare gravitational coupling scale $\overline{g}/\omega_{g} \sim \mathcal{O}(10^{-14})$ of Eq.~(\ref{OUT0}).}
\label{tab:couplings}
\end{table}
As summarized in Table~\ref{tab:couplings}, a conservative quantum-optical benchmark of $|\alpha_{0}| \sim 10^{5}\text{--}10^{7}$ yields an effective coupling ratio
\begin{equation}
\frac{G}{\omega_{g}} = \frac{2\,\overline{g}\,|\alpha_{0}|}{\omega_{g}} \sim 10^{-9}\text{--}10^{-7} \ll 1.
\label{OUT1}
\end{equation}
This confirms that the Mollow linearization and rotating-wave approximation remain mathematically exact throughout the physically accessible domain, while underscoring that reaching the strong-coupling regime ($G/\omega_{g} \sim 1$, requiring $|\alpha_{0}| \sim 10^{14}$) lies far beyond current or near-term technology.

In summary, because thermal coating absorption, radiation-pressure backaction, and carrier-filtering constraints severely restrict $|\alpha_{0}|$, any direct observational realization of graviton-to-photon coherence transfer remains highly speculative. From a foundational standpoint, however, this idealized framework establishes in closed analytical form how passive $SU(2)$ beam-splitting and active $SU(1,1)$ parametric interferometry act as exact quantum-optical mirrors of cosmological graviton dynamics, clarifying the  rules that govern how non-classical gravitational statistics can (or cannot) be imprinted onto light.
\begingroup
\setlength{\parskip}{2pt plus 1pt minus 1pt}
\linespread{0.97}\selectfont
\renewcommand{\theequation}{7.\arabic{equation}}
\setcounter{equation}{0}
\section{Concluding remarks}
\label{sec7}
Detecting and characterizing the stochastic backgrounds of relic gravitons remains one of the  objectives of the next decade, offering a direct window into the physics of the primordial Universe long before the last scattering surface. Unlike classical gravitational waves generated by the bulk acceleration of macroscopic astrophysical sources (such as inspiraling compact binaries or core-collapse supernovae), cosmic gravitons originate from the parametric amplification of zero-point quantum fluctuations of the spacetime metric during the early stages of the evolution of the Universe. As the cosmological background expands and spacetime curvature evolves dynamically, pairs of gravitons with opposite comoving three-momenta are produced from the inflationary vacuum state. Consequently, for a given frequency the relic graviton background is inherently quantum mechanical, occupying a highly squeezed, macroscopic two-mode entangled state governed by the $SU(1,1)$ dynamical group. Demonstrating this nonclassicality empirically would provide direct observational evidence for the quantization of the gravitational field and shed light on the elusive quantum-to-classical transition of cosmological perturbations.

The quantumness of cavity photons is encoded in their higher-order intensity correlations, most notably through the zero-delay degree of second-order coherence $g_{c}^{(2)}(\tau)$ characterizing Hanbury Brown--Twiss intensity interferometry.
Passive configurations (typical of Michelson or Mach--Zehnder interferometers) are associated with the $SU(2)$ group and are sensitive only to classical strain amplitudes and mean energy densities, remaining entirely blind to the underlying quantum statistical properties of the gravitational field. The same limitation applies to the standard trilinear photon--graviton coupling of conventional optomechanical Hamiltonians. To bridge this gap, we formulated a driven resonator framework and a hybrid $SU(1,1)$ interferometric protocol that couples quantized electromagnetic cavity modes (signal and idler) inside a closed resonator to a pair of degenerate cosmic graviton modes. Because the cosmological evolution of relic gravitons is itself described by an $SU(1,1)$ squeezing transformation, embedding an active parametric interferometer within the primordial gravitational background provides a natural symmetry-matched architecture to test how cosmological squeezing is transduced into photonic correlations.

To solve the dynamics of this system,  the gravitational degrees of freedom have been first rotated into a symmetric (bright) and antisymmetric (dark) mode basis and then a time-dependent Mollow displacement transformation has been applied. This procedure reduced the nonlinear interaction Hamiltonian to an analytically tractable form in which the dark gravitational mode $\widehat{a}_{-}$ decouples completely from the optical resonator, leaving the bright gravitational mode $\widehat{a}_{+}$ as the sole mediator of the interaction. Depending on the external detuning of the pump field, the linearized coupling resolves into a number-conserving $SU(2)$ beam-splitter interaction on the red sideband and an active $SU(1,1)$ two-mode squeezing interaction on the blue sideband. After deriving exact closed-form input--output relations, we evaluated the zero-delay auto- and cross-correlation second-order coherence functions $g^{(2)}(\tau)$ of the outgoing cavity radiation for arbitrary initial graviton and cavity states.

Our analysis establishes the exact quantum-optical rules governing graviton-to-photon coherence transfer. First, in a single driven cavity, red-sideband beam-splitting acts as a noise-free state-swap channel capable of faithfully imprinting both sub-Poissonian ($g_{c}^{(2)}(\tau) < 1$) and super-Poissonian ($g_{c}^{(2)}(\tau) > 1$) graviton statistics onto the resonator field whenever the converted signal exceeds the thermal cavity background by $\eta\,\overline{n}_{+} > (1+\sqrt{2})(1-\eta)\,\overline{n}_{c}$. By contrast, blue-sideband parametric amplification injects an unavoidable spontaneous twin-beam noise floor that masks antibunching and bounds $g_{c}^{(2)}(\tau) > 1$. Second, in the three-mode hybrid $SU(1,1)$ interferometer combining blue-sideband entanglement with red-sideband recombination, the output idler and signal coherences remain directly sensitive to the incoming graviton coherence $g_{+,\mathrm{in}}^{(2)}(0)$. Along the balanced dark fringe (${\mathcal G} \to 1$), destructive interference cancels spontaneous parametric fluorescence and yields unit statistical sensitivity ($\mathcal{S}_{i} = 1$) even for weak graviton occupations, whereas away from the dark fringe (${\mathcal G} > 1$) or in the presence of open-system dissipation, sensitivity is suppressed by the product of a thermal dilution factor $\mathcal{F}_{\mathrm{th}}$ and an optical parametric noise factor $\mathcal{F}_{\mathrm{opt}}$, requiring cryogenic cooling ($\overline{n}_{\mathrm{th}} \ll \overline{n}_{+}$) and suppressed signal-port fluorescence ($\mathcal{C}_{s} \ll \overline{n}_{+} \ll \mathcal{C}_{i}$) to preserve the primordial statistical signature. Third, evaluating the cosmological evolution from inflation through decelerated expansion, we showed how phase-averaged thermalized relic gravitons ($g_{+}^{(2)} = 2$) and phase-coherent bright squeezed-vacuum modes ($g_{+}^{(2)} = 3 + 1/\overline{n}_{+}$) imprint distinct super-Poissonian signatures onto the optical readout.

Even under the most optimistic assumptions for high-finesse cavities, however, the intracavity photon number $|\alpha_{0}|^{2}$ cannot realistically compensate for a bare coupling as tiny as $\overline{g}/\omega_{g} \sim \mathcal{O}(10^{-19})$ at $\omega_{g} \sim \mathcal{O}(\mathrm{kHz})$ (or $\mathcal{O}(10^{-14})$ at $\omega_{g} \sim \mathcal{O}(\mathrm{Hz})$). In practice, the effective coupling $G/\omega_{g} = 2(\overline{g}/\omega_{g})|\alpha_{0}|$ remains far below any foreseeable experimental threshold because of various experimental reasons (e.g. thermal mirror absorption, radiation-pressure backaction, and the  difficulty of separating single-photon signals from background noise).
This is why the setup analyzed here is not a practical detection blueprint, and any direct observational realization remains speculative. Nevertheless, from a conceptual standpoint, this idealized model is deeply instructive: it demonstrates in principle (if not in practice) how the $SU(1,1)$ algebraic structure of parametric interferometry provides an exact quantum-optical mirror of squeezed cosmic gravitons, clarifying the selection rules governing how nonclassical gravitational statistics could ever be imprinted onto light.
\vspace{-10pt}
\section*{Acknowledgements}
It is a pleasure to thank A. Gentil-Beccot, L. Pieper, S. Rohr and J. Vigen of the CERN Scientific Information Service for their valuable assistance.
\endgroup
\newpage
\begin{appendix}
\renewcommand{\theequation}{A.\arabic{equation}}
\setcounter{equation}{0}
\section{HBT correlations for vectors and tensors}
\label{APPA}
The foundations of intensity interferometry were laid by the pioneering Hanbury Brown--Twiss (HBT) experiments~\cite{QQ1} and subsequently formalized through Glauber's quantum theory of optical coherence and the Sudarshan--Glauber phase-space representation~\cite{QQ6,QQ7}, whose comprehensive mathematical developments are reviewed in standard monographs~\cite{QQ2,loudon}. While first-order coherence functions probed by Young-type interferometers cannot discriminate between classical and nonclassical radiation states, higher-order normally ordered correlation functions capture genuine quantum statistical signatures such as photon antibunching, squeezing, and multimode nonclassicality across modern quantum-optical architectures~\cite{QQ4,QQ5}. 

Since the central theme of this investigation involves the degrees of coherence of both photons and gravitons, it is useful to review the definitions of the corresponding quantum correlation functions. Recalling the tenets of Glauber's theory of optical coherence, we focus first on the quantized electric field operator $\widehat{E}_{i}(x) = \widehat{E}_{i}^{(+)}(x) + \widehat{E}_{i}^{(-)}(x)$, where the superscripts $(+)$ and $(-)$ denote the positive- and negative-frequency parts, respectively. If the state $|\mathrm{vac}\rangle$ minimizes the associated Hamiltonian, it is annihilated by the positive-frequency operator, so that $\widehat{E}_{i}^{(+)}(x) |\mathrm{vac}\rangle = 0$ and $\langle \mathrm{vac} | \widehat{E}_{i}^{(-)}(x) = 0$. Within the quantum theory of optical coherence, an $n$-fold normally ordered operator of the form
\begin{equation}
\widehat{E}^{(-)}_{i_{1}}(x_{1}) \cdots \widehat{E}_{i_{n}}^{(-)}(x_{n}) \, \widehat{E}_{i_{1}}^{(+)}(x_{1}) \cdots \widehat{E}_{i_{n}}^{(+)}(x_{n})
\label{COIN1}
\end{equation}
describes $n$-fold photoelectric (delayed) coincidence measurements of the electric field at space-time points $x_{1}, \dots, x_{n}$ with detectors sensitive to the polarizations $i_{1}, \dots, i_{n}$. Introducing the multiparticle states $|\{a\}\rangle$ and $|\{b\}\rangle$ to denote the states of the field \emph{after} and \emph{before} the measurement, respectively, the transition matrix element corresponding to the absorption of $n$ photons with specified polarizations at the different detectors is
\begin{equation}
\langle \{a\} | \widehat{E}_{i_{1}}^{(+)}(x_{1}) \cdots \widehat{E}_{i_{n}}^{(+)}(x_{n}) | \{b\} \rangle.
\label{COIN2}
\end{equation}
Summing the absorption rate over the complete set of final states $|\{a\}\rangle$ yields
\begin{equation}
\sum_{\{a\}} \biggl| \langle \{a\} | \widehat{E}_{i_{1}}^{(+)}(x_{1}) \cdots \widehat{E}_{i_{n}}^{(+)}(x_{n}) | \{b\} \rangle \biggr|^{2} = \langle \{b\} | \widehat{E}_{i_{n}}^{(-)}(x_{n}) \cdots \widehat{E}_{i_{1}}^{(-)}(x_{1}) \, \widehat{E}_{i_{1}}^{(+)}(x_{1}) \cdots \widehat{E}_{i_{n}}^{(+)}(x_{n}) | \{b\} \rangle,
\label{COIN3}
\end{equation}
where the right-hand side follows from the completeness relation $\sum_{\{a\}} |\{a\}\rangle\langle\{a\}| = \widehat{1}$ (and where bosonic commutation allows the negative-frequency operators to be arranged in either order). When Eq.~(\ref{COIN3}) is averaged over the statistical ensemble of initial states described by the density operator $\widehat{\rho}$, the coincidence operator of Eq.~(\ref{COIN1}) is recovered upon identifying the space-time arguments and polarization indices pairwise: $x_{n+r} = x_{r}$ and $i_{n+r} = i_{r}$ for $r = 1, 2, \dots, n$. More generally, the $2n$-point vector correlation function is defined as
\begin{eqnarray}
{\mathcal V}^{(n)}_{(i_{1}), \dots, (i_{n}), \dots, (i_{2n})}(x_{1}, \dots, x_{n}, x_{n+1}, \dots, x_{2n}) = \mathrm{Tr}\biggl[ \widehat{\rho} \, \widehat{E}^{(-)}_{i_{1}}(x_{1}) \cdots \widehat{E}^{(-)}_{i_{n}}(x_{n}) \, \widehat{E}_{i_{n+1}}^{(+)}(x_{n+1}) \cdots \widehat{E}_{i_{2n}}^{(+)}(x_{2n}) \biggr].
\label{COIN4}
\end{eqnarray}
The same construction leading to Eq.~(\ref{COIN4}) applies directly to the quantized tensor field $\widehat{\mu}_{ij}(x) = \widehat{\mu}_{ij}^{(+)}(x) + \widehat{\mu}_{ij}^{(-)}(x)$, yielding the $2n$-point tensor correlation function
\begin{eqnarray}
&&{\mathcal T}^{(n)}_{(i_{1} j_{1}), \dots, (i_{n} j_{n}), \dots, (i_{2n} j_{2n})}(x_{1}, \dots, x_{n}, x_{n+1}, \dots, x_{2n}) 
\nonumber\\
&&= \mathrm{Tr}\biggl[ \widehat{\rho} \, \widehat{\mu}^{(-)}_{(i_{1}\, j_{1})}(x_{1}) \cdots \widehat{\mu}^{(-)}_{(i_{n} \,j_{n})}(x_{n}) \, \widehat{\mu}_{(i_{n+1} \,j_{n+1})}^{(+)}(x_{n+1}) \cdots \widehat{\mu}_{(i_{2n} \,j_{2n})}^{(+)}(x_{2n}) \biggr].
\label{COIN5}
\end{eqnarray}
Finally, the scalar analog of Eq.~(\ref{COIN5}) for a quantized scalar field $\widehat{\phi}(x) = \widehat{\phi}^{(+)}(x) + \widehat{\phi}^{(-)}(x)$ is given by
\begin{equation}
{\mathcal S}^{(n)}(x_{1}, \dots, x_{n}, x_{n+1}, \dots, x_{2n}) = \mathrm{Tr}\biggl[ \widehat{\rho} \, \widehat{\phi}^{(-)}(x_{1}) \cdots \widehat{\phi}^{(-)}(x_{n}) \, \widehat{\phi}^{(+)}(x_{n+1}) \cdots \widehat{\phi}^{(+)}(x_{2n}) \biggr].
\label{COIN6}
\end{equation}
From the Glauber correlators introduced in Eqs.~(\ref{COIN4}), (\ref{COIN5}), and (\ref{COIN6}), we now deduce the normalized degrees of quantum coherence and the intensity correlation functions governing the HBT effect.

\subsection{Degrees of first-order coherence and Young interferometry}
From Eq.~(\ref{COIN4}) in the case $n=1$ we obtain the explicit form of the first Glauber correlation function associated with the degree of first-order coherence:
\begin{equation}
{\mathcal V}^{(1)}_{(i),\,(j)}(x_{1},\, x_{2}) = \langle \widehat{E}^{(-)}_{i}(x_{1}) \, \widehat{E}^{(+)}_{j}(x_{2}) \rangle,
\label{HBT1}
\end{equation}
where, as usual, $\langle \dots \rangle = \mathrm{Tr}[ \widehat{\rho} \dots ]$. Unless stated otherwise, the same shorthand notation is adopted throughout. The expectation value in Eq.~(\ref{HBT1}) defines the normalized degree of first-order coherence:
\begin{equation}
g^{(1)}_{\gamma}(x_{1}; x_{2}) = \frac{{\mathcal V}^{(1)}(x_{1},x_{2})}{\sqrt{{\mathcal V}^{(1)}(x_{1}) \,{\mathcal V}^{(1)}(x_{2})}}, \qquad {\mathcal V}^{(1)}(x_{1},x_{2}) = \langle \widehat{E}^{(-)}_{i}(x_{1}) \, \widehat{E}^{(+)}_{i}(x_{2}) \rangle,
\label{HBT2}
\end{equation}
where, for simplicity, a single polarization state has been considered (with ${\mathcal V}^{(1)}(x) \equiv {\mathcal V}^{(1)}(x,x)$). The degree of first-order coherence introduced in Eq.~(\ref{HBT2}) is probed by Young-type (two-slit) interferometric experiments: the field is first-order coherent when $|g^{(1)}_{\gamma}(x_{1}; x_{2})| = 1$, partially coherent when $0 < |g^{(1)}_{\gamma}(x_{1}; x_{2})| < 1$, and incoherent when $g^{(1)}_{\gamma}(x_{1}; x_{2}) \to 0$. Consequently, Young interferometry does not distinguish the statistical properties of the underlying quantum state of the radiation field, as distinct states with opposite statistical features (such as coherent laser light and chaotic thermal light) can yield identical degrees of first-order coherence.

The same reasoning leading to Eqs.~(\ref{HBT1})--(\ref{HBT2}) applies directly to gravitons. Setting $n = 1$ in Eq.~(\ref{COIN5}), we obtain
\begin{equation}
{\mathcal T}^{(1)}_{(i\,j),\,(k\,\ell)}(x_{1},\, x_{2}) = \langle \widehat{\mu}^{(-)}_{i\,j}(x_{1}) \, \widehat{\mu}^{(+)}_{k\,\ell}(x_{2}) \rangle,
\label{HBT3}
\end{equation}
which defines the tensor degree of first-order coherence:
\begin{equation}
g^{(1)}_{g}(x_{1}; x_{2}) = \frac{{\mathcal T}^{(1)}(x_{1},x_{2})}{\sqrt{{\mathcal T}^{(1)}(x_{1}) \,{\mathcal T}^{(1)}(x_{2})}}, \qquad {\mathcal T}^{(1)}(x_{1},x_{2}) = \langle \widehat{\mu}^{(-)}_{i\,j}(x_{1}) \, \widehat{\mu}^{(+)}_{i\,j}(x_{2}) \rangle.
\label{HBT4}
\end{equation}
In the case of a single tensor polarization, the degree of first-order coherence retains the same structure while the tensor indices may be dropped:
\begin{equation}
g_{g}^{(1)}(x_{1}; x_{2}) = \frac{\langle \widehat{\mu}^{(-)}(x_{1})\, \widehat{\mu}^{(+)}(x_{2}) \rangle}{\sqrt{\langle \widehat{\mu}^{(-)}(x_{1})\, \widehat{\mu}^{(+)}(x_{1}) \rangle\,\langle \widehat{\mu}^{(-)}(x_{2})\, \widehat{\mu}^{(+)}(x_{2}) \rangle}}.
\label{HBT4a}
\end{equation}

\subsection{Degrees of second-order coherence and HBT interferometry}

The second-order Glauber correlation function for photons follows from Eq.~(\ref{COIN4}) when $n = 2$:
\begin{equation}
{\mathcal V}^{(2)}_{(i_{1}),\,(i_{2})\,(i_{3}),\,(i_{4})}(x_{1}, x_{2}, x_{3}, x_{4}) = \langle \widehat{E}^{(-)}_{i_{1}}(x_{1}) \, \widehat{E}^{(-)}_{i_{2}}(x_{2})\,\widehat{E}^{(+)}_{i_{3}}(x_{3}) \, \widehat{E}^{(+)}_{i_{4}}(x_{4}) \rangle.
\label{HBT5}
\end{equation}
Equation~(\ref{HBT5}) describes generalized coincidence intensity correlations provided the operator inside the expectation value is Hermitian, which holds when the four space-time arguments coincide pairwise ($x_{2} = x_{3}$ and $x_{4} = x_{1}$) along with the polarization indices ($i_{2} = i_{3}$ and $i_{1} = i_{4}$). From Eq.~(\ref{HBT5}), the normalized degree of second-order coherence for photons reads
\begin{equation}
g_{\gamma}^{(2)}(x_{1}; x_{2}) = \frac{{\mathcal V}^{(2)}(x_{1}, x_{2})}{{\mathcal V}^{(1)}(x_{1})\,{\mathcal V}^{(1)}(x_{2})}, \qquad {\mathcal V}^{(2)}(x_{1}, x_{2}) = \langle \widehat{E}^{(-)}_{i}(x_{1}) \, \widehat{E}^{(-)}_{j}(x_{2})\,\widehat{E}^{(+)}_{j}(x_{2}) \, \widehat{E}^{(+)}_{i}(x_{1}) \rangle.
\label{HBT6}
\end{equation}
Applications of the HBT effect rely directly on Eq.~(\ref{HBT6}) and its generalizations: unlike the degree of first-order coherence, $g_{\gamma}^{(2)}(x_{1}; x_{2})$ is sensitive to the statistical properties of the underlying quantum state. Similarly, setting $n = 2$ in Eq.~(\ref{COIN5}) yields the four-point tensor correlator for gravitons:
\begin{equation}
{\mathcal T}^{(2)}_{(i_{1}\,j_{1}),\,(i_{2}\,j_{2})\,(i_{3}\,j_{3}),\,(i_{4}\,j_{4})}(x_{1}, x_{2}, x_{3}, x_{4}) = \langle \widehat{\mu}^{(-)}_{i_{1}\,j_{1}}(x_{1}) \, \widehat{\mu}^{(-)}_{i_{2}\,j_{2}}(x_{2})\,\widehat{\mu}^{(+)}_{i_{3}\,j_{3}}(x_{3}) \, \widehat{\mu}^{(+)}_{i_{4}\,j_{4}}(x_{4}) \rangle.
\label{HBT7}
\end{equation}
Requiring $(i_{2}\,j_{2}) = (i_{3}\,j_{3})$ and $(i_{1}\,j_{1}) = (i_{4}\,j_{4})$ as $x_{2} \to x_{3}$ and $x_{4} \to x_{1}$ ensures Hermiticity and defines the gravitational degree of second-order coherence:
\begin{equation}
g_{g}^{(2)}(x_{1}; x_{2}) = \frac{{\mathcal T}^{(2)}(x_{1}, x_{2})}{{\mathcal T}^{(1)}(x_{1})\,{\mathcal T}^{(1)}(x_{2})}, \qquad {\mathcal T}^{(2)}(x_{1}, x_{2}) = \langle \widehat{\mu}^{(-)}_{i\,j}(x_{1}) \, \widehat{\mu}^{(-)}_{k\,\ell}(x_{2})\,\widehat{\mu}^{(+)}_{k\,\ell}(x_{2}) \, \widehat{\mu}^{(+)}_{i\,j}(x_{1}) \rangle.
\label{HBT8}
\end{equation}
These degrees of second-order coherence simplify considerably inside a resonant cavity. When the spatial mode profiles factor out between the numerator and the denominator, the temporal degree of second-order coherence of the electromagnetic field becomes
\begin{equation}
g^{(2)}_{\gamma}(t; t + \Delta t) = \frac{\langle \widehat{E}^{(-)}_{i}(t) \, \widehat{E}^{(-)}_{j}(t + \Delta t)\,\widehat{E}^{(+)}_{j}(t + \Delta t) \, \widehat{E}^{(+)}_{i}(t) \rangle}{\langle \widehat{E}^{(-)}_{i}(t)\,\widehat{E}^{(+)}_{i}(t)\rangle\,\langle \widehat{E}^{(-)}_{j}(t + \Delta t)\,\widehat{E}^{(+)}_{j}(t + \Delta t)\rangle}.
\label{HBT9}
\end{equation}
Furthermore, in the single-mode approximation—where one focuses on a single optical cavity mode close to the external drive frequency—the cavity degree of second-order coherence reduces to
\begin{equation}
g^{(2)}_{c}(t; t + \Delta t) = \frac{\langle \widehat{c}^{\,\,\dagger}(t) \, \widehat{c}^{\,\,\dagger}(t + \Delta t)\,\widehat{c}(t + \Delta t) \, \widehat{c}(t) \rangle}{\langle \widehat{c}^{\,\,\dagger}(t)\,\widehat{c}(t)\rangle\,\langle \widehat{c}^{\dagger}(t + \Delta t)\,\widehat{c}(t + \Delta t)\rangle},
\label{HBT10}
\end{equation}
where $\widehat{c}$ and $\widehat{c}^{\dagger}$ denote the annihilation and creation operators of the single cavity mode. When photons and gravitons interact inside such a resonator, the degrees of quantum coherence of the cavity photons (i.e.  $g_{c}^{(1)}(t; t + \Delta t)$ and $g_{c}^{(2)}(t; t + \Delta t)$) can directly encode the statistical coherence of the relic gravitons, as analyzed in detail in Sections~\ref{sec5} and \ref{sec6}. Furthermore, the dynamical evolution of these correlation functions under parametric amplification, frequency conversion, and strong coherent driving (central to the Mollow displacement transformation and the $SU(1,1)$ squeezing dynamics analyzed in the main text) builds directly upon the foundational quantum theory of parametric processes~\cite{PARM1,PARM2,PARM3,PARM4,PARM5}.

\renewcommand{\theequation}{B.\arabic{equation}}
\setcounter{equation}{0}
\section{Effective Hamiltonians and Interferometric Architectures}
\label{APPB}
In quantum optics, an ideal, lossless interferometer implements a linear unitary transformation $\widehat{U}_{\mathrm{eff}}$ on the input field modes. While standard treatments often work directly with the unitary scattering matrix, each interferometric architecture can equivalently be characterized by an effective Hermitian generator $\widehat{H}_{\mathrm{eff}} = \widehat{H}_{\mathrm{eff}}^{\dagger}$ via $\widehat{U}_{\mathrm{eff}} = \exp(-i \widehat{H}_{\mathrm{eff}})$, where $\widehat{H}_{\mathrm{eff}}$ reproduces the input--output transformation over a unit evolution time (setting $\hbar = 1$ in the exponential). This Hamiltonian perspective makes the underlying dynamical symmetry groups transparent, allowing a direct comparison between optical interferometers and the evolution of relic gravitons\footnote{Of course, a single closed-system Hermitian generator is no longer sufficient when photon absorption, scattering, or imperfect reflectivity render the dynamics non-unitary; such losses require an open-system description, a non-Hermitian effective Hamiltonian, or environmental mode dilation; these issues have been partially discussed in Sec. \ref{sec6} but are not central to the present analysis.}.
To classify ideal two-mode architectures, let $\widehat{a}, \widehat{a}^{\dagger}$ and $\widehat{b}, \widehat{b}^{\dagger}$ denote the bosonic annihilation and creation operators of the two interfering modes (not related to the gravitational modes discussed in the bulk of the paper). Passive interferometers conserve the total photon number $\widehat{N}_{\mathrm{tot}} = \widehat{a}^{\dagger} \widehat{a} + \widehat{b}^{\dagger} \widehat{b}$ and are governed by the $SU(2)$ Lie algebra. As well known, in the Schwinger boson representation, their generators map directly onto angular momentum operators, i.e. 
$\widehat{J}_{x} = (\widehat{a}^{\dagger} \,\,\widehat{b} + \widehat{a}\,\,\widehat{b}^{\dagger})/2$, $\widehat{J}_{y} = (\widehat{a}^{\dagger}\,\, \widehat{b} - \widehat{a}\,\,\widehat{b}^{\dagger})/(2\,i)$ and $\widehat{J}_{z} = (\widehat{a}^{\dagger} \,\,\widehat{a} - \widehat{b}^{\dagger}\,\,\widehat{b})/2$ satisfying $[\widehat{J}_{i}, \widehat{J}_{j}] = i\epsilon_{ijk}\widehat{J}_{k}$ {\em and commute with the total photon number} $\widehat{N}_{\mathrm{tot}}$. Conversely, active parametric interferometers replace linear beam splitters with nonlinear elements that create and annihilate photon pairs. Because total photon number {\em is no longer conserved}, these devices are governed by the non-compact $SU(1,1)$ Lie algebra, whose generators have been already introduced in Eqs. (\ref{INT18})--(\ref{INT19}); to emphasize the correspondence with the $SU(2)$ case we write the generators as $\widehat{K}_{+} = \widehat{a}^{\dagger} \,\,\widehat{b}^{\dagger}$,  $\widehat{K}_{-} = \widehat{a}\,\,\widehat{b}$, and $\widehat{K}_{z} = (\widehat{a}^{\dagger} \,\,\widehat{a} + \widehat{b}^{\dagger}\,\,\widehat{b} + 1)/2$; these generators satisfy
$[\widehat{K}_{z}, \widehat{K}_{\pm}] = \pm \widehat{K}_{\pm}$ and $[\widehat{K}_{-}, \widehat{K}_{+}] = 2\widehat{K}_{z}$. Note that in Eqs. (\ref{INT18})--(\ref{INT19}) the nomenclature is slightly different 
since $\widehat{K}_{0}$ replaces $\widehat{K}_{z}$; in this appendix we prefer to pursue a more geometric 
approach. To appreciate this terminology, in terms of $\widehat{K}_{\pm}$ and $\widehat{K}_{z}$  the Casimir operator becomes $\widehat{C}= \widehat{K}_{z}^2 - (\widehat{K}_{+}\,\widehat{K}_{-} 
+ \widehat{K}_{-}\,\widehat{K}_{+})/2$.
Thanks to the commutation relations the expression of $\widehat{C}$ can also 
be written as $\widehat{C}= \widehat{K}_{z}(\widehat{K}_{z} -1)  - \widehat{K}_{+}\,\widehat{K}_{-}$. 
By definition, the Casimir operator commutes with all the generators of the group; thus a possible 
basis for the irreducible representations of $SU(1,1)$ corresponds to the Bargmann choice \cite{GT3}
where $\widehat{{\mathcal C}}$ and $\widehat{K}_{z}$ are simultaneously diagonalized\footnote{ This choice 
corresponds to the one commonly adopted in the $SU(2)$ (for instance in the Schwinger construction) 
where the two operators that are diagonalized are $J^2$ and $J_{z}$. This is why we prefer to use 
$\widehat{K}_{z}$ in this appendix.}. Below, we summarize how standard interferometric configurations realize these two algebraic structures.

\subsection{Mach--Zehnder Interferometer (MZI)}
The canonical passive architecture is the Mach--Zehnder interferometer, in which two spatially separated paths ($a$ and $b$) are mixed at a 50:50 beam splitter, accumulate a relative phase shift $\phi$, and recombine at a second 50:50 beam splitter. The individual beam-splitter and phase-shift operations are generated by
\begin{eqnarray}
\widehat{H}_{\mathrm{BS}} &=&  \kappa (\widehat{a}^{\dagger} \widehat{b} + \widehat{a} \widehat{b}^{\dagger}) = 2 \kappa \widehat{J}_{x}, \qquad (\kappa t = \pi/4),
\label{APPB3}\\
\widehat{H}_{\mathrm{PS}} &=& \omega (\widehat{a}^{\dagger} \widehat{a} - \widehat{b}^{\dagger} \widehat{b}) = 2 \omega \widehat{J}_{z}, \qquad (\phi = 2\omega t).
\label{APPB4}
\end{eqnarray}
Combining sequential rotations in the $SU(2)$ manifold yields a general effective generator of the form
\begin{equation}
    \widehat{H}_{\mathrm{MZI}} =  \Omega \left( \widehat{J}_{x} \cos\theta + \widehat{J}_{y} \sin\theta \right) +  \Delta \widehat{J}_{z},
\label{APPB5}
\end{equation}
where $\Omega$, $\theta$, and $\Delta$ parameterize the effective mixing angle and detuning. In the standard configuration---consisting of two 50:50 beam splitters flanking an internal phase shift $\phi$---the net unitary reduces via the BCH identity to
\begin{equation}
    \widehat{U}_{\mathrm{MZI}} = \exp\biggl(-i\frac{\pi}{2}\widehat{J}_{x}\biggr)\exp\bigl(-i\phi\widehat{J}_{z}\bigr)\exp\biggl(-i\frac{\pi}{2}\widehat{J}_{x}\biggr) = \exp(+i\phi\widehat{J}_{y})
\label{APPB6}
\end{equation}
(or $\exp(-i\phi\widehat{J}_{y})$ when the two beam splitters carry opposite phases $\pm\pi/2$), corresponding to a pure $\widehat{J}_{y}$ generator.

\subsection{Michelson and Sagnac Interferometers}
A Michelson interferometer operates as a folded MZI: light splits at a single beam splitter, reflects off two end mirrors separated by an arm-length difference $\Delta L$, and recombines at the same beam splitter. Consequently, it shares the exact $SU(2)$ algebraic structure of the MZI, with the single-pass phase replaced by the doubled round-trip phase $\phi = 4\pi \Delta L / \lambda$:
\begin{equation}
    \widehat{H}_{\mathrm{Michelson}} = \kappa (\widehat{a}^{\dagger} \widehat{b} + \widehat{a}\widehat{b}^{\dagger}) +  \delta (\widehat{a}^{\dagger} \widehat{a} - \widehat{b}^{\dagger} \widehat{b}) = 2 \kappa \widehat{J}_{x} + 2 \delta \widehat{J}_{z}.
\label{APPB7}
\end{equation}
When the end mirrors are free to move as mechanical oscillators (with annihilation operator $\widehat{c}_{m}$), radiation pressure couples the optical intensity to the mechanical displacement, introducing an optomechanical interaction term $\widehat{H}_{\mathrm{om}} = - g_{0} \widehat{a}^{\dagger} \widehat{a} (\widehat{c}_{m} + \widehat{c}_{m}^{\dagger})$ that extends the dynamics beyond pure $SU(2)$ passive mixing. In a Sagnac interferometer, an input beam is split into clockwise ($\widehat{a}$) and counter-clockwise ($\widehat{b}$) modes that counter-propagate around a shared closed loop before recombining. Because both paths traverse the same physical trajectory, reciprocal static phase shifts cancel automatically. However, if the loop rotates with angular velocity $\vec{\Omega}_{\mathrm{rot}}$, the non-reciprocal Sagnac effect induces a relative phase $\Delta\phi_{S} = 8\pi (\vec{A} \cdot \vec{\Omega}_{\mathrm{rot}}) /\lambda $, where $\vec{A}$ is the oriented area vector of the loop. Its effective generator remains within $SU(2)$:
\begin{equation}
    \widehat{H}_{\mathrm{Sagnac}} =  \kappa (\widehat{a}^{\dagger} \widehat{b} + \widehat{a}\widehat{b}^{\dagger}) + \omega_{S} (\widehat{a}^{\dagger} \widehat{a} - \widehat{b}^{\dagger} \widehat{b}) = 2 \kappa \widehat{J}_{x} + 2 \omega_{S} \widehat{J}_{z},
\label{APPB8}
\end{equation}
where the effective frequency splitting $\omega_{S} \propto \vec{A} \cdot \vec{\Omega}_{\mathrm{rot}}$ encodes the rotational signal.

\subsection{$SU(1,1)$ Parametric Interferometer}
To move beyond passive number-conserving transformations, an $SU(1,1)$ interferometer replaces linear beam splitters with active nonlinear elements---such as optical parametric amplifiers (OPAs) or four-wave mixers---that generate correlated signal ($\widehat{a}$) and idler ($\widehat{b}$) pairs. The parametric amplification and free phase-accumulation stages are governed by
\begin{eqnarray}
    \widehat{H}_{\mathrm{OPA}} &=& i \chi \left( e^{i\theta_{p}} \widehat{a}^{\dagger} \widehat{b}^{\dagger} - e^{-i\theta_{p}} \widehat{a}\widehat{b} \right) = i \chi \left( e^{i\theta_{p}} \widehat{K}_{+} - e^{-i\theta_{p}} \widehat{K}_{-} \right),
\label{APPB9}\\
    \widehat{H}_{\mathrm{PS}}^{(\mathrm{OPA})} &=&  \omega (\widehat{a}^{\dagger} \,\,\widehat{a} + \widehat{b}^{\dagger}\,\, \widehat{b}) = \omega (2\widehat{K}_{z} - 1),
\label{APPB10}
\end{eqnarray}
where $\chi$ is proportional to the second-order nonlinear susceptibility and pump field amplitude, and $\theta_{p}$ is the pump phase. Cascading two parametric amplifiers separated by an internal phase shift yields the composite effective $SU(1,1)$ generator:
\begin{equation}
    \widehat{H}_{SU(1,1)} = i \xi \left( e^{i\theta} \widehat{K}_{+} - e^{-i\theta} \widehat{K}_{-} \right) +  \Delta \widehat{K}_{z},
\label{APPB11}
\end{equation}
where $\xi$ and $\theta$ denote the effective squeezing parameter and phase, and $\Delta$ accounts for the total phase accumulated by the signal and idler modes. Crucially, this $SU(1,1)$ generator shares the exact dynamical group structure of the relic graviton squeezing Hamiltonian in an expanding universe.

Taken together, the four interferometric architectures summarized above fall into two distinct algebraic classes. The Mach--Zehnder, Michelson, and Sagnac configurations are all governed by the compact $SU(2)$ symmetry group and share the same fundamental bilinear mixing interaction, $\widehat{a}^{\dagger} \,\,\widehat{b} + \widehat{a}\,\,\widehat{b}^{\dagger}$ (differing only in their physical geometry, whether through spatially separated paths, folded arms, or counter-propagating loop modes). Because these linear transformations redistribute excitations between the two optical modes, all three passive architectures strictly conserve the total photon number (provided the mirrors remain rigid in the Michelson case). By contrast, the $SU(1,1)$ parametric interferometer departs qualitatively from this passive paradigm: driven by an active pair-creation and annihilation interaction of the form $\widehat{a}^{\dagger}\,\, \widehat{b}^{\dagger} + \widehat{a}\,\,\widehat{b}$, it is governed by the non-compact $SU(1,1)$ Lie algebra and violates total photon-number conservation, thereby mirroring the dynamical squeezing structure of the relic graviton background. From an experimental perspective, realizing tunable $SU(2)$ beam-splitting and $SU(1,1)$ parametric generators in driven resonators relies on multi-tone sideband engineering. In particular, simultaneous red- and blue-sideband driving enables the controlled synthesis of squeezed states and back-action-evading dynamics across cavity optomechanical platforms~\cite{CCCAV5,SQCAV4,SQCAV5}. Furthermore, quantum protocols for two-mode squeezing~\cite{CCCAV4} (and bright- and dark-mode decompositions in driven multi-mode cavities~\cite{SQCAV9}) directly illustrate how parametric couplings may isolate symmetric modes while decoupling antisymmetric dark subspaces, mirroring the algebraic structure of our hybrid opto-gravitational interferometer.
\end{appendix}

\end{document}